\documentclass[a4paper,twocolumn,10pt]{quantumarticle}
\pdfoutput=1
\usepackage[utf8]{inputenc}
\usepackage[english]{babel}
\usepackage[T1]{fontenc}
\usepackage{amsmath,amssymb,amsthm,mathtools}
\usepackage{booktabs}
\usepackage{graphicx}
\usepackage{microtype}
\usepackage{xcolor}
\usepackage{enumitem}
\usepackage[numbers,sort&compress]{natbib}
\usepackage{hyperref}
\theoremstyle{plain}
\newtheorem{theorem}{Theorem}[section]
\newtheorem{proposition}[theorem]{Proposition}
\newtheorem{lemma}[theorem]{Lemma}
\newtheorem{corollary}[theorem]{Corollary}
\newtheorem{conjecture}[theorem]{Conjecture}
\theoremstyle{definition}
\newtheorem{definition}[theorem]{Definition}
\newtheorem{example}[theorem]{Example}
\theoremstyle{remark}
\newtheorem{remark}[theorem]{Remark}

\newcommand{\C}{\mathbb{C}}
\newcommand{\R}{\mathbb{R}}
\newcommand{\Z}{\mathbb{Z}}
\newcommand{\N}{\mathbb{N}}
\newcommand{\fg}{\mathfrak{g}}

\newcommand{\ft}{\mathfrak{t}}
\newcommand{\fsu}{\mathfrak{su}}
\newcommand{\SU}{\mathrm{SU}}
\newcommand{\U}{\mathrm{U}}
\newcommand{\SO}{\mathrm{SO}}
\newcommand{\PU}{\mathrm{PU}}
\newcommand{\PSL}{\mathrm{PSL}}
\newcommand{\Sp}{\mathrm{Sp}}
\newcommand{\Ad}{\mathrm{Ad}}
\newcommand{\End}{\mathrm{End}}
\newcommand{\Hom}{\mathrm{Hom}}
\newcommand{\Sym}{\mathrm{Sym}}
\newcommand{\Pol}{\mathrm{Pol}}

\newcommand{\Var}{\operatorname{Var}}
\newcommand{\tr}{\operatorname{tr}}
\newcommand{\sym}{\operatorname{sym}}
\newcommand{\dcl}{d_{\mathrm{cl}}}

\newcommand{\Orb}{\mathcal{O}}
\newcommand{\CP}{\mathbb{CP}}
\newcommand{\ket}[1]{\lvert #1\rangle}
\newcommand{\bra}[1]{\langle #1\rvert}
\newcommand{\braket}[2]{\langle #1\mid #2\rangle}
\newcommand{\me}[3]{\langle #1\lvert #2\rvert #3\rangle}
\newcommand{\norm}[1]{\lVert #1\rVert}
\newcommand{\abs}[1]{\lvert #1\rvert}

\begin{document}

\title{Quantum distance of large symmetry-sector codes equals a classical systole}

\author{Jan Jakob}
\email{jakobja@ethz.ch}
%\orcid{0000-0000-0000-0000} % optional: uncomment and insert your ORCID iD
\affiliation{Department of Physics, ETH Zurich, Otto-Stern-Weg 1, 8093 Zurich, Switzerland}

\maketitle
\hypersetup{pdfauthor={Jan Jakob}}

\begin{abstract}
Symmetry is a standard tool for constructing quantum error-correcting codes in systems with a large Hilbert space, such as high spins, permutation-invariant ensembles and photons in several modes. The code space consists of the states on which a group acts by a fixed phase. We determine the distance of these codes for finite groups and errors that are polynomials in the collective operators. We prove that, in all sufficiently large systems, the distance equals the lowest degree of an invariant polynomial of the group that is not constant on the classical phase space. This holds for generic and for bosonic representations. The limiting distances are therefore bounded. For a single spin the bound is six, it holds at every spin, and it is attained only with icosahedral symmetry. For $\mathrm{SU}(3)$ the bound is four. For a fixed number of bosons in $n$ modes, where a code of distance $d$ corrects the loss of $d-1$ bosons, the bound is six for every $n$ and four unless $n$ is 2, 6 or 12. For $\mathrm{SU}(n)$ with $n\ge3$ the system size at which the limit is reached is not bounded as the group varies, and smaller systems can exceed these bounds. Inside a symmetry sector the distance takes the degrees of the higher invariants, and for large systems it is unbounded.
\end{abstract}

\section{Introduction}\label{sec:intro}

Quantum error correction protects information by encoding it in a subspace, the code space, on which the relevant errors can be detected and corrected \cite{KnillLaflamme1997}. Which subspace to choose depends on the hardware. Many platforms offer a single large quantum system instead of many small ones. Examples are the spin of an atom, a molecule or a nucleus \cite{AlbertCoveyPreskill2020,Gross2021,YuEtAl2025}, a harmonic oscillator \cite{GKP2001,MichaelEtAl2016,GrimsmoCombesBaragiola2020} and a collective degree of freedom of many identical particles \cite{Ruskai2000,PollatsekRuskai2004,Ouyang2014,AydinAlbertBarg2026}. In all of these the dominant errors are not single-qubit errors but polynomials of low degree in a few collective operators, such as the angular-momentum operators of a spin \cite{Gross2021,OmanakuttanEtAl2024}.

A standard way to construct codes for such systems is to use symmetry. One fixes a group of transformations of the system and takes as code space the states that the group leaves invariant or, more generally, the states on which it acts by a fixed phase. An error without a symmetric component maps the code space to an orthogonal subspace and is detected. Decoherence-free subspaces \cite{ZanardiRasetti1997,LidarChuangWhaley1998} were an early example of this idea. More recent examples are the decoupling-group codes of \cite{ReadSerranoMartin2026} and the invariant-subspace codes of \cite{BradshawLaBordeMontero2025}. Rotation-symmetric bosonic codes \cite{GrimsmoCombesBaragiola2020} and permutation-invariant codes \cite{Ruskai2000,PollatsekRuskai2004,Ouyang2014,AydinAlekseyevBarg2024} are subspaces of such a space, and in the spin codes of \cite{Gross2021,OmanakuttanGross2023,KubischtaTeixeira2023,KubischtaTeixeira2024} and the covariant encodings of \cite{DenysLeverrier2024} a finite group acts instead by logical gates. Symmetry is also known to limit codes, since a continuous symmetry acting on the logical information is incompatible with exact error correction \cite{EastinKnill2009,FaistEtAl2020,HaydenEtAl2021,KongLiu2022}.

This raises a basic question that, to our knowledge, has not been answered in general. How large is the distance of a code defined by a symmetry? A lower bound is known in several forms. Only symmetric errors can go undetected, so the code detects every error of degree lower than that of the first symmetric one. This bound need not be tight. The first symmetric error could happen to act trivially on the code space, and the code would then have a larger distance than its symmetry suggests. We refer to such a gain as \emph{accidental distance}.

We answer this question for finite symmetry groups and large systems. The systems we consider are a spin $j$, with the collective operators $J_x$, $J_y$, $J_z$, a fixed number $N$ of bosons in $n$ modes, with the number-conserving bilinears $a_i^\dagger a_j$, and more generally an irreducible representation of a compact connected Lie group $G$ with its generators (Section~\ref{sec:setting}). We call a representation \emph{generic} if its highest weight is regular (Section~\ref{sec:setting}). Every spin is generic, and the bosonic representations are generic only for two modes. The errors are the polynomials in the collective operators, graded by their degree. A code is given by a finite subgroup $K\subset G$ and a one-dimensional character $\chi$ of $K$. Its code space is the \emph{symmetry sector}, the space of all states on which every $k\in K$ acts by the phase $\chi(k)$, and its \emph{distance} $d$ is the smallest degree of an error that the code does not detect. For a spin this is the spin distance of \cite{KubischtaTeixeira2023,KubischtaTeixeira2025PI}, and a code of spin distance $d$ corresponds to a permutation-invariant code of distance $d$ on $2j$ qubits \cite{KubischtaTeixeira2025PI}. For bosons a code of distance $d$ corrects the loss of $d-1$ particles (Remark~\ref{rem:loss}). A single oscillator mode, whose errors are generated by $a$ and $a^\dagger$ separately, and codes without a fixed number of bosons are outside this setting.

The answer is a classical number. A large system has a classical phase space, which is the unit sphere for a spin and the set $\CP^{n-1}$ of the single-particle states $\psi\in\C^n$ of unit length, taken up to a phase, for bosons. The collective operators correspond to the coordinates $x$, $y$, $z$ of a point on the sphere, respectively to the functions $\bar\psi_i\psi_j$, and an error of degree $t$ corresponds to a polynomial of degree at most $t$ in these functions. We define the \emph{classical distance} $\dcl$ of a finite group $K$ as the lowest degree of such a polynomial that is invariant under $K$ and not constant on the phase space. For the rotation group of the tetrahedron, for example, $\dcl=3$, because $xyz$ is invariant and every invariant polynomial of degree one or two is constant on the sphere.

\begin{theorem}[informal version of Theorems~\ref{thm:exact}, \ref{thm:su2}, \ref{thm:symmetric}, \ref{thm:general}, \ref{thm:su2cap} and Corollary~\ref{cor:symbolic}]\label{thm:informal}
Let $K$ be a finite group of symmetries with classical distance $\dcl$, and consider a symmetry sector of $K$ that is a code.
\begin{enumerate}[label=\textup{(\roman*)},leftmargin=*]
\item For a spin the distance of the code equals $\dcl$ at every spin.
\item For $N$ bosons in $n$ modes the distance is at least $\dcl$ at every $N$, and it equals $\dcl$ for all sufficiently large $N$.
\item For the generic representations of a compact connected Lie group the distance is at least $\dcl$ at every system size, and it equals $\dcl$ for all sufficiently large systems.
\end{enumerate}
\end{theorem}

\begin{figure*}[t]
\centering
\includegraphics[width=0.92\textwidth]{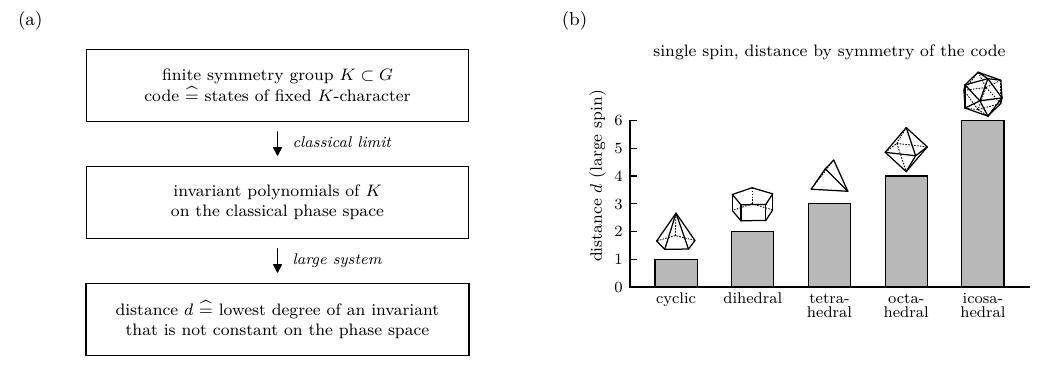}
\caption{The main result. (a) For a large system the distance of a symmetry-sector code is fixed by the classical invariants of its symmetry group $K$. For generic and for bosonic representations it equals the lowest degree of a $K$-invariant polynomial that is not constant on the phase space. For generic representations these are the invariants that are not functions of the Casimirs (Lemma~\ref{lem:regular}). (b) For a single spin this gives distance $1$, $2$, $3$, $4$, $6$ for cyclic, dihedral, tetrahedral, octahedral and icosahedral symmetry, and nothing else, at every spin at which the sector is a code (Theorem~\ref{thm:su2cap}).}
\label{fig:overview}
\end{figure*}

The distance of a large symmetry sector can thus be computed from the invariant polynomials of the group before any state is written down, and it does not depend on the character $\chi$ (Fig.~\ref{fig:overview}). We call it the \emph{limiting distance} of the sectors of $K$. Section~\ref{sec:setting} defines the classical distance for a general group, where it is written $\dcl(K,\Orb)$ with the phase space $\Orb$, together with a second number $\dcl(K)\le\dcl(K,\Orb)$ that does not refer to the phase space. The two agree for generic representations (Lemma~\ref{lem:regular}), and for representations that are neither generic nor bosonic they are a lower and an upper bound for the distance of large systems (Theorem~\ref{thm:general}).

The proof has three steps, which we illustrate for the space $M$ of the states of an integer spin $j$ that are invariant under the rotation group $T$ of the tetrahedron. First, let $\pi_j(k)$ be the operator by which a rotation $k$ acts on the spin. The projector $P$ onto $M$ satisfies $\pi_j(k)P=P=P\pi_j(k)$ for every $k\in T$, so that $PXP=P\bar XP$ for every error $X$ and its average $\bar X$ over the group. Only errors that commute with the group have to be examined (Lemma~\ref{lem:compression}). Second, these errors are the symmetrizations of the invariant polynomials, in which a monomial is replaced by the average of the corresponding product of spin operators over all orderings. Up to degree two the invariants of $T$ are the constants and $x^2+y^2+z^2$, whose symmetrization is the Casimir operator $J_x^2+J_y^2+J_z^2=j(j+1)$, a number. Every error of degree at most two is therefore detected, and $d\ge3$ (Theorem~\ref{thm:exact}). Third, the symmetrization $F$ of $xyz$ commutes with $P$, so the code detects $F$ only if the variance of $F$ on $M$ vanishes. The moments of $F/j^3$ on $M$ agree with its moments on the whole spin up to terms of order $1/j$, because the other group elements contribute oscillating sums (Proposition~\ref{prop:trace}), and on the whole spin $F/j^3$ behaves for large $j$ like the function $xyz$ on the unit sphere (Lemma~\ref{lem:diagonal}), whose variance is $1/105>0$. Hence $F$ is not detected and $d=3$ for large $j$ (Theorem~\ref{thm:su2}). An explicit estimate gives this for all $j\ge424$ (Theorem~\ref{thm:effective}), and a different argument, which reduces $F$ to a tridiagonal matrix, for every spin at which $M$ is a code (Theorem~\ref{thm:su2cap}). For a general group the sphere is replaced by the phase space and the eigenbasis of $J_z$ by coherent states (Section~\ref{sec:asymptotic}).

\begin{table}[t]
\caption{Largest limiting distance of the symmetry sectors of a finite group $K$ and the symmetry that attains it. For a single spin the value bounds the distance of every sector at every spin. In the other rows the limit is reached above a system size that depends on $K$, for $\SU(n)$, $n\ge3$, without a bound uniform in $K$, and for $\SU(3)$ and $\SU(5)$ smaller systems can exceed the entry of the table (Propositions~\ref{prop:accident} and \ref{prop:monomial}). The row for $\SU(3)$ holds for all representations of this group, the rows for $\SU(4)$, $\SU(5)$ and general $G$ for generic ones. In the last row $G$ is connected and non-abelian.}
\label{tab:caps}
\centering\small\setlength{\tabcolsep}{3pt}
\begin{tabular}{@{}lcll@{}}
\toprule
system & $\lim d$ & symmetry & statement\\
\midrule
single spin, $\SU(2)$ & $6$ & icosahedral & Thm.~\ref{thm:su2cap}\\
$\SU(3)$ & $4$ & Valentiner, $3.A_6$ & Thm.~\ref{thm:su3cap}\\
$\SU(4)$ & $4$ & App.~\ref{subsec:values} & Thm.~\ref{thm:su4}\\
$\SU(5)$ & $3$ & App.~\ref{subsec:values} & Thm.~\ref{thm:su5}\\
bosons in $n$ modes & $6$ & $n=2,6,12$ & Thm.~\ref{thm:symcap}\\
compact $G$ & finite & & Thm.~\ref{thm:finitecap}\\
\bottomrule
\end{tabular}
\end{table}

Because every finite group has invariant polynomials of low degree, the limiting distances are bounded (Table~\ref{tab:caps}, Section~\ref{sec:caps}). For a single spin, $d\in\{1,2,3,4,6\}$ at every spin at which the sector is a code, according to whether $K$ is cyclic, dihedral, tetrahedral, octahedral or icosahedral (Theorem~\ref{thm:su2cap}). For $\SU(3)$ the largest limiting distance is $4$, and only the Valentiner group $3.A_6$ attains it (Theorem~\ref{thm:su3cap}). For $N$ bosons in $n$ modes it is at most $6$ for every $n$, and at most $4$ unless $n\in\{2,6,12\}$, which follows from the classification of Guralnick and Tiep \cite{GuralnickTiep2008} (Theorem~\ref{thm:symcap}). For every compact connected non-abelian Lie group the limiting distance in generic representations is bounded by a constant of the group (Theorem~\ref{thm:finitecap}). If $K$ is a unitary $t$-group, that is, a finite group of unitary matrices that forms a unitary $t$-design, its classical distance is at least $t+1$ (Corollary~\ref{cor:design}). For generic representations we conjecture equality (Conjecture~\ref{conj:design}) and prove it for groups of $n\times n$ matrices with $n\le5$, for the qubit Clifford groups and for the unitary $2$-groups in Clifford groups of odd prime-power dimension. With the classification of unitary $t$-groups \cite{BannaiNavarroRizoTiep2020} the conjecture gives the cap $4$ for every $\SU(n)$, $n\ge3$, in generic representations.

These bounds concern full sectors of large systems. For $\SU(n)$ with $n\ge3$ the equality can fail in small systems, and the size at which it sets in is not bounded as $K$ varies. In suitable generic representations the sectors of sufficiently large monomial groups have distance at least $4$ whenever they are codes, although their classical distance is $2$, and for bosons in three modes there are sectors of distance $6$ although the classical distance of the group is $1$ (Propositions~\ref{prop:accident} and \ref{prop:monomial}). The spaces on which $K$ acts by an irreducible representation of higher dimension are subsystem codes and obey the same bounds for large systems (Theorems~\ref{thm:isotypes} and \ref{thm:isotypesgeneral}). A proper subspace of a sector does not. Its distance is always the degree of an invariant, and for large systems a sector contains codes of arbitrarily large distance (Section~\ref{sec:beyond}). In all $411$ computed spin codes with dihedral ($D_3$, $D_4$), tetrahedral, octahedral or icosahedral symmetry and all $129$ computed $\SU(3)$ codes of the six primitive groups the distance equals the classical distance already at the smallest system for which the sector is a code, and among the $1179$ subsystem codes computed for a spin exactly three exceed their classical value, which we explain by an exact formula (Section~\ref{sec:numerics}, Appendix~\ref{subsec:exceptional}).

The lower bound is not new in spirit. For the trivial character and $\SU(2)$ it is the anticoherence of spaces of point-group invariants \cite{PereiraPaulPaddock2017}. Kubischta and Teixeira \cite{KubischtaTeixeira2024} prove $d\ge t+1$ for twisted unitary $t$-groups acting logically on a covariant code, and Corollary~\ref{cor:design} is the version for $t$-groups acting as stabilizers. Read, Serrano-Ens\'astiga and Martin \cite{ReadSerranoMartin2026} show that one-dimensional symmetry sectors of a finite subgroup satisfy the Knill--Laflamme conditions for an error set whenever the subgroup is a decoupling group for it. Their spin examples, with dihedral, tetrahedral and octahedral symmetry, identify the spins $6$ and $12$ at which the first tetrahedral and octahedral code spaces occur, and they note that for spins this sufficient condition stops at the icosahedral group and that for arbitrary two-qutrit errors no group among those they consider satisfies it. Bradshaw, LaBorde and Montero \cite{BradshawLaBordeMontero2025} study the invariant subspace of a general finite group with the other isotypes as syndromes, Herbert, Gross and Newman \cite{HerbertGrossNewman2023} construct qutrit codes in $\SU(3)$ representations, and Kubischta and Teixeira \cite{KubischtaTeixeira2025,KubischtaTeixeira2026} bound the dimension of codes of given distance in a fixed small representation by linear and semidefinite programming. What these works do not contain, as far as we can see, is the converse, namely that the invariant of lowest degree actually acts non-trivially on the sector, so that the distance equals the invariant-theoretic value. The limit of large representations and higher-dimensional isotypes read as subsystem codes are not treated there either.

Giannisis Manes, Subramanian and Jiang \cite{ManesSubramanianJiang2026} study loss codes in two bosonic modes at fixed photon number, that is, codes in a spin (Remark~\ref{rem:loss}). They construct codes with binary tetrahedral and octahedral symmetry up to distance $10$ and bound the distance by linear programming. The codes of this family carry a two-dimensional irreducible representation of the group, and the distance of a symmetry sector and the limit of large photon number are not treated there. Aydin, Albert and Barg \cite{AydinAlbertBarg2026} construct codes in irreducible representations of $\SU(q)$ whose distance grows with the particle number. For a fixed finite group and large $N$ such distances are not available in a symmetry sector, but they are available in its subspaces (Section~\ref{sec:beyond}). The title alludes to GKP codes, where the protection is governed by the length of the shortest vector of the dual lattice $\Lambda^\perp$ outside the stabilizer lattice $\Lambda$, a systole. The classical distance plays this role for a finite group. The continuous-group case is the subject of work in preparation.

Section~\ref{sec:setting} fixes the setting and the two classical distances. Section~\ref{sec:exact} proves the lower bounds, Section~\ref{sec:asymptotic} the equality for large systems and Section~\ref{sec:caps} the caps on the limiting distance. Section~\ref{sec:beyond} treats codes inside a sector, Section~\ref{sec:numerics} reports the computations, and Section~\ref{sec:discussion} discusses consequences and open problems. Appendix~\ref{subsec:exceptional} contains an exact formula for the isotype of the defining representation and three exceptional subsystem codes, and Appendix~\ref{subsec:values} the caps in low dimensions and the status of the design conjecture. Appendix~\ref{app:numerics} gives the computational data used in the proofs.

\section{Setting}\label{sec:setting}

We now fix the general setting. The definitions fall into three groups, according to the role they play in the argument sketched in the introduction. The quantum side consists of the system, its errors, the code and its distance (Sections~\ref{subsec:sectors} and \ref{subsec:codes}). The classical side consists of the invariant polynomials and the two classical distances (Section~\ref{subsec:classical}). The two are connected for large systems by coherent states (Section~\ref{subsec:coherent}). The lower bounds of Section~\ref{sec:exact} use only the first two groups, and the third is needed for the upper bounds of Section~\ref{sec:asymptotic}.

\subsection{Systems and errors}\label{subsec:sectors}

Let $G$ be a compact connected Lie group with Lie algebra $\fg$, $T\subset G$ a maximal torus and $\lambda$ a dominant integral weight that is not fixed by $G$. For $N\in\N$ let $\pi_N\colon G\to\U(V_N)$ be the irreducible representation of highest weight $N\lambda$. In general we write $V(\mu)$ for the irreducible representation of highest weight $\mu$, so that $V_N=V(N\lambda)$, and $\omega_1,\dots,\omega_{n-1}$ for the fundamental weights of $\SU(n)$. The space $V_N$ is the Hilbert space of the system, and $N$ measures its size. For $G=\SU(2)$ and the highest weight $\lambda$ of the spin-$\tfrac12$ representation, $V_N$ is the spin $j=N/2$. For a spin we index all objects by $j$ instead of $N$ and write $\pi_j$, $V_j$ and, below, $\mathcal E_t(j)$ and $M_\chi(j)$. For $G=\SU(n)$ and $\lambda=\omega_1$, $V_N=\Sym^N(\C^n)$ is the space of $N$ bosons in $n$ modes (Section~\ref{subsec:symmetric}). The condition on $\lambda$ ensures that $\dim V_N\to\infty$ and that the classical phase space of Section~\ref{subsec:classical} is not a point.

We use Hermitian generators. For $X\in\fg$ the operator $\pi_N(X)$ denotes $-i$ times the differential of the representation. For a spin these are the real linear combinations of $J_x$, $J_y$, $J_z$. To speak of an error independently of the size of the system we use the universal enveloping algebra $U(\fg)$, the algebra of non-commutative polynomials in the elements of $\fg$ in which only the commutation relations of $\fg$ hold. We write $U_{\le t}(\fg)$ for the span of the products of at most $t$ elements of $\fg$. The enveloping algebra is taken over $\C$, and for $u\in U(\fg)$ we write $\pi_N(u)$ for the corresponding polynomial in the Hermitian generators (formally, $U(\fg)$ is the enveloping algebra for the bracket $-i[\,\cdot\,,\cdot\,]$, which these generators satisfy).

The error operators are filtered by their degree in the generators of $\fg$:
\[
\mathcal E_t(N)=\pi_N\big(U_{\le t}(\fg)\big)\subset\End(V_N)
\]
is the span of the products of at most $t$ generators $\pi_N(X)$, $X\in\fg$, and its elements are the errors of degree at most $t$. This degree filtration is $\Ad(G)$-invariant, closed under adjoints, and $\mathcal E_s\mathcal E_t\subset\mathcal E_{s+t}$. The first property makes the average of an error over a subgroup of $G$ an error of the same degree, which is used in Lemma~\ref{lem:compression}. The other two give the relation between detection and correction stated after Definition~\ref{def:distance}.

\subsection{Symmetry-sector codes and their distance}\label{subsec:codes}

Let $K\subset G$ be a closed subgroup, $\chi\colon K\to\U(1)$ a continuous character, $P_\chi=\int_K\overline{\chi(k)}\pi_N(k)\,dk$ the isotypic projector and $M_\chi(N)=P_\chi V_N$ the \emph{sector}. A sector with $\dim M_\chi\ge2$ is the code space of a quantum code, a \emph{symmetry-sector code}. We do not distinguish between the code and its code space.

\begin{definition}\label{def:distance}
The \emph{distance} of the sector is
\[
\begin{aligned}d(V_N,\chi)=\min\{t\ge1:\ &\exists X\in\mathcal E_t(N)\\&\text{with }P_\chi XP_\chi\notin\C P_\chi\}.\end{aligned}
\]
\end{definition}
The minimum exists for a code, because $\mathcal E_t(N)=\End(V_N)$ for large $t$. By the Knill--Laflamme conditions \cite{KnillLaflamme1997} the code detects all errors of degree $<d$ and corrects all errors of degree $\le s$ whenever $2s<d$, since $\mathcal E_s^\dagger\mathcal E_s\subset\mathcal E_{2s}$. For $G=\SU(2)$, $\mathcal E_t(j)$ is the span of the spherical tensor operators of rank at most $t$, and $d$ is the spin distance of \cite{KubischtaTeixeira2023,KubischtaTeixeira2025PI}. For $G=\SU(q)$ it is the spin distance of \cite{AydinAlbertBarg2026}. Under the Dicke bootstrap of \cite{KubischtaTeixeira2025PI} a code in spin $j$ of spin distance $d$ corresponds to a permutation-invariant code on $2j$ qubits of distance $d$. Realized with $2j$ photons in two modes, it corrects the loss of $d-1$ photons (Remark~\ref{rem:loss}).

The following lemma is the point at which invariant theory enters. Only the errors that commute with $K$ have to be examined.

\begin{lemma}[compression]\label{lem:compression}
For $X\in\End(V_N)$ let $X^K=\int_K\pi_N(k)X\pi_N(k)^{-1}dk$. Then $P_\chi XP_\chi=P_\chi X^KP_\chi$. Consequently
\[
\begin{aligned}d(V_N,\chi)=\min\{t:\ &\pi_N\big(U_{\le t}(\fg)^K\big)\text{ does not}\\&\text{act by scalars on }M_\chi\},\end{aligned}
\]
where $U_{\le t}(\fg)^K$ is the space of $\Ad(K)$-invariants.
\end{lemma}
\begin{proof}
$\pi_N(k)P_\chi=\chi(k)P_\chi$, hence $P_\chi XP_\chi=P_\chi\pi_N(k)^{-1}\pi_N(k)X\pi_N(k)^{-1}\pi_N(k)P_\chi=P_\chi\,\pi_N(k)X\pi_N(k)^{-1}P_\chi$. Average over $K$. Averaging commutes with $\pi_N$, so $\mathcal E_t(N)^K=\pi_N(U_{\le t}(\fg)^K)$.
\end{proof}

\subsection{Invariant polynomials and two classical distances}\label{subsec:classical}

The classical counterpart of an error of degree $t$ is a polynomial of degree $t$. We identify $\fg$ with $\fg^*$ by an invariant inner product. The elements of the symmetric algebra $S=\Sym(\fg)=\C[\fg^*]$, taken over $\C$ and graded by the degree, $S=\bigoplus_kS^k$, are then the polynomial functions on $\fg^*$. The \emph{symmetrization map} $\sym\colon S\to U(\fg)$ replaces a monomial by the average of the corresponding products over all orderings. It is a $G$-equivariant linear isomorphism with $\sym(S^{\le t})=U_{\le t}(\fg)$ (Poincar\'e--Birkhoff--Witt theorem), so that the $K$-invariant errors of degree at most $t$ are the operators $\pi_N(\sym f)$ with $f$ a $K$-invariant polynomial of degree at most $t$. A polynomial $f\in S$ is evaluated on $\fg^*$ in accordance with the convention for the generators, so that real $f$ give Hermitian $\pi_N(\sym f)$. The map $\sym$ sends the invariants $S^G=\C[c_1,\dots,c_r]$ (Chevalley \cite{Chevalley1955}) onto the center $Z(U(\fg))=U(\fg)^G$, which acts on every $V_N$ by scalars. Polynomials that are invariant under all of $G$ thus give errors that every code detects, and what matters is the first invariant of $K$ beyond them.

The classical phase space of the systems $V_N$ is the coadjoint orbit $\Orb=\Orb_\lambda=G\cdot\lambda\subset\fg^*$. It is the sphere for a spin and $\CP^{n-1}$ for bosons in $n$ modes.

\begin{definition}\label{def:dcl}
For a closed subgroup $K\subset G$ put
\[
\begin{aligned}m_K(k)&=\dim (S^k)^K-\dim(S^k)^G\quad(k\ge1),\\ \dcl(K)&=\min\{k\ge1:\ m_K(k)>0\},\end{aligned}
\]
and for a coadjoint orbit $\Orb$
\[
\begin{aligned}\dcl(K,\Orb)=\min\{k\ge1:\ &\exists f\in(S^k)^K\\&\text{with }f|_\Orb\text{ non-constant}\}.\end{aligned}
\]
\end{definition}
For finite $K$ the numbers $\dim(S^k)^K$ are the coefficients of Molien's series \cite{Molien1897}
\[\frac1{\abs K}\sum_{k\in K}\frac1{\det(1-t\Ad(k))},\]
and $\dim(S^k)^G$ is the number of monomials of degree $k$ in the generators of $S^G$ (the Casimirs and, if $G$ is not semisimple, the linear functions on the center). The function $m_K$ is the \emph{Molien excess}. Both minima exist for finite $K$. The invariants of a finite group separate its orbits, and $\Orb$ is infinite, so some homogeneous $K$-invariant is not constant on $\Orb$, and it is not $G$-invariant. Moreover $\dcl(K)\le\dcl(K,\Orb)$, because a $K$-invariant of degree $k<\dcl(K)$ is $G$-invariant, hence constant on $\Orb$. For a closed subgroup $K$ we put $\dcl(K)=\infty$, respectively $\dcl(K,\Orb)=\infty$, if there is no such invariant. If $\dcl(K)=\infty$, no sector of $K$ has dimension $\ge2$ (proof of Theorem~\ref{thm:exact}).

\begin{example}[$\SU(2)$]\label{ex:su2}
For $G=\SU(2)$, $S^k(\fsu(2))=\bigoplus_{\ell\le k,\ \ell\equiv k\ (2)}H_\ell$ with $H_\ell$ the harmonic polynomials of degree $\ell$ on $\R^3$, and $S^G=\C[r^2]$. Hence $m_K(k)=\sum_{1\le\ell\le k,\ \ell\equiv k\,(2)}\dim H_\ell^{\bar K}$, where $\bar K\subset\SO(3)$ is the image of $K$, and $\dcl(K)$ is the smallest degree of a non-constant $\bar K$-invariant spherical harmonic. Since harmonic polynomials restrict injectively to the sphere, $\dcl(K,S^2)=\dcl(K)$.
\end{example}

\begin{lemma}[regular orbits]\label{lem:regular}
If $\lambda$ is regular, then $\dcl(K,\Orb_\lambda)=\dcl(K)$ for every closed $K\subset G$ (both sides may be $\infty$).
\end{lemma}
\begin{proof}
By Kostant \cite{Kostant1963}, $S=S^G\otimes\mathcal H$ as graded $G$-modules, with $\mathcal H=\bigoplus_m\mathcal H^m$ the harmonic polynomials, and for regular $\lambda$ restriction to the complex orbit $G_\C\cdot\lambda$ is injective on $\mathcal H$. Since the compact orbit $\Orb_\lambda$ is Zariski dense in $G_\C\cdot\lambda$, restriction to $\Orb_\lambda$ is injective on $\mathcal H$ as well. (If $\fg$ has a center $\mathfrak z$, $\mathcal H$ is the space of harmonic polynomials of the semisimple part, and $S^G$ contains $S(\mathfrak z)$, whose elements are constant on $\Orb_\lambda$.) Let $k=\dcl(K)$ and $f\in(S^k)^K$ with $f|_\Orb$ constant. Write $f=\sum_{m\le k}f_m$ with $f_m\in(S^G)^{k-m}\otimes\mathcal H^m$. The decomposition is $G$-equivariant, so $f_m\in(S^G)^{k-m}\otimes(\mathcal H^m)^K$. For $1\le m<k$ we have $(\mathcal H^m)^K\subset(S^m)^K=(S^m)^G$, and $\mathcal H^m\cap S^G=0$, so $f_m=0$. Hence $f=f_0+h$ with $f_0\in S^G$ and $h\in(\mathcal H^k)^K$. Then $h|_\Orb$ is constant, and since $1\in\mathcal H^0$ and restriction is injective on $\mathcal H$, $h=0$. So every $f\in(S^k)^K\setminus S^G$ is non-constant on $\Orb$, i.e.\ $\dcl(K,\Orb)\le k$.
\end{proof}

For non-regular orbits the two distances can differ. For the minimal orbit $\CP^{n-1}$ of $\SU(n)$ we handle this in Section~\ref{subsec:symmetric} by an exact symbol calculus. For finite $K$ the two distances coincide for $n\le3$, and they can differ for $n\ge4$ (Section~\ref{subsec:symcap}).

\subsection{Coherent states and the classical limit}\label{subsec:coherent}

For large $N$ the system $V_N$ becomes classical, with phase space $\Orb$ and with $1/N$ in the role of Planck's constant. We use this only through the following elementary objects, which enter in Section~\ref{sec:asymptotic}. Let $\mu$ be the normalized Liouville probability measure on $\Orb$ and $v_N\in V_N$ a highest weight vector. The \emph{coherent states} \cite{Perelomov1986} are $\ket{x}=\pi_N(g)v_N$ for $x=g\cdot\lambda$, defined up to phase. They satisfy the resolution of the identity $\int_\Orb\ket x\bra x\,d\mu_N(x)=1$ with $d\mu_N=\dim V_N\,d\mu$, and $\abs{\braket xy}_N=\abs{\braket xy}_1^N$ because $V_N\subset V_1^{\otimes N}$ with $v_N=v_1^{\otimes N}$. The first property turns traces into integrals over the phase space, and the second makes coherent states at different points orthogonal in the limit. For a bounded function $h$ on $\Orb$ the \emph{Toeplitz operator} is $T_N(h)=\int_\Orb h(x)\ket x\bra x\,d\mu_N(x)$. It satisfies $\norm{T_N(h)}\le\norm h_\infty$ and $\tr T_N(h)=\dim V_N\int_\Orb h\,d\mu$.

\section{Lower bounds at every system size}\label{sec:exact}

The lower bound needs only the compression lemma and the symmetrization map, and it holds at every system size. For bosons the symbol calculus of Section~\ref{subsec:symmetric} sharpens it to the classical distance on the phase space.

\begin{theorem}[invariant-theoretic bound]\label{thm:exact}
Let $K\subset G$ be closed, $\chi$ a character of $K$ and $N\ge1$ with $\dim M_\chi(N)\ge2$. Then
\[
d(V_N,\chi)\ \ge\ \dcl(K).
\]
\end{theorem}
\begin{proof}
Let $t<\dcl(K)$. By $G$-equivariance of $\sym$, $U_{\le t}(\fg)^K=\sym\big((S^{\le t})^K\big)$, and $(S^{\le t})^K=(S^{\le t})^G$ because $m_K(k)=0$ for all $k\le t$. Hence $U_{\le t}(\fg)^K=\sym((S^{\le t})^G)\subset Z(U(\fg))$ acts on $V_N$ by scalars, and so does its compression to $M_\chi$. By Lemma~\ref{lem:compression}, $P_\chi XP_\chi\in\C P_\chi$ for all $X\in\mathcal E_t(N)$.
\end{proof}

The bound does not depend on $N$, on the orbit, or on the character. It is the ``free distance'' of a symmetry sector, that is, everything the branching rules give without any computation on the sector itself.

\begin{corollary}[design bound]\label{cor:design}
Let $G=\SU(n)$ and let $K\subset\U(n)$ be a unitary $t$-group \cite{BannaiNakaharaZhaoZhu2019,BannaiNavarroRizoTiep2020}, i.e.\ $\abs K^{-1}\sum_{k\in K}\abs{\tr k}^{2s}=\int_{\U(n)}\abs{\tr u}^{2s}du$ for $s\le t$. Then $m_K(k)=0$ for $k\le t$ for the adjoint action of $K$. Hence $\dcl(K')\ge t+1$ for $K'=(K\cdot\U(1))\cap\SU(n)$, and every sector of $K'$ in every irreducible representation of $\SU(n)$ has $d\ge t+1$.
\end{corollary}
\begin{proof}
The design condition says that $K$ and $\U(n)$ have the same invariants in $V^{\otimes s}\otimes V^{*\otimes s}=\End(V)^{\otimes s}$ for $s\le t$, where $V=\C^n$. Now $S^k(\fsu(n)_\C)\subset\End(V)^{\otimes k}$ as a $\U(n)$-submodule (symmetric tensors of traceless matrices), so $(S^k)^K=(S^k)^{\U(n)}=(S^k)^{\SU(n)}$ for $k\le t$. The adjoint action factors through $\PU(n)$, so scalars in $K$ play no role, and Theorem~\ref{thm:exact} applies.
\end{proof}

Corollary~\ref{cor:design} is the stabilizer counterpart of the bound of Kubischta and Teixeira for twisted unitary $t$-groups acting by logical gates \cite{KubischtaTeixeira2024}. On regular orbits it is sharp for large systems in all computed cases (Theorem~\ref{thm:general}, Conjecture~\ref{conj:design}), while on the minimal orbit it can be far from sharp (Section~\ref{subsec:symcap}).

\subsection{An exact symbol calculus for symmetric powers}\label{subsec:symmetric}

For $G=\SU(n)$, $\lambda=\omega_1$, $V_N=\Sym^N(\C^n)$ and $\Orb=\CP^{n-1}$, the degree filtration coincides exactly with Toeplitz quantization of polynomials, which upgrades Theorem~\ref{thm:exact} to the orbit distance. Realize $\Sym^N(\C^n)$ as the $N$-particle space of $n$ bosonic modes $a_i,a_i^\dagger$, so that the matrix units $E_{ij}\in\mathfrak{gl}(n)$ act as $a_i^\dagger a_j$ (this is $\pi_N(iE_{ij})$ in the convention $\pi_N=-i\,d\pi_N$) and $\sum_ia_i^\dagger a_i=N$. The errors of degree $\le t$ are thus the polynomials of degree $\le t$ in the bilinears $a_i^\dagger a_j$. Coherent states are $\ket{\psi^{\otimes N}}$ for unit vectors $\psi$, $d\nu$ the $\U(n)$-invariant probability measure on the unit sphere, $D_N=\dim\Sym^N(\C^n)$, and for a function $h$ on $\CP^{n-1}$
\[
T_N(h)=D_N\!\int\! h(\psi)\,\ket{\psi^{\otimes N}}\bra{\psi^{\otimes N}}\,d\nu(\psi),\quad T_N(1)=1 .
\]
Let $\Pol_{\le t}$ be the space of restrictions to $\CP^{n-1}\subset\fsu(n)^*$ of polynomials of degree $\le t$. It is spanned by the monomials $\bar\psi_I\psi_J=\prod_{s=1}^k\bar\psi_{i_s}\psi_{j_s}$ with $k\le t$ (the entries of $\rho=\ket\psi\bra\psi$), and $\Pol_{\le t}=\bigoplus_{k\le t}H_k$ with $H_k\cong V(k\omega_1+k\omega_{n-1})$ the ``bidegree $(k,k)$'' harmonics, multiplicity-free.

\begin{proposition}[symbol calculus on $\Sym^N$]\label{prop:symbol}
For every $t\le N$ the map $T_N\colon\Pol_{\le t}\to\End(\Sym^N(\C^n))$ is injective, $\SU(n)$-equivariant, and
\[
T_N(\Pol_{\le t})=\mathcal E_t(N).
\]
Explicitly, $T_N(\bar\psi_I\psi_J)=c_{N,k}\,a_J a_I^\dagger$ with $a_J=\prod_sa_{j_s}$, $a_I^\dagger=\prod_sa_{i_s}^\dagger$ and $c_{N,k}=D_N\,N!/(D_{N+k}\,(N+k)!)>0$.
\end{proposition}
\begin{proof} We first prove the formula. By Schur's lemma $\int(\ket\psi\bra\psi)^{\otimes M}d\nu=P_M/D_M$ with $P_M$ the projector onto $\Sym^M\subset(\C^n)^{\otimes M}$. For $e_I=e_{i_1}\otimes\dots\otimes e_{i_k}$ one has $(\bra{e_J}\otimes1)\ket{\psi^{\otimes(N+k)}}=\psi_J\ket{\psi^{\otimes N}}$, hence
\[
T_N(\bar\psi_I\psi_J)=\frac{D_N}{D_{N+k}}\,(\bra{e_J}\otimes1)P_{N+k}(\ket{e_I}\otimes1)\Big|_{\Sym^N}.
\]
On symmetric tensors $P_{M+1}(e_i\otimes v)=(M+1)^{-1/2}a_i^\dagger v$ and $(\bra{e_j}\otimes1)w=M^{-1/2}a_jw$ for $w\in\Sym^M$. Iterating gives $(\bra{e_J}\otimes1)P_{N+k}(\ket{e_I}\otimes1)v=\big(N!/(N+k)!\big)\,a_Ja_I^\dagger v$.

Next we determine the image. The anti-normally ordered monomials $a_Ja_I^\dagger$ of degree $k\le t$ and the products $E_{i_1j_1}\cdots E_{i_kj_k}$ of $k\le t$ bilinears span the same space. Indeed $a_ja_i^\dagger=a_i^\dagger a_j+\delta_{ij}$, and reordering a product of $k$ bilinears into anti-normal form, or an anti-normal monomial into bilinears, produces only terms of lower degree, so induction on $k$ applies. Hence $T_N(\Pol_{\le t})=\mathcal E_t(N)$.

It remains to prove injectivity. The \emph{covariant symbol} $\sigma_N\colon\End(\Sym^N)\to C(\CP^{n-1})$, $\sigma_N(A)(\psi)=\me{\psi^{\otimes N}}{A}{\psi^{\otimes N}}$, is injective (the vectors $\psi^{\otimes N}\otimes\bar\psi^{\otimes N}$ span $\Sym^N\otimes\overline{\Sym^N}$), $\SU(n)$-equivariant, and $T_N$ is its adjoint, that is, $\tr(A^\dagger T_N(h))=D_N\int\overline{\sigma_N(A)}\,h\,d\nu$. Since $\End(\Sym^N)=\bigoplus_{k\le N}V(k\omega_1+k\omega_{n-1})$ multiplicity-free, $\sigma_N$ maps the $k$-th summand isomorphically onto $H_k$ for $k\le N$, so $T_N\colon\Pol_{\le N}\to\End(\Sym^N)$ is bijective and $T_N(H_k)$ is the $k$-th summand. In particular $T_N$ is injective on $\Pol_{\le t}$ and $\mathcal E_t(N)=\bigoplus_{k\le t}V(k\omega_1+k\omega_{n-1})$ for $t\le N$.
\end{proof}

\begin{lemma}[classical distance on the minimal orbit]\label{lem:minimal}
For a closed subgroup $K\subset\SU(n)$, $\dcl(K,\CP^{n-1})=\min\{k\ge1:H_k^K\ne0\}$ (both sides are $\infty$ if there is no such $k$).
\end{lemma}
\begin{proof}
Let $k_0$ be the minimum on the right. Restriction to $\CP^{n-1}$ is equivariant and maps the polynomials of degree $\le t$ onto $\Pol_{\le t}=\bigoplus_{k\le t}H_k$. If $f\in(S^k)^K$ with $k<k_0$, its restriction lies in $\bigoplus_{k'\le k}H_{k'}^K=H_0=\C$, so $f$ is constant on the orbit. Conversely, let $0\ne h\in H_{k_0}^K$, and let $P$ be a polynomial of degree $\le k_0$ that restricts to $h$. Averaging over $K$, we may take $P$ invariant under $K$. Its homogeneous components are $K$-invariant, and those of degree $<k_0$ are constant on the orbit by the first part. So the component of degree $k_0$ restricts to $h$ plus a constant, which is not constant.
\end{proof}

\begin{corollary}\label{cor:symbolic}
Let $K\subset\SU(n)$ be closed, $\chi$ a character and $N\ge\dcl(K,\CP^{n-1})-1$ with $\dim M_\chi(N)\ge2$. Then
\[
d(\Sym^N(\C^n),\chi)\ \ge\ \dcl(K,\CP^{n-1})\ \ge\ \dcl(K).
\]
\end{corollary}
\begin{proof}
Let $t<\dcl(K,\CP^{n-1})$, $t\le N$, and $X\in\mathcal E_t(N)^K$. By Proposition~\ref{prop:symbol}, $X=T_N(f)$ for a unique $f\in\Pol_{\le t}$. Uniqueness and equivariance force $f$ to be $K$-invariant. Averaging over $K$ a polynomial of degree $\le t$ that restricts to $f$ gives a $K$-invariant one, whose homogeneous components are $K$-invariant of degree $<\dcl(K,\CP^{n-1})$ and therefore constant on $\CP^{n-1}$. Hence $f$ is constant and $X=T_N(c)=c$. Apply Lemma~\ref{lem:compression}.
\end{proof}

The hypothesis on $N$ is satisfied whenever a sector has dimension at least two. Indeed $\End(\Sym^N(\C^n))=\mathcal E_N(N)\cong\bigoplus_{k\le N}H_k$ by Proposition~\ref{prop:symbol}, so for $N<\dcl(K,\CP^{n-1})$ the only $K$-invariant operators are the scalars by Lemma~\ref{lem:minimal}, $\Sym^N(\C^n)$ is irreducible under $K$, and no sector has dimension $\ge2$. A code $M_\chi(N)$ therefore exists only for $N\ge\dcl(K,\CP^{n-1})$.

\begin{remark}[particle loss]\label{rem:loss}
For bosons the distance has a second meaning. The errors in $\mathcal E_t(N)$ conserve the number of particles, yet they also determine how many lost particles a code can correct. A subspace $C\subset\Sym^N(\C^n)$ with projector $P_C$ corrects the loss of up to $t$ particles, that is, the errors $a_J=\prod_sa_{j_s}$ with at most $t$ factors, if and only if it detects $\mathcal E_t(N)$. Indeed, the Knill--Laflamme conditions for these errors are $P_Ca_I^\dagger a_JP_C\in\C P_C$ for all $I$, $J$ of length at most $t$. If $I$ and $J$ have different lengths, $a_I^\dagger a_J$ changes the number of particles and its compression to $C$ vanishes. The normally ordered monomials $a_I^\dagger a_J$ with $I$, $J$ of the same length $k\le t$ span $\mathcal E_t(N)$, by the reordering argument in the proof of Proposition~\ref{prop:symbol}. A code of distance $d$ in $\Sym^N(\C^n)$ therefore corrects the loss of $d-1$ particles and not of $d$. If all modes have the same loss rate, the Kraus operators of the loss channel are, on the $N$-particle space, proportional to the $a_J$. For two modes this is the correspondence between spin codes and loss codes of fixed photon number \cite[Lemma~1]{ManesSubramanianJiang2026}. For general $n$ compare \cite[Secs.~V and VI]{AydinAlbertBarg2026}, where the same conditions also describe deletions in permutation-invariant codes.
\end{remark}

\begin{remark}[product formula]\label{rem:product}
Proposition~\ref{prop:symbol} also gives the product formula $T_N(f)T_N(g)=T_N(fg)+O(1/N)$ on $\CP^{n-1}$ by elementary means. Reordering $a_Ja_I^\dagger a_{J'}a_{I'}^\dagger$ into anti-normal form produces the monomial $a_{JJ'}a_{II'}^\dagger$ plus contractions of degree $\le k+k'-1$, and $c_{N,k}c_{N,k'}/c_{N,k+k'-1}=O(1/N)$ while $c_{N,k}c_{N,k'}/c_{N,k+k'}=1+O(1/N)$. This is used in Section~\ref{subsec:symmetric-asymptotic}.
\end{remark}

\section{Equality for large systems}\label{sec:asymptotic}

Throughout this section $K$ is finite. The statement to be proved is that the lowest-degree $K$-invariant which is non-constant on the orbit acts non-scalarly on every sector once $N$ is large. If a Hermitian $K$-invariant error is a scalar on a sector, its variance on the sector vanishes. We show that for a suitable invariant of lowest degree this variance is positive for large $N$.

The upper bound rests on a trace formula. For a $K$-invariant operator $F$ we have $\tr(P_\chi F^m)=\abs{K}^{-1}\sum_{k\in K}\overline{\chi(k)}\tr(\pi_N(k)F^m)$. The elements acting trivially on $\Orb$ contribute $\tr(F^m)$, and every other element contributes $o(\dim V_N)$ because $\pi_N(k)$ oscillates against the smooth diagonal of $F^m$. Hence the spectral moments of $F$ on the sector are those on the whole space up to lower order, and the variance of the lowest-degree invariant on the sector converges to its classical variance $\int_\Orb(f-\bar f)^2$, which is positive by definition of $\dcl(K,\Orb)$. For $\SU(2)$ the oscillation estimate is an exponential sum over the $J_z$ eigenbasis and everything is explicit. For general $G$ it follows from an elementary concentration estimate. The operator $\pi_N(u)/N^D$ maps a coherent state $\ket x$ to $p_u(x)\ket x$ up to $O(N^{-1/2})$ (Lemma~\ref{lem:coherent}), and coherent states at different points become orthogonal. We use no Toeplitz calculus beyond the elementary one on $\Sym^N(\C^n)$.

We first treat a single spin, where every estimate is explicit (Sections~\ref{subsec:su2} and \ref{subsec:allspins}), then bosons (Section~\ref{subsec:symmetric-asymptotic}) and general groups (Section~\ref{subsec:general}). Section~\ref{subsec:small} shows that the restriction to large systems is necessary for $\SU(n)$, $n\ge3$, and Sections~\ref{subsec:isotypes} and \ref{subsec:below} extend the results to subsystem codes.

\subsection{An elementary proof for \texorpdfstring{$\SU(2)$}{SU(2)}}\label{subsec:su2}

Let $j\in\tfrac12\N$, $\pi_j\colon\SU(2)\to\U(V_j)$ the spin-$j$ representation (Section~\ref{subsec:sectors}), $\ket{j,m}$ the eigenbasis of $J_z$, $J_\pm=J_x\pm iJ_y$. For a non-commutative polynomial $p$ in three variables, homogeneous of degree $D$, write $p(J)$ for the operator obtained by substituting $J_x,J_y,J_z$, $p_{\rm cl}$ for its commutative image, a polynomial on $\R^3$, and
\[
\bar p(x)=\frac1{2\pi}\int_0^{2\pi}p_{\rm cl}\big(s\cos\varphi,\ s\sin\varphi,\ x\big)\,d\varphi
\]
with $s=\sqrt{1-x^2}$ and $x\in[-1,1]$, for the azimuthal average of $p_{\rm cl}$ on the unit sphere. Then $\int_{S^2}p_{\rm cl}\,d\sigma=\tfrac12\int_{-1}^1\bar p(x)\,dx$ for the normalized area measure $\sigma$.

\begin{lemma}[diagonal matrix elements]\label{lem:diagonal}
There is a constant $C_p$ such that for all $j\ge\tfrac12$ and all $\abs m\le j$
\[
\begin{gathered}\Big|\me{j,m}{\,p(J)/j^D\,}{j,m}-\bar p(m/j)\Big|\le\frac{C_p}{j},\\ \norm{p(J)/j^D}\le C_p .\end{gathered}
\]
The constant can be chosen as $C_p=c_D\norm p$, for a fixed norm on the non-commutative polynomials of degree $D$ and a constant $c_D$.
\end{lemma}
\begin{proof}
In $U(\fsu(2))$ write $p(J)=\sum_{a+b+c\le D}\gamma_{abc}J_+^aJ_z^bJ_-^c$ (Poincar\'e--Birkhoff--Witt). The coefficients with $a+b+c=D$ are those of $p_{\rm cl}$ in the commuting variables $z_\pm=x\pm iy$, $z$, since the associated graded algebra is $S(\fsu(2))$. The remaining coefficients are numbers independent of $j$. Because $\norm{J_\pm},\norm{J_z}\le j+1\le3j$, the terms of degree $<D$ contribute $O(1/j)$ to $p(J)/j^D$ in norm, and the norm bound follows. For the top-degree terms, $\me{j,m}{J_+^aJ_z^bJ_-^c}{j,m}=0$ unless $a=c$, and
\[
\begin{aligned}&\me{j,m}{J_+^aJ_z^bJ_-^a}{j,m}\\&\quad=(m-a)^b\prod_{i=0}^{a-1}\big(j(j+1)-(m-i)(m-i-1)\big)\\
&\quad=j^{2a+b}\Big[\Big(\frac mj\Big)^b\Big(1-\frac{m^2}{j^2}\Big)^a+O\Big(\frac1j\Big)\Big]\end{aligned}
\]
uniformly in $\abs m\le j$. On the unit sphere at height $x$ one has $z_\pm=\sqrt{1-x^2}e^{\pm i\varphi}$, so the azimuthal average of $z_+^az^bz_-^c$ is $\delta_{ac}(1-x^2)^ax^b$. Summing over the top-degree terms gives $\bar p(m/j)$. All bounds are linear in the coefficients $\gamma_{abc}$, which depend linearly on $p$. This gives $C_p\le c_D\norm p$.
\end{proof}

\begin{lemma}[exponential sums]\label{lem:expsum}
Let $\theta\in\R\setminus2\pi\Z$, $j\in\tfrac12\N$ and $q\in C^1[-1,1]$. Then
\[
\Big|\sum_{m=-j}^{j}e^{i\theta m}q(m/j)\Big|\le\frac{2\big(\norm q_\infty+2\norm{q'}_\infty\big)}{\abs{1-e^{i\theta}}},
\]
the sum running over $m\in\{-j,-j+1,\dots,j\}$.
\end{lemma}
\begin{proof}
Abel summation with the partial sums $S_m=\sum_{m'\le m}e^{i\theta m'}$, which satisfy $\abs{S_m}\le2/\abs{1-e^{i\theta}}$, and $\sum_m\abs{q((m+1)/j)-q(m/j)}\le2\norm{q'}_\infty$.
\end{proof}

We write $D_m$, $T$, $O$, $I$ for the rotation groups of a regular $m$-gon, tetrahedron, octahedron and icosahedron, and $2D_m$, $2T$, $2O$, $2I$ for their preimages in $\SU(2)$, the binary groups. In the sections on a single spin $T$ always denotes the tetrahedral group and not a maximal torus. Let $K\subset\SU(2)$ be finite, $Z_K=K\cap\{\pm1\}$, $\bar K=K/Z_K\subset\SO(3)$, and $\chi$ a character of $K$. The sector $M_\chi(j)$ is zero unless $\chi(-1)=(-1)^{2j}$ when $-1\in K$. We call such $(j,\chi)$ \emph{admissible}. Every $k\in K\setminus Z_K$ is $\exp(-i\theta_k\,n_k\cdot\sigma/2)$ with $\theta_k\in(0,4\pi)\setminus\{2\pi\}$, and we put $\kappa_K=\max_{k\notin Z_K}\abs{1-e^{i\theta_k}}^{-1}$.

\begin{proposition}[trace formula]\label{prop:trace}
Let $p$ be homogeneous of degree $D$ and $A_j=p(J)/j^D$. For admissible $(j,\chi)$,
\[
\tr(P_\chi A_j)=\frac{\abs{Z_K}}{\abs K}\,\tr(A_j)+R_j,\qquad \abs{R_j}\le C_p\,(1+\kappa_K),
\]
with $C_p$ depending only on $p$ (not on $j$, $\chi$ or $K$), and $\kappa_K=0$ if $K=Z_K$. In particular $\dim M_\chi(j)=\frac{\abs{Z_K}}{\abs K}(2j+1)+O(1)$.
\end{proposition}
\begin{proof}
$\tr(P_\chi A_j)=\abs K^{-1}\sum_{k\in K}\overline{\chi(k)}\tr(\pi_j(k)A_j)$. For $k\in Z_K$, $\pi_j(k)=\chi(k)$ by admissibility, so the term is $\tr A_j$. For $k\notin Z_K$ choose the rotation $R$ taking $n_k$ to the $z$-axis and put $\tilde p=p\circ R^{-1}$, again homogeneous of degree $D$. Then $\pi_j(R)A_j\pi_j(R)^{-1}=\tilde p(J)/j^D$ and $\pi_j(R)\pi_j(k)\pi_j(R)^{-1}=e^{-i\theta_kJ_z}$, so
\[
\begin{aligned}\tr(\pi_j(k)A_j)&=\sum_{m=-j}^{j}e^{-i\theta_km}\,\me{j,m}{\tilde p(J)/j^D}{j,m}\\
&=\sum_me^{-i\theta_km}\,\bar{\tilde p}(m/j)+\sum_me^{-i\theta_km}\,\varepsilon_m,\end{aligned}
\]
with $\abs{\varepsilon_m}\le C_{\tilde p}/j$ by Lemma~\ref{lem:diagonal}. Here $\theta_k\in(0,4\pi)\setminus\{2\pi\}$ is the $\SU(2)$ angle of $k\ne\pm1$, so $e^{i\theta_k}\ne1$. The first sum is bounded by Lemma~\ref{lem:expsum} with $q=\bar{\tilde p}$, a polynomial whose $C^1$-norm is bounded in terms of $p$ alone, and the second by $(2j+1)C_{\tilde p}/j\le4C_{\tilde p}$. The constants for $\tilde p$ are bounded in terms of $p$, because $C_{\tilde p}\le c_D\norm{\tilde p}$ (Lemma~\ref{lem:diagonal}) and the rotation $R$ ranges over a compact set. For $D=0$ the first sum is the character $\chi_j(k)=\sin((2j+1)\theta_k/2)/\sin(\theta_k/2)$, bounded by $2\kappa_K$.
\end{proof}

\begin{theorem}[$\SU(2)$]\label{thm:su2}
Let $K\subset\SU(2)$ be finite with $\bar K\ne1$, $\chi$ a character of $K$, and $\ell=\dcl(K)$ the smallest degree of a non-constant $\bar K$-invariant spherical harmonic. There is $j_0=j_0(K)$ such that for all admissible $j\ge j_0$
\[
d(V_j,\chi)=\ell .
\]
\end{theorem}
\begin{proof}
$d\ge\ell$ is Theorem~\ref{thm:exact}. For the upper bound let $h\in H_\ell$ be real, $\bar K$-invariant, with $\int_{S^2}h^2d\sigma=1$, and $F_j=\pi_j(\sym h)/j^\ell$. Since $\sym$ is $\SU(2)$-equivariant and $h$ is $\bar K$-invariant, $F_j$ is $K$-invariant, hence commutes with $P_\chi$. It is Hermitian because $h$ is real. Apply Proposition~\ref{prop:trace} to $p=\sym h$ (degree $\ell$, $p_{\rm cl}=h$) and to $p^2$ (degree $2\ell$, commutative image $h^2$), and to $D=0$:
\[
\tr(P_\chi F_j^m)=\tfrac{\abs{Z_K}}{\abs K}\tr(F_j^m)+O(1),\quad m=0,1,2 .
\]
By Lemma~\ref{lem:diagonal} and a Riemann sum with step $1/j$,
\[
\begin{aligned}\frac{\tr F_j^m}{2j+1}&=\frac1{2j+1}\sum_m\overline{h^m}(m/j)+O(1/j)\\&=\frac12\int_{-1}^1\overline{h^m}(x)\,dx+O(1/j)\\&=\int_{S^2}h^m\,d\sigma+O(1/j),\end{aligned}
\]
which is $O(1/j)$ for $m=1$ (as $\ell\ge1$) and $1+O(1/j)$ for $m=2$. With $\dim M_\chi=\frac{\abs{Z_K}}{\abs K}(2j+1)+O(1)$ we get for the spectral variance of $F_j$ on the sector
\[
\begin{aligned}\Var_{M_\chi}(F_j)&=\frac{\tr(P_\chi F_j^2)}{\dim M_\chi}-\Big(\frac{\tr(P_\chi F_j)}{\dim M_\chi}\Big)^2\\&=1+O\!\Big(\frac{\abs K(1+\kappa_K)}{j}\Big).\end{aligned}
\]
For $j\ge j_0$ the variance is positive. In particular $\dim M_\chi\ge2$, so the sector is a code, $F_j\in\mathcal E_\ell(j)$ is not a scalar on it, and $d\le\ell$.
\end{proof}

\subsection{An explicit threshold for every spin}\label{subsec:allspins}

The estimate of Proposition~\ref{prop:trace} can be sharpened so that no constant is left implicit. For $k\in K\setminus Z_K$ the number $\abs{\sin(\theta_k/2)}$ depends only on the image of $k$ in $\bar K$, and we put
\[
\begin{gathered}\Sigma_K=\sum_{k\in\bar K\setminus\{1\}}\frac1{\abs{\sin(\theta_k/2)}},\\ \beta_\ell(j)=\prod_{i=1}^{\ell}\frac{2j+1-i}{2j+1+i}\qquad(2j\ge\ell).\end{gathered}
\]

\begin{proposition}[explicit twisted traces]\label{prop:twisted}
Let $X\in\mathcal E_D(j)$ be Hermitian and $g\in\SU(2)$ a rotation by an angle $\theta\notin2\pi\Z$, $s=\abs{\sin(\theta/2)}$. Then
\[
\abs{\tr(\pi_j(g)X)}\le\frac{(2D+1)\,\norm X}{s},
\]
and $\abs{\tr(\pi_j(g)X)}\le(D+1)\norm X/s$ if $X\ge0$.
\end{proposition}
\begin{proof}
Conjugating with a rotation that takes the axis of $g$ to the $z$-axis we may assume $\pi_j(g)=e^{-i\theta J_z}$. This preserves $\mathcal E_D(j)$, Hermiticity, positivity and the norm. Then $\tr(\pi_j(g)X)=\sum_me^{-i\theta m}p(m)$ with $p(m)=\me{j,m}{X}{j,m}$. In the basis $J_+^aJ_z^bJ_-^c$, $a+b+c\le D$, only the terms with $a=c$ have diagonal elements, and these are polynomials in $m$ of degree $b+2a\le D$ (the formula in the proof of Lemma~\ref{lem:diagonal}). Hence $p$ is the restriction of a polynomial of degree $\le D$, which we may take real (replace its coefficients by their real parts). Its difference $\Delta p(m)=p(m+1)-p(m)$ is a polynomial of degree $\le D-1$ and changes sign at most $D-1$ times, so the sequence $p(-j),\dots,p(j)$ consists of at most $D$ monotone pieces, and therefore $\sum_m\abs{\Delta p(m)}\le D\,(\max p-\min p)$. The partial sums $S_m=\sum_{m'\le m}e^{-i\theta m'}$ satisfy $\abs{S_m}\le1/s$, and summation by parts gives
\[
\begin{aligned}\Big|\sum_me^{-i\theta m}p(m)\Big|&=\Big|S_j\,p(j)-\sum_{m<j}S_m\,\Delta p(m)\Big|\\&\le\frac{\abs{p(j)}+D\,(\max p-\min p)}{s}.\end{aligned}
\]
Finally $\abs p\le\norm X$, so $\max p-\min p\le2\norm X$, and $\le\norm X$ if $X\ge0$.
\end{proof}

\begin{lemma}[norm of the invariant]\label{lem:norm}
Let $h\in H_\ell$ be real, $2j\ge\ell$, and $F$ the multiple of $\pi_j(\sym h)$ with $\tr F^2=2j+1$. Then
\[
\norm F^2\le\frac{\norm h_\infty^2}{\norm h_2^2\,\beta_\ell(j)}\le\frac{2\ell+1}{\beta_\ell(j)},
\]
with the norms of $h$ taken on the unit sphere with respect to $\sigma$.
\end{lemma}
\begin{proof}
The maps $h\mapsto\pi_j(\sym h)$ and $h\mapsto T_{2j}(h)$ are $\SU(2)$-equivariant from the irreducible $H_\ell$ to $\End(V_j)$, which contains $H_\ell$ once. The first map is non-zero for $2j\ge\ell$, because $\pi_j\big(\sym((x+iy)^\ell)\big)=J_+^\ell\ne0$, and the second is non-zero by the computation that follows. So they are proportional. For $V_j$ the coherent states satisfy $\abs{\braket xy}^2=\big(\tfrac{1+x\cdot y}2\big)^{2j}$, and by the Funk--Hecke formula
\[
\begin{aligned}\tr\big(T_{2j}(h)^2\big)&=(2j+1)^2\!\iint h(x)h(y)\,\abs{\braket xy}^2d\sigma\,d\sigma\\&=(2j+1)^2\eta\,\norm h_2^2,\\ \eta&=\frac12\int_{-1}^1\Big(\frac{1+t}2\Big)^{2j}P_\ell(t)\,dt .\end{aligned}
\]
Rodrigues' formula and $\ell$ integrations by parts give $\eta=(2j)!^2/\big((2j-\ell)!\,(2j+\ell+1)!\big)$, that is $(2j+1)\eta=\beta_\ell(j)>0$. Hence $F=\pm T_{2j}(h)/\big(\norm h_2\sqrt{\beta_\ell(j)}\big)$, and $\norm{T_{2j}(h)}\le\norm h_\infty$. The second inequality is $\norm h_\infty\le\sqrt{2\ell+1}\,\norm h_2$, which follows from the reproducing identity $h(x)=(2\ell+1)\int P_\ell(x\cdot y)h(y)\,d\sigma(y)$ and $\int P_\ell(x\cdot y)^2d\sigma(y)=1/(2\ell+1)$.
\end{proof}

\begin{theorem}[effective threshold]\label{thm:effective}
Let $K\subset\SU(2)$ be finite with $\bar K\ne1$, $\ell=\dcl(K)$, $h\in H_\ell^{\bar K}$ real and non-zero, and $F$ as in Lemma~\ref{lem:norm}. If $2j\ge\ell$ and
\begin{equation}\label{eq:threshold}
\begin{gathered}2j+1\ \ge\ \Sigma_K\big[(2\ell+1)a^2+(2\ell+1)a+1\big],\\ a^2=\frac{2\ell+1}{\beta_\ell(j)},\end{gathered}
\end{equation}
then for every admissible character $\chi$ the sector $M_\chi(j)$ has dimension $\ge2$, $F$ is not a scalar on it, and $d(V_j,\chi)=\dcl(K)$. Condition~\eqref{eq:threshold} holds for all $j\ge j_0(K)$, where $j_0(K)$ is the first spin at which it holds.
\end{theorem}
\begin{proof}
Put $n=2j+1$. For admissible $(j,\chi)$ the operator $\overline{\chi(k)}\pi_j(k)$ depends only on the image of $k$ in $\bar K$ and is the identity for $k\in Z_K$, so for $r=0,1,2$
\[
\begin{aligned}\abs{\bar K}\,\tr(P_\chi F^r)&=\tr(F^r)\\&\quad+\sum_{k\in\bar K\setminus\{1\}}\overline{\chi(k)}\,\tr(\pi_j(k)F^r).\end{aligned}
\]
Here $F\in\mathcal E_\ell(j)$, $F^2\in\mathcal E_{2\ell}(j)$, $F^2\ge0$, $\tr F=0$ and $\norm F\le a$ by Lemma~\ref{lem:norm}. Proposition~\ref{prop:twisted} with $D=0,\ell,2\ell$ gives
\[
\begin{aligned}\abs{\bar K}\,\tr P_\chi&\ge n-\Sigma_K,\\ \abs{\bar K}\,\abs{\tr(P_\chi F)}&\le(2\ell+1)\,a\,\Sigma_K,\\ \abs{\bar K}\,\tr(P_\chi F^2)&\ge n-(2\ell+1)\,a^2\,\Sigma_K.\end{aligned}
\]
Under \eqref{eq:threshold} both lower bounds exceed $(2\ell+1)a\Sigma_K$, so $\tr(P_\chi)\tr(P_\chi F^2)>\tr(P_\chi F)^2$, that is, the variance of $F$ on $M_\chi$ is positive. Thus $F\in\mathcal E_\ell(j)$ is not a scalar on $M_\chi$ and $d\le\ell$. The bound $d\ge\ell$ is Theorem~\ref{thm:exact}. The right-hand side of \eqref{eq:threshold} decreases with $j$ and the left-hand side increases.
\end{proof}

For the tetrahedral, octahedral and icosahedral groups \eqref{eq:threshold} gives $j_0=424$, $1465$ and $7731$. For these three groups Theorem~\ref{thm:su2cap} proves the equality at every spin by a different argument.

\subsection{Symmetric powers of \texorpdfstring{$\SU(n)$}{SU(n)}}\label{subsec:symmetric-asymptotic}

The same argument works for $V_N=\Sym^N(\C^n)$ with the symbol calculus of Proposition~\ref{prop:symbol} in place of Lemma~\ref{lem:diagonal}, and dominated convergence in place of Lemma~\ref{lem:expsum}. Let $K\subset\SU(n)$ be finite, $Z_K=K\cap Z(\SU(n))$ the scalars in $K$, and call $(N,\chi)$ admissible if $\chi(z)=z^N$ for $z\in Z_K$ (otherwise $M_\chi(N)=0$).

\begin{theorem}\label{thm:symmetric}
Let $K\subset\SU(n)$ be finite and $\chi$ a character. There is $N_0$ such that for all admissible $N\ge N_0$
\[
d(\Sym^N(\C^n),\chi)=\dcl(K,\CP^{n-1}).
\]
\end{theorem}
\begin{proof}
The lower bound is Corollary~\ref{cor:symbolic}. Let $k=\dcl(K,\CP^{n-1})$, $f\in\Pol_{\le k}$ real, $K$-invariant and non-constant on $\CP^{n-1}$ (real and imaginary part of a $K$-invariant are $K$-invariant), normalized by $\int(f-\bar f)^2d\nu=1$, $\bar f=\int f\,d\nu$. By Proposition~\ref{prop:symbol}, $F_N=T_N(f)$ lies in $\mathcal E_k(N)$, is Hermitian and $K$-invariant (equivariance of $T_N$). For $g\in\SU(n)$ and a bounded $h$,
\[
\frac{\tr\big(\pi_N(g)T_N(h)\big)}{D_N}=\int h(\psi)\,\braket{\psi}{g\psi}^N\,d\nu(\psi).
\]
For $g\notin Z_K$ the set $\{\psi:\abs{\braket\psi{g\psi}}=1\}$ is the union of the eigenspaces of $g$ intersected with the sphere, a $\nu$-null set, so by dominated convergence the right-hand side is $o(1)$ as $N\to\infty$. For $g\in Z_K$ it is $g^N\int h\,d\nu$. By Remark~\ref{rem:product}, $F_N^2=T_N(f^2)+O(1/N)$ in norm. Hence, for admissible $(N,\chi)$ and $m=0,1,2$,
\[
\begin{aligned}\tr(P_\chi F_N^m)&=\frac1{\abs K}\sum_{g\in K}\overline{\chi(g)}\tr(\pi_N(g)F_N^m)\\&=\frac{\abs{Z_K}}{\abs K}D_N\Big(\int f^md\nu+o(1)\Big),\end{aligned}
\]
and $\Var_{M_\chi}(F_N)=\int f^2d\nu-\bar f^2+o(1)=1+o(1)>0$ for $N\ge N_0$. In particular the sector has dimension $\ge2$ and $F_N\in\mathcal E_k(N)$ is not a scalar on it.
\end{proof}

The same holds for the dual representations $V(N\omega_{n-1})=\Sym^N(\C^n)^*$. Complex conjugation is an automorphism of $\SU(n)$ that exchanges the two families, preserves the degree filtration, and maps $K$ to a group with the same classical distances. The admissibility condition becomes $\chi(z)=z^{-N}$ for the scalars $z\in K$.

\subsection{General compact \texorpdfstring{$G$}{G}}\label{subsec:general}

For a general orbit the degree filtration is not a Toeplitz filtration, but the two facts used above, the classical limit of traces and the decay of twisted traces, follow from an elementary concentration property of coherent states. No Toeplitz calculus is needed.

For $u\in U_{\le D}(\fg_\C)$ let $p_u\in S^D(\fg_\C)$ be its symbol of degree $D$ (the image in $U_{\le D}/U_{\le D-1}$), regarded as a polynomial on $\fg^*$. For example, $p_{\sym f}=f$ and $p_{uu'}=p_up_{u'}$.

\begin{lemma}[coherent states are classical]\label{lem:coherent}
Let $u\in U_{\le D}(\fg_\C)$. There is $C_u$ such that for all $N\ge1$ and all $x\in\Orb$
\[
\begin{gathered}\norm{\pi_N(u)}\le C_uN^D,\qquad
\Big|\frac{\me x{\pi_N(u)}x}{N^D}-p_u(x)\Big|\le\frac{C_u}N,\\
\Big\|\Big(\frac{\pi_N(u)}{N^D}-p_u(x)\Big)\ket x\Big\|\le\frac{C_u}{\sqrt N}.\end{gathered}
\]
\end{lemma}
\begin{proof}
The weights $\nu$ of $V_N$ satisfy $\abs\nu\le N\abs\lambda$, so $\norm{\pi_N(X)}\le cN\abs X$ for $X\in\fg_\C$, which gives the first bound. For the others, $\ket{g\lambda}=\pi_N(g)v_N$ and $\pi_N(g)^{-1}\pi_N(u)\pi_N(g)=\pi_N(\Ad(g^{-1})u)$ with $p_{\Ad(g^{-1})u}(\lambda)=p_u(g\lambda)$. Since $\Ad(g^{-1})u$ ranges over a compact subset of the finite-dimensional space $U_{\le D}$ and all estimates below are linear in the PBW coefficients, it suffices to treat $x=\lambda$.

Let $\fg_\C=\mathfrak n^-\oplus\ft_\C\oplus\mathfrak n^+$ and expand $u$ in a PBW basis of monomials $Y^aH^bX^c$ (root vectors $Y_i\in\mathfrak n^-$, $X_i\in\mathfrak n^+$, a basis $H_i$ of $\ft_\C$), $\abs a+\abs b+\abs c\le D$. Monomials with $c\ne0$ kill $v_N$, and $\pi_N(Y^aH^b)v_N=(N\lambda)(H)^b\,\pi_N(Y^a)v_N$.

We claim that $\norm{\pi_N(Y^a)v_N}^2\le CN^{\abs a}$. With $\pi_N(Y_i)^\dagger=\pi_N(Y_i^*)$, $Y_i^*\in\mathfrak n^+$, the left side is $\me{v_N}{\pi_N(w)}{v_N}$ for a product $w$ of $r=\abs a$ elements of $\mathfrak n^+$ and $r$ elements of $\mathfrak n^-$. Give elements of $\mathfrak n^\pm$ the weight $\tfrac12$ and elements of $\ft_\C$ the weight $1$. Since $[\mathfrak n^+,\mathfrak n^-]\subset\fg_\C$, $[\ft,\mathfrak n^\pm]\subset\mathfrak n^\pm$ and $[\mathfrak n^\pm,\mathfrak n^\pm]\subset\mathfrak n^\pm$, a bracket never has larger weight than the sum of the weights of its entries, so the PBW expansion of $w$ contains only monomials of weight $\le r$. In $\me{v_N}{\cdot}{v_N}$ only the pure Cartan monomials $H^{b'}$ survive (a factor from $\mathfrak n^+$ kills $v_N$ on the right, a factor from $\mathfrak n^-$ kills it on the left), they have $\abs{b'}\le r$, and $\abs{(N\lambda)(H)^{b'}}\le CN^{\abs{b'}}$.

Hence a monomial with $c=0$, $\abs a\ge1$ contributes a vector of norm $\le CN^{\abs b+\abs a/2}\le CN^{D-1/2}$, orthogonal to $v_N$. The pure Cartan monomials contribute $\sum_b\gamma_b(N\lambda)(H)^bv_N$, where the terms with $\abs b=D$ sum to $N^Dp_u(\lambda)$ (the symbol of $u$ evaluated at $\lambda\in\ft^*$ sees only the pure Cartan monomials of top degree) and the others are $O(N^{D-1})$.
\end{proof}

\begin{proposition}[traces]\label{prop:tracegeneral}
Let $u\in U_{\le D}(\fg_\C)$ and $A_N=\pi_N(u)/N^D$.
\begin{enumerate}[label=\textup{(\roman*)},leftmargin=*]
\item $\tr(A_N)/\dim V_N=\int_\Orb p_u\,d\mu+O(1/N)$.
\item If $g\in G$ does not act trivially on $\Orb$, then $\tr(\pi_N(g)A_N)/\dim V_N\to0$ as $N\to\infty$.
\end{enumerate}
\end{proposition}
\begin{proof}
By the resolution of the identity, $\tr(B)=\dim V_N\int_\Orb\me xBx\,d\mu(x)$. (i) follows from the second bound of Lemma~\ref{lem:coherent}. For (ii) write $\me x{\pi_N(g)A_N}x=p_u(x)\me x{\pi_N(g)}x+\me x{\pi_N(g)(A_N-p_u(x))}x$. The second term is $\le C_u/\sqrt N$ by the third bound. In the first, $\abs{\me x{\pi_N(g)}x}=\abs{\braket x{gx}_1}^N$, and $\abs{\braket x{gx}_1}<1$ unless $gx=x$, because distinct points of $\Orb$ have distinct highest-weight lines. The fixed point set of $g$ is a proper real-analytic subset of the connected manifold $\Orb$, hence a null set, and dominated convergence applies.
\end{proof}

An element $k\in K$ acting trivially on $\Orb$ fixes every coherent line. The eigenvalue is a continuous function on the connected $\Orb$ with finitely many values, so $\pi_N(k)$ is a scalar $\omega_N(k)$. Let $Z_K$ be the group of these elements and call $(N,\chi)$ admissible if $\chi=\omega_N$ on $Z_K$.

\begin{theorem}[general $G$]\label{thm:general}
Let $G$ be a compact connected Lie group, $\lambda$ a dominant integral weight, $K\subset G$ finite and $\chi$ a character of $K$. There is $N_0$ such that for all admissible $N\ge N_0$
\[
\dcl(K)\ \le\ d(V_N,\chi)\ \le\ \dcl(K,\Orb_\lambda).
\]
In particular $d(V_N,\chi)=\dcl(K)$ for regular $\lambda$ and admissible $N\ge N_0$.
\end{theorem}
\begin{proof}
The lower bound is Theorem~\ref{thm:exact}. Let $k=\dcl(K,\Orb)$, $f\in(S^k)^K$ real with $f|_\Orb$ non-constant, $\int_\Orb(f-\bar f)^2d\mu=1$, and $F_N=\pi_N(\sym f)/N^k\in\mathcal E_k(N)$, Hermitian and $K$-invariant. Apply Proposition~\ref{prop:tracegeneral} to $u=1$, $\sym f$, $(\sym f)^2$, with symbols $1,f,f^2$. For admissible $(N,\chi)$ and $m=0,1,2$,
\[
\begin{aligned}\tr(P_\chi F_N^m)&=\frac1{\abs K}\sum_{g\in K}\overline{\chi(g)}\tr(\pi_N(g)F_N^m)\\&=\frac{\abs{Z_K}}{\abs K}\dim V_N\Big(\int_\Orb f^md\mu+o(1)\Big),\end{aligned}
\]
hence $\Var_{M_\chi}(F_N)\to\int_\Orb f^2d\mu-\bar f^2=1$. For $N\ge N_0$ the variance is positive, so the sector has dimension $\ge2$ and $F_N$ is not a scalar on it. The last statement is Lemma~\ref{lem:regular}.
\end{proof}

\subsection{Small systems below the threshold}\label{subsec:small}

The threshold $N_0$ cannot be dropped in general. At small $N$ a sector can have a larger distance than $\dcl(K,\Orb)$.

\begin{proposition}[accidental distance at small $N$]\label{prop:accident}
Let $G=\SU(3)$.
\begin{enumerate}[label=\textup{(\roman*)},leftmargin=*]
\item Let $K\cong\Z_2^2$ be the group of diagonal matrices with entries $\pm1$ and determinant one, and $V$ the adjoint representation, of highest weight $\omega_1+\omega_2$. The sector of the trivial character is the zero-weight space, of dimension two, and its distance is $2$, while $\dcl(K)=\dcl(K,\Orb)=1$.
\item Let $K\cong A_5$ be the icosahedral group in $\SO(3)\subset\SU(3)$ and $V=V(5\omega_1+3\omega_2)$, of dimension $120$. The sector of the trivial character has dimension two and distance at least $3$, while $\dcl(K)=\dcl(K,\Orb)=2$.
\item Let $K'\subset\SU(2)$ be a binary tetrahedral, octahedral or icosahedral group, acting on the last two coordinates of $\C^3$, let $\zeta=e^{2\pi i/m}$ with $m>3N$, and let $K$ be the group generated by $K'$ and $\operatorname{diag}(\zeta^2,\zeta^{-1},\zeta^{-1})$. The sectors of $K$ in $\Sym^N(\C^3)$ are the sectors of $K'$ in the spins $a/2$, $0\le a\le N$, and each of them of dimension at least two has the distance $\dcl(K')=3$, $4$, $6$, while $\dcl(K)=\dcl(K,\CP^2)=1$. Such sectors exist for $N\ge12$, $24$, $60$ respectively.
\end{enumerate}
\end{proposition}
\begin{proof}
In (i) and (ii) the highest weights are regular, so $\dcl(K,\Orb)=\dcl(K)$ by Lemma~\ref{lem:regular}.

(i) No root of $\fsu(3)$ is trivial on $K$, so $\fg^K=\mathfrak t$, the diagonal matrices, and $\dcl(K)=1$. For the same reason the $K$-invariant vectors of $V\cong\fg_\C$ form the zero-weight space $\mathfrak t_\C$. The $K$-invariant errors of degree $\le1$ are the elements of $\C\oplus\pi(\mathfrak t_\C)$, which act on the zero-weight space by scalars, so $d\ge2$ by Lemma~\ref{lem:compression}. For a root $\alpha$ the error $\pi(E_\alpha)\pi(E_{-\alpha})$ of degree $2$ maps $H\in\mathfrak t_\C$ to a multiple of $\alpha(H)[E_\alpha,E_{-\alpha}]$, an operator of rank one on the sector. So $d=2$.

(ii) Under $\SO(3)$, $\fsu(3)=V_1\oplus V_2$, and under $K$ these are the irreducible representations of dimension $3$ and $5$. Hence $\fg^K=0$, and $S^2(\fg)^K$ is spanned by the two $\SO(3)$-invariant quadratic forms. So $\dcl(K)=2$ (compare Theorem~\ref{thm:su3cap}), and the $K$-invariant errors of degree $\le2$ are the combinations of $1$, the Casimir operator of $\SU(3)$ and the Casimir operator $L^2$ of $\SO(3)$. By its character, the restriction of $V$ to $\SO(3)$ is $V_1\oplus V_2\oplus2V_3\oplus2V_4\oplus2V_5\oplus2V_6\oplus V_7\oplus V_8$, and among the $V_L$ with $1\le L\le8$ only $V_6$ contains an icosahedral invariant, which is unique up to a factor. So the sector is two-dimensional and lies in the $L=6$ component, on which $L^2=42$. All $K$-invariant errors of degree $\le2$ are scalars on it, and $d\ge3$ by Lemma~\ref{lem:compression}. (Numerically $d=3$.)

(iii) The space $\Sym^N(\C^3)$ is the sum of the subspaces $W_a$, $0\le a\le N$, with $N-a$ bosons in the first mode and $a$ in the other two. The space $W_a$ is the representation of spin $a/2$ of the $\SU(2)$ that acts on the last two coordinates. The diagonal generator acts on $W_a$ by $\zeta^{2N-3a}$, and these $N+1$ numbers are distinct because $m>3N$. So a sector of $K$ is a sector of $K'$ in one $W_a$. Let $Q_a$ be the projector on $W_a$ and $E$ a product of $k$ bilinears $a_p^\dagger a_q$. If $E$ changes the number of bosons in the first mode, $Q_aEQ_a=0$. Otherwise normal ordering writes $E$ as a combination of operators $(a_1^\dagger)^ra_1^rF$, where $F$ is a normally ordered monomial with $s\le k-r$ creation and $s$ annihilation operators of the modes $2$ and $3$. On $W_a$ the first factor is a scalar, and $F$ is a polynomial of degree $\le s$ in the bilinears of the modes $2$ and $3$, which act on $W_a$ as the spin operators and the scalar $a$. So $Q_a\mathcal E_t(N)Q_a$ consists of errors of degree $\le t$ of the spin $a/2$, and it contains all of them because $\fsu(2)\subset\fsu(3)$. The distance of the sector is therefore its distance as a code in the spin $a/2$, which is $\dcl(K')$ by Theorem~\ref{thm:su2cap}. The first spins at which the three groups have a sector of dimension two are $6$, $12$ and $30$, for the trivial character. Finally $\operatorname{diag}(2,-1,-1)$ is fixed by $K$, so $K$ has an invariant of degree one, and it is not constant on $\CP^2$.
\end{proof}

In all three examples the $K$-invariant errors of low degree are invariant under a larger closed subgroup $H\supset K$ (the maximal torus, $\SO(3)$, or the group generated by $K'$ and the one-parameter group of $\operatorname{diag}(2,-1,-1)$), and the sector lies in a single isotypic component of $H$, with multiplicity. The same happens whenever $K$ lies in a maximal torus, no root is trivial on $K$, and the sector is a single weight space of multiplicity $\ge2$. For a single spin the argument gives nothing, because the weight spaces of $V_j$ are one-dimensional (compare the cyclic groups in Theorem~\ref{thm:su2cap}).

The construction of (i) works whenever $\fg$ has a simple ideal of rank $\ge2$. Take for $K$ the elements of order dividing three in a maximal torus of the corresponding subgroup, and for $V$ its adjoint representation. (A root $\alpha$ is not three times a weight, because $\langle\alpha,\alpha^\vee\rangle=2$. So no root is trivial on $K$, and the argument of (i) applies. Elements of order two do not suffice for the symplectic groups, whose long roots are twice a weight.)

The gain can be larger than in (i) and (ii) also for a regular highest weight. Let $G=\SU(2)\times\SU(2)$, $K$ the binary icosahedral group, embedded diagonally, and $V=V_{59/2}\otimes V_{1/2}$, which is $V_{29}\oplus V_{30}$ under the diagonal $\SU(2)$. The sector of the trivial character is the two-dimensional space of icosahedral invariants in $V_{30}$, and $\dcl(K)=\dcl(K,\Orb)=2$, with the invariant $x\cdot y$ on $\fsu(2)\oplus\fsu(2)$. The polynomials of degree $\le5$ on $\fg$ contain only the spins $\le5$ of the diagonal $\SO(3)$, and an icosahedral invariant in these spins is a rotation invariant. So the $K$-invariant errors of degree $\le5$ commute with the diagonal $\SU(2)$ and are scalars on $V_{30}$. Hence $d\ge6$, and $d=6$ by Theorem~\ref{thm:su2cap}, applied to the diagonal spin operators on $V_{30}$. For fixed $K$ and large $N$ such sectors disappear by Theorems~\ref{thm:symmetric} and \ref{thm:general}.

The threshold is also not uniform in the group. In a fixed representation, the sectors of sufficiently large monomial groups that are codes have a distance that exceeds $\dcl(K)$ by at least two.

\begin{proposition}[the threshold is not bounded in $K$]\label{prop:monomial}
Let $G=\SU(n)$, $n\ge3$, with the diagonal maximal torus $T$, and let $T[m]\subset T$ be the subgroup of the elements of order dividing $m$. Let $W'\subset S_n$ be a group of permutations that is transitive on the ordered pairs $(i,j)$, $i\ne j$, and, by conjugation, on the $3$-cycles of $S_n$. Examples are $S_n$, $A_n$ for $n\ge5$, and the affine group $\mathrm{AGL}(1,5)\subset S_5$. Let $K\subset N(T)$ be a finite subgroup that contains $T[m]$ and whose image in $N(T)/T\cong S_n$ is $W'$. Let $\mu=(\mu_1\ge\dots\ge\mu_n)$ be a dominant weight in the root lattice, $m>\max(6,\mu_1-\mu_n)$, and $\chi$ a one-dimensional character of $W'$, regarded as a character of $K$. Then the following holds.
\begin{enumerate}[label=\textup{(\alph*)},leftmargin=*]
\item $\dcl(K)=2$.
\item The sector $M_\chi\subset V(\mu)$ is the $\chi$-isotypic part of the zero-weight space $V(\mu)_0$ under $W'$.
\item Every $K$-invariant error of degree $\le3$ acts on $V(\mu)_0$ by a scalar. Hence $d(V(\mu),\chi)\ge4$ whenever $\dim M_\chi\ge2$.
\end{enumerate}
\end{proposition}
\begin{proof}
(a) No root is trivial on $T[m]$, so $\fg^K\subset\mathfrak t$, and $\mathfrak t^{W'}=0$ because $W'$ is transitive on the coordinates. Hence there is no invariant of degree one. The polynomial $x\mapsto\sum_ix_{ii}^2$ is invariant under $N(T)$ and is not a multiple of $\tr x^2$.

(b) The group $T[m]$ acts on the weight space $V(\mu)_\nu$ by the character $\nu$, which is trivial on $T[m]$ only if $m$ divides all $\nu_i-\nu_j$. Since $\abs{\nu_i-\nu_j}\le\mu_1-\mu_n<m$ for the weights of $V(\mu)$, this forces $\nu=0$. So $V(\mu)^{T[m]}=V(\mu)_0$, on which $T$ acts trivially and $K$ acts through $W'$. Moreover $\chi$ is trivial on $K\cap T$.

(c) A weight of $S^{\le3}(\fg)$ is a sum of at most three roots, so the differences of its coordinates are at most $6<m$. Hence $(S^{\le3})^{T[m]}=(S^{\le3})^T$, on which $K$ acts through $W'$. Let $e_\alpha$ be the root vectors (matrix units) and $q_\alpha=e_\alpha e_{-\alpha}$. In degree one, $\mathfrak t^{W'}=0$. In degree two, $(S^2)^T=S^2(\mathfrak t)\oplus\bigoplus_{\alpha>0}\C q_\alpha$. An element of $S^k(\mathfrak t)$, $k\ge1$, symmetrizes to a polynomial without constant term in the Cartan generators and acts by zero on $V(\mu)_0$. The $q_\alpha$ are permuted transitively by $W'$, so the invariants in the second summand are spanned by $q=\sum_{\alpha>0}q_\alpha$. The quadratic Casimir is a combination of $q$ and an element of $S^2(\mathfrak t)$, so $\sym q$ is a scalar on $V(\mu)_0$. In degree three, $(S^3)^T$ is the sum of $S^3(\mathfrak t)$, of $\mathfrak t\otimes\bigoplus_{\alpha>0}\C q_\alpha$, and of the span of the monomials $e_{ij}e_{jk}e_{ki}$, one for each $3$-cycle $(ijk)$. The first summand acts by zero on $V(\mu)_0$. An invariant in the second is $f=\sum_{\alpha>0}h_\alpha q_\alpha$ with $h_\alpha\in\mathfrak t$, $h_{-\alpha}=h_\alpha$ and $h_{w\alpha}=wh_\alpha$ for $w\in W'$. Some $w\in W'$ maps $\alpha$ to $-\alpha$, so $wh_\alpha=h_\alpha$ and $\alpha(h_\alpha)=(w\alpha)(wh_\alpha)=-\alpha(h_\alpha)=0$. In each of the six orderings of $h_\alpha$, $e_\alpha$, $e_{-\alpha}$ the Cartan element then acts by zero on a vector of $V(\mu)_0$, on the left and on the right because the vector it meets has weight zero, and in the middle because $\alpha(h_\alpha)=0$. So $\sym f=0$ on $V(\mu)_0$. In the third summand the invariants are spanned by $c=\sum e_{ij}e_{jk}e_{ki}$, the sum over all $3$-cycles, because $W'$ permutes the monomials transitively and without signs. The cubic Casimir $\tr x^3$ is the sum of three $W'$-invariant components, one in each summand, and the third is $3c$. So $\sym c$ is a scalar on $V(\mu)_0$. The last statement follows from Lemma~\ref{lem:compression}.
\end{proof}

For $n=3$, $W'=S_3$ and $K\cap T=T[m]$ these are the groups $\Delta(6m^2)=T[m]\rtimes S_3$. For $\mu=6(\omega_1+\omega_2)$ and $m=13$ the group has order $1014$, the sector of the trivial character is two-dimensional, and its distance is $4$ (numerically, Section~\ref{sec:numerics}). The largest limiting distance of a finite subgroup of $\SU(3)$ (Theorem~\ref{thm:su3cap}) is reached, below the threshold, by a group with $\dcl(K)=2$. For $n=5$, $W'=\mathrm{AGL}(1,5)$, $m=7$ and $\mu=2\omega_1+\omega_2+\omega_3+2\omega_4$, a regular highest weight, the group has order $48\,020$ and the sectors of its four characters have the dimensions $4,3,3,3$. Their distance is at least $4$, more than the largest limiting distance $D(\fsu(5))=3$ of Theorem~\ref{thm:su5}.

The threshold $N_0$ of Theorem~\ref{thm:general} is not bounded as $K$ varies. This is elementary already for abelian groups. For $\lambda=\omega_1+\omega_2$, every $N$ and $m>2N$, the sector of the trivial character of $T[m]\subset\SU(3)$ in $V_N$ is the zero-weight space, of dimension $N+1$, and its distance is at least $2>1=\dcl(T[m])$ by the argument of Proposition~\ref{prop:accident}(i). For the monomial groups and the same $\lambda$, recall that $\End(\Sym^N(\C^3))=\bigoplus_{k\le N}V(k\lambda)$ (Proposition~\ref{prop:symbol}). The zero-weight space of the left-hand side consists of the operators that are diagonal in the occupation-number basis, and $S_3$ permutes the occupation numbers. So $V(N\lambda)_0\cong\Sym^N(\C^3)\ominus\Sym^{N-1}(\C^3)$ as representations of $S_3$, with $\C^3$ the permutation representation, and the trivial character occurs in it as often as $N$ is a sum of twos and threes, that is, at least twice for $N=6$ and for every $N\ge8$. For these $N$ and $m>2N$ the sector of the trivial character of $\Delta(6m^2)$ in $V_N$ has dimension at least two and distance at least $4>2=\dcl(K)$ by Proposition~\ref{prop:monomial}. Hence $N_0(\Delta(6m^2),\lambda)\ge m/2$ for $m\ge17$.

The threshold of Theorem~\ref{thm:symmetric} is not bounded either. By Proposition~\ref{prop:accident}(iii) it is at least $m/3$ for the groups considered there, if $m\ge37$, $73$, $181$ in the tetrahedral, octahedral and icosahedral case. (For $n\ge3$ modes the same construction applies, with a diagonal element of large order whose eigenvalue determines the occupation numbers of the first $n-2$ modes.)

The monomial groups show that the gain can be two, the reducible groups of Proposition~\ref{prop:accident}(iii) that it can be five, and both show that the caps of Section~\ref{sec:caps} can be exceeded. The icosahedral case gives sectors of distance $6$ in $\Sym^N(\C^3)$, $N\ge60$, while the limiting distance of a finite subgroup of $\SU(3)$ is at most $4$ (Theorem~\ref{thm:su3cap}). Theorems~\ref{thm:symmetric} and \ref{thm:general} thus bound the distance of the sectors of a fixed finite group in large representations, not the distance of all sectors in a given representation.

The reason is general. If finite groups $K_1\subset K_2\subset\cdots$ have dense union in a closed subgroup $H$, then for a fixed representation and a fixed degree the sectors and the invariant errors of $K_m$ are those of $H$ for large $m$. Here $H$ is $T$, a subgroup of finite index in $N(T)$, or the group generated by $K'$ and the one-parameter group of $\operatorname{diag}(2,-1,-1)$. (The invariants of $K_m$ in $\End(V)$ and in $S^{\le t}(\fg)$ decrease with $m$ and are finite-dimensional, so they are constant for large $m$ and, by continuity, equal to the invariants of $H$.) For a single spin nothing is gained in this way, because the weight spaces are one-dimensional, and the equality of Theorem~\ref{thm:su2cap} holds for every finite group at every spin. Whether, for $G\ne\SU(2)$, the distance of the sectors of all finite subgroups in $V_N$ is bounded independently of $N$ is open. So is the question whether a group that acts irreducibly on $\C^n$ can have a sector in a symmetric power whose distance exceeds $\dcl(K,\CP^{n-1})$. For $n=3$ we found none (Section~\ref{sec:numerics}).

\subsection{Isotypes of higher-dimensional representations}\label{subsec:isotypes}

Let $\rho$ be an irreducible representation of the finite group $K$ of dimension $d_\rho$, with character $\chi_\rho$. Its isotype in $V_N$ is $M_\rho(N)=\rho\otimes\C^{m}$, $m$ the multiplicity, with projector $P_\rho=\frac{d_\rho}{\abs K}\sum_k\overline{\chi_\rho(k)}\pi_N(k)$. For $m\ge2$ it is a \emph{subsystem code} with gauge factor $\rho$ and logical factor $\C^m$. An error $X$ is detected if $P_\rho XP_\rho\in\End(\rho)\otimes1$, and
\[
\begin{aligned}d(V_N,\rho)=\min\{t\ge1:\ &\exists X\in\mathcal E_t(N)\text{ with}\\&P_\rho XP_\rho\notin\End(\rho)\otimes1\}.\end{aligned}
\]
For $d_\rho=1$ this is Definition~\ref{def:distance}. Since $\rho$ is irreducible, $\End(\rho)\otimes1=\operatorname{span}\{\pi_N(k)P_\rho:k\in K\}$.

\begin{definition}\label{def:dclrho}
For $G=\SU(2)$ let $\dcl(K,\rho)=\min\{\ell\ge1:\ \Hom_K(H_\ell,\End(\rho))\ne0\}$. For $G=\SU(n)$ and the minimal orbit let $\dcl(K,\rho,\CP^{n-1})=\min\{k\ge1:\ \Hom_K(H_k,\End(\rho))\ne0\}$ with $H_k\cong V(k\omega_1+k\omega_{n-1})$ as in Section~\ref{subsec:symmetric}.
\end{definition}
Because $\End(\rho)$ contains the trivial representation, $\dcl(K,\rho)\le\dcl(K)$ and $\dcl(K,\rho,\CP^{n-1})\le\dcl(K,\CP^{n-1})$, with equality for $d_\rho=1$.

\begin{theorem}[all isotypes]\label{thm:isotypes}
Let $K\subset\SU(2)$ be finite and $\rho$ an irreducible representation of $K$.
\begin{enumerate}[label=\textup{(\roman*)},leftmargin=*]
\item For every $j$ with $m\ge2$ we have $d(V_j,\rho)\ge\dcl(K,\rho)$.
\item There is $j_0$ such that for all admissible $j\ge j_0$ we have $d(V_j,\rho)=\dcl(K,\rho)$.
\end{enumerate}
The same holds for finite $K\subset\SU(n)$ and $\Sym^N(\C^n)$ with $\dcl(K,\rho,\CP^{n-1})$, for $N\ge\dcl-1$ in \textup{(i)} and $N\ge N_0$ in \textup{(ii)}. Here $(N,\rho)$ is admissible if $\rho(z)=\omega_N(z)$ for $z\in Z_K$, and the thresholds depend on $\rho$. In particular, for large $N$ no isotype of $K$, of any dimension, has larger distance than the sectors of one-dimensional characters allow, that is, $d(V_j,\rho)\le\dcl(K)$ for $\SU(2)$ and $d(\Sym^N(\C^n),\rho)\le\dcl(K,\CP^{n-1})$.
\end{theorem}
\begin{proof}
(i) $\mathcal E_t(j)=\bigoplus_{\ell\le\min(t,2j)}T^\ell$ with $T^\ell\cong H_\ell$ the tensor operators of rank $\ell$. The map $X\mapsto P_\rho XP_\rho$ is $K$-equivariant from $T^\ell$ to $\End(M_\rho)=\End(\rho)\otimes\End(\C^m)$, where $K$ acts on the first factor only. So it vanishes on $T^\ell$ if $\Hom_K(H_\ell,\End\rho)=0$, and $T^0$ consists of scalars.

(ii) Let $\ell=\dcl(K,\rho)$ and $W\subset H_\ell$ a $K$-invariant subspace of real harmonic polynomials, irreducible over $\R$, with $n_W=\dim\Hom_K(W_\C,\End\rho)\ge1$. Let $h_1,\dots,h_r$ be an $L^2(S^2,\sigma)$-orthonormal basis of $W$ and $X_a=\pi_j(\sym h_a)/j^\ell$. These are Hermitian, traceless, and $\pi_j(k)X_a\pi_j(k)^{-1}=\sum_bO_{ba}(k)X_b$ with $O(k)$ orthogonal, $\tr O(k)=\chi_W(k)$. Put $S_j=\sum_a\tr(P_\rho X_aP_\rho X_a)$. We use two consequences of Lemmas~\ref{lem:diagonal}, \ref{lem:expsum} (as in the proof of Proposition~\ref{prop:trace}), namely $\tr(X_aX_b)=(2j+1)\delta_{ab}+O(1)$, and $\tr(\pi_j(g)A)=O(1)$ for $g\in K\setminus Z_K$ and $A$ any of the $X_a$, $X_aX_b$, uniformly.

$S_j$ grows linearly. Expand both projectors and use
\[
\begin{aligned}
&\tr\big(\pi(k)X_a\pi(k')X_a\big)\\
&\qquad=\sum_bO_{ba}(k'^{-1})\,\tr\big(\pi(kk')X_bX_a\big).
\end{aligned}
\]
The pairs with $kk'\notin Z_K$ contribute $O(1)$, and those with $kk'=z\in Z_K$ contribute
\[
\overline{\chi_\rho(zk'^{-1})}\,\overline{\chi_\rho(k')}\,\omega_j(z)\,\chi_W(k')\,(2j+1)+O(1),
\]
which equals
\[
\abs{\chi_\rho(k')}^2\chi_W(k')\,(2j+1)+O(1)
\]
by admissibility ($\chi_\rho(zk'^{-1})=\omega_j(z)\overline{\chi_\rho(k')}$). Hence
\[
\begin{aligned}S_j&=\frac{d_\rho^2\abs{Z_K}}{\abs K^2}\sum_{k'\in K}\abs{\chi_\rho(k')}^2\chi_W(k')\,(2j+1)+O(1)\\&=\frac{d_\rho^2\abs{Z_K}}{\abs K}\,n_W\,(2j+1)+O(1).\end{aligned}
\]

If all $X_a$ are detected, $S_j$ is bounded. Suppose $P_\rho X_aP_\rho=G_a\otimes1$. By Fourier inversion on $\rho$, $G_a\otimes1=\sum_k\gamma_a(k)\pi_j(k)P_\rho$ with $\gamma_a(k)=\frac{d_\rho}{\abs K}\tr(G_a\rho(k)^{-1})$, bounded since $\norm{G_a}\le\norm{X_a}$. Then $\tr(P_\rho X_aP_\rho X_a)=\sum_{k,k'}\gamma_a(k)\frac{d_\rho}{\abs K}\overline{\chi_\rho(k')}\tr(\pi_j(kk')X_a)$, and each trace is $O(1)$ for $kk'\notin Z_K$ and equals $\omega_j(kk')\tr X_a=0$ for $kk'\in Z_K$. So $S_j=O(1)$.

For $j\ge j_0$ the two statements are incompatible, so some $X_a\in\mathcal E_\ell(j)$ is not detected. For $\Sym^N(\C^n)$ the argument is identical with $X_a=T_N(h_a)$, $h_a$ an orthonormal basis of a real irreducible $W\subset H_k$, using Proposition~\ref{prop:symbol}, $T_N(h_a)T_N(h_b)=T_N(h_ah_b)+O(1/N)$, $\tr T_N(h_a)=0$ and $\tr(\pi_N(g)T_N(h))=o(D_N)$ for $g\notin Z_K$ as in Theorem~\ref{thm:symmetric}. Then $S_N=D_N(c+o(1))$ with $c>0$ against $S_N=o(D_N)$.
\end{proof}

For $d_\rho=1$ part (ii) is a second proof of Theorems~\ref{thm:su2} and \ref{thm:symmetric}. For the polyhedral groups the values of $\dcl(K,\rho)$ are $1$ for every $\rho$ with $d_\rho\ge2$, except $\dcl=2$ for the two-dimensional representation $E$ of $O$ and for the second three-dimensional representation of $I$ (the one not occurring in $H_1$), and $\dcl=3$ for the second two-dimensional representation of the binary icosahedral group. Higher-dimensional isotypes therefore have smaller distance than the sectors of one-dimensional characters, not larger.

\begin{theorem}[all isotypes, general $G$]\label{thm:isotypesgeneral}
Let $G$, $\lambda$, $K$ be as in Theorem~\ref{thm:general} and $\rho$ an irreducible representation of $K$. Put
\[
\begin{aligned}\dcl(K,\rho)=\min\{k\ge1:\ &\dim\Hom_K(S^k(\fg),\End\rho)\\&>\dim(S^k)^G\},\end{aligned}
\]
and let $\dcl(K,\rho,\Orb)$ be the smallest $k\ge1$ for which either some $f\in(S^k)^K$ is non-constant on $\Orb$, or some non-trivial real $K$-irreducible $W\subset S^k(\fg)$ has $\Hom_K(W_\C,\End\rho)\ne0$ and $W|_\Orb\ne0$. Then $\dcl(K,\rho)\le d(V_N,\rho)$ whenever the multiplicity is $\ge2$, and $d(V_N,\rho)\le\dcl(K,\rho,\Orb)$ for admissible $N\ge N_0$. For regular $\lambda$ the two bounds coincide, so $d(V_N,\rho)=\dcl(K,\rho)\le\dcl(K)$ for admissible $N\ge N_0$.
\end{theorem}
\begin{proof} For the lower bound, the map $X\mapsto P_\rho\pi_N(\sym X)P_\rho$ is a $K$-map $S^{\le t}\to\End\rho\otimes\End(\C^m)$ with $K$ acting on the first factor. If $t<\dcl(K,\rho)$, every $K$-map $S^k\to\End\rho$, $k\le t$, factors through the projection onto $(S^k)^G$ followed by a multiple of $1_\rho$. So the map kills the $G$-nontrivial part of $S^{\le t}$, and $\pi_N\sym$ maps $(S^{\le t})^G$ to scalars.

We turn to the upper bound. If the minimum $k=\dcl(K,\rho,\Orb)$ is attained by an invariant $f$, the proof of Theorem~\ref{thm:general} applies with $\tr(P_\rho F_N^m)=\frac{d_\rho^2\abs{Z_K}}{\abs K}\dim V_N(\int f^m+o(1))$, since $F_N$ acts on $M_\rho$ as $1\otimes F'$. Otherwise let $W$ be as in the definition. The form $\int_\Orb hh'\,d\mu$ on $W$ is $K$-invariant, symmetric and non-zero, hence positive definite and unique up to a factor on the real irreducible $W$ (a self-adjoint element of the commutant is a real scalar). Let $h_1,\dots,h_r$ be an orthonormal basis and $X_a=\pi_N(\sym h_a)/N^k$. Then $\tr X_a=0$ exactly, because $a\mapsto\tr X_a$ is a $K$-invariant functional on the non-trivial irreducible $W$. By Proposition~\ref{prop:tracegeneral}, $\tr(X_aX_b)=\dim V_N(\delta_{ab}+O(1/N))$ and $\tr(\pi_N(g)A)=o(\dim V_N)$ for $g\in K\setminus Z_K$, $A\in\{X_a,X_aX_b\}$. The two steps in the proof of Theorem~\ref{thm:isotypes}(ii) now give $S_N=\sum_a\tr(P_\rho X_aP_\rho X_a)=\frac{d_\rho^2\abs{Z_K}}{\abs K}n_W\dim V_N(1+o(1))$, but $S_N=o(\dim V_N)$ if all $X_a$ are detected.

It remains to treat regular $\lambda$. Let $k=\dcl(K,\rho)$. If the excess of $\Hom_K(S^k,\End\rho)$ comes from a $K$-invariant, Lemma~\ref{lem:regular} applies (note $\dcl(K,\rho)\le\dcl(K)$). Otherwise there is a non-trivial complex irreducible $\sigma\subset\End\rho$ occurring in $S^k_\C$ and in no $S^{k'}_\C$, $k'<k$. The same then holds for $\bar\sigma$, because $\End\rho$ and the $S^{k'}$ are self-conjugate. In Kostant's decomposition $S^k=\bigoplus_m(S^G)^{k-m}\otimes\mathcal H^m$ the isotypes of $\sigma$ and $\bar\sigma$ therefore lie in $\mathcal H^k$, on which restriction to $\Orb$ is injective. Let $W\subset S^k$ be a real irreducible summand with $\sigma\subset W_\C$. Then $W_\C$ lies in the sum of these two isotypes, so $W\subset\mathcal H^k$, $W|_\Orb\ne0$ and $\dcl(K,\rho,\Orb)\le k$.
\end{proof}

\subsection{Subsystem codes below the threshold}\label{subsec:below}

The threshold in Theorem~\ref{thm:isotypes}(ii) is not always trivial, and for the isotype of the defining representation $\rho$ of a binary polyhedral group the reason can be made exact. In Appendix~\ref{subsec:exceptional} we show that on this isotype $P_\rho J_aP_\rho=\sigma_a\otimes B$ with an explicit operator $B$ on the multiplicity space (Proposition~\ref{prop:fundamental}), which is a scalar exactly when one of the invariant spaces $V_{j\pm1/2}^{\bar K}$ vanishes. This happens, with the other space of dimension $\ge2$, for $(K,j)=(2T,\tfrac{11}2)$, $(2O,\tfrac{23}2)$ and $(2I,\tfrac{59}2)$ and produces three subsystem codes with one logical and one gauge qubit and distance $2,3,5$, although $\dcl(K,\rho)=1$ (Corollary~\ref{cor:exceptional}, proved in exact rational arithmetic). These are the only exceptions to $d=\dcl(K,\rho)$ among the $1179$ isotypes computed in Section~\ref{sec:numerics}. For one-dimensional characters there are none (Theorem~\ref{thm:su2cap}). The same appendix shows that the first codes of the trivial character, $V_6^T$, $V_{12}^O$ and $V_{30}^I$, already have $d=\dcl=3,4,6$ (Proposition~\ref{prop:first}).

\section{Caps on the limiting distance}\label{sec:caps}

In this section a \emph{cap} is a bound for the limiting distance of the sectors of a fixed finite group $K$. For a regular highest weight this limit is $\dcl(K)$ (Theorem~\ref{thm:general}), and for the symmetric powers it is $\dcl(K,\CP^{n-1})$ (Theorem~\ref{thm:symmetric}). Below the size at which the limit is reached a sector can exceed the cap when $n\ge3$ (Section~\ref{subsec:small}), and only for a single spin does the cap bound every sector at every size (Theorem~\ref{thm:su2cap}).

\subsection{Design strength and Molien excess}

For a finite $K\subset\U(n)$ let $t_K$ be its \emph{design strength}, the largest $t$ with $\abs K^{-1}\sum_k\abs{\tr k}^{2s}=\int_{\U(n)}\abs{\tr u}^{2s}du$ for all $s\le t$ ($t_K=0$ if $K$ is reducible). Corollary~\ref{cor:design} says $\dcl(K)\ge t_K+1$.

\begin{proposition}\label{prop:lowt}
Let $K\subset\U(n)$ be finite.
\begin{enumerate}[label=\textup{(\roman*)},leftmargin=*]
\item If $K$ is reducible ($t_K=0$), then $\dcl(K)=1$.
\item If $K$ is irreducible and the real representation $\Ad(K)$ on $\fsu(n)$ is reducible (e.g.\ $K$ monomial), then $t_K=1$ and $\dcl(K)=2$.
\item For $n=2$, $\dcl(K)=t_K+1$ for every finite $K$.
\end{enumerate}
\end{proposition}
\begin{proof}
(i) Let $W$ be a $K$-invariant subspace with $0\ne W\ne\C^n$ and $P_W$ its orthogonal projector, which commutes with $K$. Then $A\mapsto\tr(P_WA)$ is a $K$-invariant linear form on $\fsu(n)$, and it is non-zero because $P_W$ is not a multiple of the identity. (ii) $m_K(1)=0$ because a $K$-fixed element of $\fsu(n)$ would have $K$-invariant eigenspaces. If $\fsu(n)=W_1\oplus W_2$ over $\R$, the Killing form restricted to $W_1$ is a $K$-invariant quadratic form that is not a multiple of the Killing form, so $m_K(2)\ge1$. Moreover $t_K=1$ because $\fsu(n)_\C$ is $K$-reducible. (iii) $\End(\C^2)^{\otimes s}=(H_0\oplus H_1)^{\otimes s}$ contains exactly the $H_\ell$ with $\ell\le s$, so $K$ is an $s$-design iff $H_\ell^{\bar K}=0$ for $1\le\ell\le s$, i.e.\ $t_K=\dcl(K)-1$.
\end{proof}

\begin{table*}[ht]
\centering\footnotesize\setlength{\tabcolsep}{4pt}
\begin{tabular}{@{}llrlllllcc@{}}
\toprule
group $K$ & in & $\abs{K/Z}$ & \multicolumn{5}{l}{Molien excess $m_K(k)$, $k=2,\dots,6$} & $t_K$ & $\dcl(K)$\\
\midrule
$T$ (tetrahedral) & $\SU(2)$ & 12 & 0&1&1&1&3 & 2 & 3\\
$O$ (octahedral) & $\SU(2)$ & 24 & 0&0&1&0&2 & 3 & 4\\
$I$ (icosahedral) & $\SU(2)$ & 60 & 0&0&0&0&1 & 5 & 6\\
\addlinespace
$\Sigma(36\times3)$ & $\SU(3)$ & 36 & 1&3&11&21&52 & 1 & 2\\
$\Sigma(60)\cong A_5$ & $\SU(3)$ & 60 & 1&2&6&13&34 & 1 & 2\\
$\Sigma(72\times3)$ & $\SU(3)$ & 72 & 0&1&6&10&25 & 2 & 3\\
$\Sigma(168)\cong\PSL(2,7)$ (Klein) & $\SU(3)$ & 168 & 0&1&2&4&13 & 2 & 3\\
$\Sigma(216\times3)$ (Hesse) & $\SU(3)$ & 216 & 0&1&2&4&11 & 2 & 3\\
$\Sigma(360\times3)\cong3.A_6$ (Valentiner) & $\SU(3)$ & 360 & 0&0&1&2&7 & 3 & 4\\
\bottomrule
\end{tabular}
\caption{Molien excess $m_K(k)=\dim S^k(\fsu(n))^K-\dim S^k(\fsu(n))^{\SU(n)}$ for the exceptional finite subgroups ($m_K(1)=0$ throughout), design strength $t_K$ from the frame potentials $\abs K^{-1}\sum\abs{\tr k}^{2s}$ (compared with $1,2,5,14,42,132$ for $\U(2)$ and $1,2,6,23,103$ for $\U(3)$), and $\dcl(K)$. The $\SU(3)$ groups were generated from explicit matrices (the generators listed in \cite{GrimusLudl2010} and, for $\Sigma(168)$, Klein's), closed under multiplication modulo scalars with the orders $36,60,72,168,216,360$ confirmed, and we computed all entries in exact integer arithmetic (Appendix~\ref{app:numerics}). The exact frame potentials are $1,2,6,22$ ($T$), $1,2,5,15$ ($O$), $1,2,5,14,42,133$ ($I$) and $(1,3)$, $(1,3)$, $(1,2,11)$, $(1,2,7)$, $(1,2,7)$, $(1,2,6,28)$ for the six $\SU(3)$ groups in the order of the table. The Valentiner values were cross-checked against the character table of $3.A_6$ and the Hilbert series $(1+t^{45})/((1-t^6)(1-t^{12})(1-t^{30}))$ of its invariants on $\C^3$. In every row $\dcl(K)=t_K+1$.}\label{tab:molien}
\end{table*}

\subsection{A single spin}

\begin{theorem}[$\SU(2)$ cap]\label{thm:su2cap}
Let $K\subset\SU(2)$ be finite with image $\bar K\ne1$ in $\SO(3)$. Then
\[
\dcl(K)=\begin{cases}1&\bar K\text{ cyclic},\\2&\bar K\text{ dihedral }D_m,\ m\ge2,\\3,4,6&\bar K=T,O,I,\end{cases}
\]
and for every character $\chi$ and every spin $j$ with $\dim M_\chi(j)\ge2$
\[
d(V_j,\chi)=\dcl(K).
\]
In particular a symmetry sector of a single spin never has distance $5$ or $\ge7$, and distance $6$ (correction of all errors of degree $\le2$, i.e.\ of all $J_a$ and $J_aJ_b$) occurs only for icosahedral symmetry.
\end{theorem}
\begin{proof}
By the classification of finite subgroups of $\SO(3)$, $\bar K$ is cyclic, dihedral or one of $T,O,I$. $H_1^{\bar K}\ne0$ iff $\bar K$ fixes an axis iff $\bar K$ is cyclic. $D_m$ fixes $z^2-\tfrac13r^2\in H_2$. For $T,O,I$ the Molien series of the action on $\R^3$ are $(1+t^6)/((1-t^2)(1-t^3)(1-t^4))$, $(1+t^9)/((1-t^2)(1-t^4)(1-t^6))$ and $(1+t^{15})/((1-t^2)(1-t^6)(1-t^{10}))$ \cite{Klein1884}, whose first coefficients beyond those of $1/(1-t^2)$ sit in degrees $3,4,6$ (Table~\ref{tab:molien}). For cyclic $\bar K$ (about the $z$-axis) $J_z$ is $K$-invariant with simple spectrum on $V_j$, hence non-scalar on any sector of dimension $\ge2$. For $\bar K=D_m$, $J_z^2$ is $K$-invariant. Its eigenspaces in $V_j$ are $\operatorname{span}\{\ket{j,m},\ket{j,-m}\}$, each of which meets the sector of a one-dimensional character in dimension $\le1$ (the two-fold rotation about a perpendicular axis exchanges $\ket{j,\pm m}$), so a sector of dimension $\ge2$ meets two eigenspaces and $J_z^2$ is not a scalar on it.

Let $\bar K=T$, $O$ or $I$. Then $K$ is the binary group and $-1$ is a commutator in $K$, so only integer $j$ are admissible. Put $\ell=\dcl(K)=3,4,6$ and $p=3,4,5$, choose the $z$-axis along a $p$-fold axis of $\bar K$, and let $g\in K$ be a lift of the rotation by $2\pi/p$ about it. The space $H_\ell^{\bar K}$ is one-dimensional, spanned by a real $h$. If $2j<\ell$, then $\End(V_j)^K\cong\bigoplus_{k\le2j}H_k^{\bar K}=\C$, so $V_j$ is irreducible under $K$ and no sector has dimension $\ge2$. Let $2j\ge\ell$ and $F=\pi_j(\sym h)\in\mathcal E_\ell(j)$. It is Hermitian, commutes with $K$, and is a combination $F=\sum_qc_qT^\ell_q$ of the tensor operators of rank $\ell$. The map $h\mapsto\pi_j(\sym h)$ is equivariant and injective on $H_\ell$ (proof of Lemma~\ref{lem:norm}), so $c_q$ is proportional to the component of $h$ of weight $q$ about the $z$-axis. Since $F$ commutes with $\pi_j(g)=e^{-2\pi iJ_z/p}$, $c_q=0$ unless $p$ divides $q$, and since $p\le\ell<2p$ only $q\in\{0,\pm p\}$ occur. If $c_p$ and $c_{-p}$ both vanished, $h$ would be invariant under all rotations about the $z$-axis, hence under the closed subgroup of $\SO(3)$ generated by them and $\bar K$. This subgroup is $\SO(3)$, because $\bar K$ does not preserve the axis, and $H_\ell$ contains no $\SO(3)$-invariant vector. As $F$ is Hermitian, $c_p$ and $c_{-p}$ are therefore both non-zero.

The matrix elements $t_p(m)=\me{j,m+p}{T^\ell_p}{j,m}$, $-j\le m\le j-p$, are all non-zero. For $\ell=p$ (the groups $T$ and $O$) $T^\ell_\ell$ is a multiple of $J_+^\ell$. For $\ell=6$, $p=5$, $T^6_5$ is a multiple of $[J_-,J_+^6]=-6J_+^5(2J_z+5)$, and $2m+5\ne0$ for integer $m$. Therefore, on each of the subspaces $V^{(a)}=\operatorname{span}\{\ket{j,m}:m\equiv a\bmod p\}$, with the basis ordered by $m$, $F$ is a Hermitian tridiagonal matrix with non-zero off-diagonal entries. Such a matrix has simple spectrum, because an eigenvector is determined by its first component. The $V^{(a)}$ are the eigenspaces of $\pi_j(g)$, which acts on $M_\chi(j)$ by the scalar $\chi(g)$. So $M_\chi(j)$ lies in one $V^{(a)}$, and it is invariant under $F$. Hence $F$ has $\dim M_\chi(j)$ distinct eigenvalues on $M_\chi(j)$. In particular $F$ is not a scalar on a sector of dimension $\ge2$, so $d\le\ell$, and $d\ge\ell$ by Theorem~\ref{thm:exact}.
\end{proof}

\subsection{\texorpdfstring{$\SU(3)$}{SU(3)}}

\begin{theorem}[$\SU(3)$ cap]\label{thm:su3cap}
Let $K\subset\SU(3)$ be finite. Then $\dcl(K)=\dcl(K,\CP^2)=t_K+1\le4$, namely
\begin{enumerate}[label=\textup{(\alph*)},leftmargin=*]
\item $\dcl(K)=1$ iff $K$ is reducible.
\item $\dcl(K)=2$ if $K$ is irreducible and imprimitive (monomial), or $K$ is primitive with $K/Z$ of order $36$ or $60$ (the groups $\Sigma(36\times3)$ and $\Sigma(60)\cong A_5$).
\item $\dcl(K)=3$ if $K$ is primitive with $K/Z$ of order $72$, $216$ or $168$ (the groups $\Sigma(72\times3)$, $\Sigma(216\times3)$ and $\Sigma(168)\cong\PSL(2,7)$).
\item $\dcl(K)=4$ iff $K/Z\cong A_6$ (Valentiner group).
\end{enumerate}
Consequently, for every character $\chi$ and all admissible $N\ge N_0(K,\lambda)$ we have $d(\Sym^N(\C^3),\chi)=\dcl(K)\le4$ (Theorem~\ref{thm:symmetric}), and $d(V_N,\chi)=\dcl(K)\le4$ for regular highest weight (Theorem~\ref{thm:general}). The value $4$ is attained by the Valentiner sectors in $\Sym^N(\C^3)$. They have dimension $\ge2$ for $N=12,18,24,30,\dots$ (the invariants on $\C^3$ have degrees $6,12,30,45$ \cite{ShephardTodd1954}, so the first sector of odd degree and dimension $\ge2$ is at $N=57$).
\end{theorem}
\begin{proof}
A finite $K\subset\SU(3)$ is reducible, irreducible imprimitive, or primitive. A reducible group in dimension three has an invariant line $\C v$, hence the linear invariant $A\mapsto\me vAv$ (Proposition~\ref{prop:lowt}). On $\CP^2$ it restricts to $\abs{\braket v\psi}^2-\tfrac13$, non-constant. An irreducible imprimitive group permutes three lines (the blocks have equal dimension and $3$ is prime), which are mutually orthogonal by uniqueness of the invariant inner product, so it is monomial in an orthonormal basis. Then $A\mapsto\sum_iA_{ii}^2$ is $K$-invariant and not a multiple of $\tr A^2$, so $m_K(2)\ge1$, while $m_K(1)=0$ by irreducibility. On $\CP^2$ the invariant restricts to $\sum_i\abs{\psi_i}^4$, non-constant. By Blichfeldt's classification \cite[Part~II, Ch.~XII]{MillerBlichfeldtDickson1916}, \cite{GrimusLudl2012} the primitive finite subgroups of $\PU(3)$ are exactly the six groups of Table~\ref{tab:molien}, whose Molien excess gives $\dcl(K)$. It remains to see that the invariant survives restriction to $\CP^2$, which kills all components of $S^k(\fsu(3))$ other than the $H_{k'}=V(k'\omega_1+k'\omega_2)$, $k'\le k$. By Lemma~\ref{lem:minimal}, $\dcl(K,\CP^2)=\min\{k\ge1:H_k^K\ne0\}$, and $\dim H_k^K=\langle\abs{\chi_{\Sym^k}}^2\rangle_K-\langle\abs{\chi_{\Sym^{k-1}}}^2\rangle_K$ is a character computation. For $k=1,2,3,4$ it gives $(0,1,2,5)$, $(0,1,1,3)$, $(0,0,1,3)$, $(0,0,1,1)$, $(0,0,1,1)$, $(0,0,0,1)$ for $\Sigma(36\times3)$, $\Sigma(60)$, $\Sigma(72\times3)$, $\Sigma(168)$, $\Sigma(216\times3)$, $\Sigma(360\times3)$, so the first non-zero degree is $\dcl(K)$ in every case. For the Valentiner group the sequence continues as $\dim H_k^K=0,0,0,1,1,2,1,3,3,5,5,8$ for $k=1,\dots,12$. (These numbers, like those of Table~\ref{tab:molien}, are computed in exact integer arithmetic, see Appendix~\ref{app:numerics}. They are confirmed by the codes of Section~\ref{sec:numerics}.) The values of $t_K$ are in Table~\ref{tab:molien}. In case (a) and for monomial groups they follow from Proposition~\ref{prop:lowt}. The consequences follow from Theorems~\ref{thm:symmetric} and \ref{thm:general}, and the Valentiner sectors have $d=4$ for $N\ge N_0$ by Theorem~\ref{thm:symmetric}, with $N=12$ verified directly (Section~\ref{sec:numerics}).
\end{proof}

\subsection{Higher dimensions}

\begin{conjecture}\label{conj:design}
For every finite $K\subset\U(n)$, $\dcl(K)=t_K+1$.
\end{conjecture}

By Proposition~\ref{prop:lowt} and Theorem~\ref{thm:su3cap} this holds for $n\le3$ and, in every dimension, for reducible $K$ and for irreducible $K$ whose adjoint representation is reducible over $\R$. By the classification of Bannai, Navarro, Rizo and Tiep \cite{BannaiNavarroRizoTiep2020} (building on Guralnick--Tiep), a finite subgroup of $\U(n)$, $n\ge3$, is never a unitary $4$-group, and the unitary $2$- and $3$-groups form an explicit list. For $t_K\ge2$ the conjecture is therefore the statement that for each group in that list the first non-Haar invariant of $\Ad^{\otimes(t_K+1)}$ can be chosen symmetric (for $t_K=1$ it says that the real representation $\Ad(K)$ is reducible, by Proposition~\ref{prop:lowt}). For the Clifford groups in dimension $2^m$ ($t_K=3$) the natural candidate is $f(A)=\sum_{P\ne1}\tr(PA)^4$, the sum over the Pauli group, which is Clifford-invariant of degree $4$. For two qubits we verified the conjecture directly. The Clifford group has order $11520$ modulo phases, frame potentials $1,2,6,29$ (against $1,2,6,24$ for $\U(4)$), Molien excess $m_K(k)=0,0,0,2,1$ for $k=1,\dots,5$, and $f$ is not $\U(4)$-invariant. So $t_K=3$ and $\dcl=4$.

\begin{corollary}[conditional cap]\label{cor:cap}
Assume Conjecture~\ref{conj:design}. Then for every $n\ge3$, every finite $K\subset\SU(n)$, every regular highest weight and every character $\chi$, $d(V_N,\chi)=\dcl(K)\le4$ for all admissible $N\ge N_0(K,\lambda)$. The same holds for the symmetric powers $\Sym^N(\C^n)$ whenever $\dcl(K,\CP^{n-1})=\dcl(K)$, which can fail for $n\ge4$ (Theorem~\ref{thm:symcap}). So for $G=\SU(n)$ the maximal asymptotic distance of a finite-group symmetry sector on a regular orbit is $6$, attained only for $n=2$ and icosahedral symmetry. (For other $G$ see Theorem~\ref{thm:finitecap}.)
\end{corollary}
\begin{proof}
$t_K\le3$ for $n\ge3$ by \cite[Cor.~2]{BannaiNavarroRizoTiep2020}. For $n=2$, $t_K\le5$ with equality only for $Z(K)\cdot\mathrm{SL}_2(5)$, the binary icosahedral group. Apply Theorems~\ref{thm:general} and \ref{thm:symmetric}.
\end{proof}

\subsection{Symmetric powers}\label{subsec:symcap}

For the minimal orbit the restriction map $S^k\to\Pol_{\le k}(\CP^{n-1})$ kills every $\SU(n)$-isotype of $S^k(\fsu(n))$ other than the $H_{k'}=V(k'\omega_1+k'\omega_{n-1})$, $k'\le k$, so a $K$-invariant of degree $\dcl(K)$ can be constant on $\CP^{n-1}$. For $n\le3$ this does not happen (Theorem~\ref{thm:su3cap}). For some $n\ge4$ it does. If $K\subset\mathrm{Sp}(n/2)\subset\SU(n)$ is irreducible, then $t_K=1$ and $\dcl(K)=2$ (Proposition~\ref{prop:lowt}), but the quadratic invariant is constant on $\CP^{n-1}$, on which $\mathrm{Sp}(n/2)$ acts transitively. For $K=2.J_2\subset\mathrm{Sp}(3)\subset\SU(6)$ the character tables give $\dcl(K,\CP^5)=6$. The symmetric powers of $\C^6$ thus carry sector codes with the distance of the icosahedral spin codes, the first one in $\Sym^{24}(\C^6)$, although $K$ is only a unitary $1$-design. The distance in the symmetric powers is therefore governed by a different classification.

\begin{theorem}[cap for symmetric powers]\label{thm:symcap}
Let $n\ge2$ and let $K\subset\SU(n)$ be finite. Then
\[
\begin{aligned}\dcl(K,\CP^{n-1})=\min\{k\ge1:\ &\Sym^k(\C^n)\text{ is}\\&\text{reducible under }K\},\end{aligned}
\]
and
\begin{enumerate}[label=\textup{(\roman*)},leftmargin=*]
\item $\dcl(K,\CP^{n-1})\le6$.
\item $\dcl(K,\CP^{n-1})\le4$ unless $n\in\{2,6,12\}$.
\item $\dcl(K,\CP^{n-1})=6$ if and only if the image of $K$ in $\mathrm{PU}(n)$ is conjugate to that of the binary icosahedral group ($n=2$), of $2.J_2\subset\mathrm{Sp}(3)\subset\SU(6)$, or of $2.G_2(4).2\subset\mathrm{Sp}(6)$ or $6.\mathrm{Suz}$ in $\SU(12)$, and $\dcl(K,\CP^{n-1})=5$ if and only if it is conjugate to that of $2.G_2(4)\subset\mathrm{Sp}(6)\subset\SU(12)$.
\end{enumerate}
Consequently $d(\Sym^N(\C^n),\chi)\le6$ for every $n$, every finite $K\subset\SU(n)$, every character $\chi$ and all admissible $N\ge N_0(K)$.
\end{theorem}
\begin{proof}
By Lemma~\ref{lem:minimal}, $\dcl(K,\CP^{n-1})=\min\{k\ge1:H_k^K\ne0\}$. Since $\End(\Sym^k(\C^n))\cong\bigoplus_{k'\le k}H_{k'}$ as representations of $\SU(n)$,
\[
\dim\End_K\big(\Sym^k(\C^n)\big)=1+\sum_{k'=1}^k\dim H_{k'}^K ,
\]
and the first $k$ with $H_k^K\ne0$ is the first $k$ for which $\Sym^k(\C^n)$ is reducible under $K$. By the theorem of Guralnick and Tiep on a problem of Koll\'ar and Larsen \cite[Thms.~1.1 and 1.2]{GuralnickTiep2008}, whose proof goes through the list of finite simple groups, the following holds for a Zariski closed subgroup $K\subset\mathrm{GL}_n(\C)$ that is irreducible on $\Sym^k(\C^n)$ for some $k\ge4$. Either $K$ contains $\mathrm{SL}_n(\C)$ or $\mathrm{Sp}_n(\C)$, or $k\le5$ and $K$ has a normal subgroup $\mathrm{SL}_2(5)$ (with $n=2$), $2.J_2$ ($n=6$), $2.G_2(4)$ or $6.\mathrm{Suz}$ ($n=12$). A finite group is Zariski closed and contains neither $\mathrm{SL}_n(\C)$ nor $\mathrm{Sp}_n(\C)$. So $\Sym^6(\C^n)$ is reducible for every finite $K$, and $\Sym^4(\C^n)$ is reducible unless $n\in\{2,6,12\}$. This proves (i) and (ii). For (iii), let $\Sym^4(\C^n)$ be irreducible under the finite group $K$, and let $L\lhd K$ be the normal subgroup above. The module $\C^n$ is faithful for $L$, and by the character tables a faithful module of $L$ of dimension $n$ is irreducible, because the irreducible characters of $\mathrm{SL}_2(5)$, $2.J_2$ and $2.G_2(4)$ that are non-trivial on the center have degree at least $2$, $6$ and $12$, and those of $6.\mathrm{Suz}$ with a central character of order $2$, $3$, $6$ have degree at least $220$, $66$, $12$. So $L$ acts by a faithful irreducible character $\chi$ of degree $n$. The normalizer of $L$ in $\mathrm{GL}_n(\C)$ acts on $L$ by automorphisms that fix $\chi$, and by Schur's lemma only the scalars act trivially. For $\mathrm{SL}_2(5)$, $2.J_2$ and $6.\mathrm{Suz}$ there are two such characters. They are exchanged by the outer automorphism, since they do not extend to $2.A_5.2$, $2.J_2.2$ and $6.\mathrm{Suz}.2$, whose faithful irreducible characters have degree at least $4$, $12$ and $24$. So the two representations have the same image, and the normalizer of $L$ is generated by $L$ and the scalars. The character of degree $12$ of $2.G_2(4)$ is unique and extends to $2.G_2(4).2$. There the normalizer is generated by $2.G_2(4).2$ and the scalars. Hence the image of $K$ in $\mathrm{PU}(n)$ is that of $L$, or that of $L.2$ for $L=2.G_2(4)$. The norms of $\Sym^5\chi$ for $\mathrm{SL}_2(5)$, $2.J_2$, $2.G_2(4)$, $2.G_2(4).2$, $6.\mathrm{Suz}$ are $1,1,2,1,1$, by a computation with the character tables \cite{ConwayEtAl1985,GAP4} (Appendix~\ref{app:numerics}). The characters of degree $12$ of $2.G_2(4)$ and $2.G_2(4).2$ are symplectic. The last statement follows from Theorem~\ref{thm:symmetric}.
\end{proof}

\subsection{A finite cap for every compact group}\label{subsec:finitecap}

The numerical caps above use classifications that are special to $\SU(2)$ and $\SU(3)$. That some finite cap exists is a general fact. Since $\dcl(K)$ depends only on the image $\bar K=\Ad(K)\subset\Ad(G)$ and on the semisimple part $\fg'=[\fg,\fg]$ (the center of $\fg$ is fixed by $K$ and $S(\fg)^G=S(\mathfrak z)\otimes S(\fg')^G$), we may define, for a compact connected non-abelian $G$,
\[
D(G)=D(\fg')=\sup\{\dcl(K):\ K\subset G\text{ finite}\}.
\]
Nothing depends on the choice of $G$ with given $\fg'$. The preimage $L\subset G$ of a finite subgroup $\bar K\subset\Ad(G)$ is a compact Lie group whose identity component is the central torus $L^\circ=Z(G)^\circ$. Since $H^2(L/L^\circ,L^\circ)$ is annihilated by $n=\abs{L/L^\circ}$ and $L^\circ$ is divisible, the extension $L$ of $L/L^\circ$ by $L^\circ$ is induced from an extension by the $n$-torsion subgroup of $L^\circ$. So $L$ contains a finite subgroup meeting all its components, which then maps onto $\bar K$.

\begin{theorem}[finiteness of the cap]\label{thm:finitecap}
Let $G$ be a compact connected non-abelian Lie group. There is a constant $M(G)$ such that every finite subgroup $K\subset G$ satisfies
\[
\dcl(K)\le2\qquad\text{or}\qquad\abs{\Ad(K)}\le M(G).
\]
Consequently $D(G)\le\max(2,M(G))<\infty$. If $D(G)\ge3$, every subgroup attaining it has $\abs{\Ad(K)}\le M(G)$, so that $D(G)$ is a maximum over finitely many conjugacy classes of subgroups of $\Ad(G)$. Moreover $D(\fg_1\oplus\fg_2)=\min(D(\fg_1),D(\fg_2))$ for non-zero compact semisimple $\fg_1,\fg_2$.
\end{theorem}
\begin{proof}
Let $\fg'=\bigoplus_{i=1}^s\fg_i$ be the decomposition into simple ideals, each preserved by $\Ad(G)$, and $B_i$ the Killing form of $\fg_i$. The $G$-invariant quadratic forms on $\fg'$ are the combinations of the $B_i$. By Jordan's theorem \cite{Jordan1878} applied to $\bar K\subset\mathrm{GL}(\fg'_\C)$ there is an abelian normal subgroup $\bar A\subset\bar K$ of index $\le J=J(\dim\fg')$.

Decompose each $\fg_{i,\C}$ into $\bar A$-weight spaces $\fg_{i,\chi}$ and put $V_{i,[\chi]}=(\fg_{i,\chi}\oplus\fg_{i,\chi^{-1}})\cap\fg_i$, so that $\fg_i=\bigoplus_{[\chi]}V_{i,[\chi]}$, orthogonally for $B_i$, over the classes $[\chi]=\{\chi,\chi^{-1}\}$ that occur. Since $\bar A$ is normal, $\bar K$ permutes the $V_{i,[\chi]}$ for each fixed $i$. For a $\bar K$-orbit $\mathcal O$ of classes in the factor $i$ the form $q_{\mathcal O}(x)=-B_i(P_{\mathcal O}x,P_{\mathcal O}x)$, $P_{\mathcal O}$ the projection onto $\bigoplus_{[\chi]\in\mathcal O}V_{i,[\chi]}$, is $K$-invariant. If $\mathcal O$ is not the set of all classes of the factor $i$, then $q_{\mathcal O}$ is not a combination of the $B_j$ (it vanishes on $\fg_j$, $j\ne i$, and on a non-zero subspace of $\fg_i$, and is positive on another), so $\dcl(K)\le2$.

Otherwise every factor has a single orbit. Then for each $i$ either $\bar A$ acts trivially on $\fg_i$, or $\fg_i^{\bar A}=0$. Let $H$ be the product of the adjoint groups of the factors of the second kind. The group $\bar A$ embeds in $H$ as a finite abelian subgroup with $\mathfrak h^{\bar A}=0$. By Borel--Serre \cite{BorelSerre1953} every finite supersolvable, in particular every finite abelian, subgroup of a compact connected Lie group normalizes a maximal torus. So $\bar A$ normalizes a maximal torus $T_H$ of $H$. Let $W_A\subset W(H)$ be its image. The group $\bar A\cap T_H$ is contained in the fixed group $T_H^{W_A}$, whose Lie algebra $\mathfrak t_H^{W_A}\subset\mathfrak h^{\bar A}$ is zero, so $T_H^{W_A}$ is finite, of order bounded by a constant $c(H)$ (there are finitely many subgroups $W_A$). Hence $\abs{\bar A}\le\abs{W(H)}\,c(H)$ and $\abs{\bar K}\le J\,\abs{W(H)}\,c(H)$. The maximum of this bound over the finitely many choices of $H$ is $M(G)$.

For $\abs{\bar K}\le M$, Noether's bound \cite{Noether1916} says that $S(\fg')^K$ is generated in degrees $\le M$. Since $S(\fg')^K\supsetneq S(\fg')^G$ (the transcendence degrees are $\dim\fg'$ and the rank), some generator of degree $\le M$ is not $G$-invariant, so $\dcl(K)\le M$. Up to conjugacy there are only finitely many subgroups of $\Ad(G)$ of order $\le M$ (a finite group has finitely many homomorphisms into a compact Lie group up to conjugacy, by Weil's rigidity theorem \cite{Weil1964} and compactness of the space of homomorphisms).

For the last statement, a finite subgroup $\bar K$ of $\Ad(G_1)\times\Ad(G_2)$ lies in $\bar K_1\times\bar K_2$, the product of its projections, so $\dcl(\bar K)\le\dcl(\bar K_1\times\bar K_2)$. Moreover $S(\fg_1\oplus\fg_2)^{K_1\times K_2}=S(\fg_1)^{K_1}\otimes S(\fg_2)^{K_2}$ gives $\dcl(K_1\times K_2)=\min(\dcl(K_1),\dcl(K_2))$.
\end{proof}

\begin{corollary}[bounded limiting distance, for every $G$]\label{cor:bounded}
Let $G$ be a compact connected non-abelian Lie group and $\lambda$ a regular dominant weight. For every finite $K\subset G$, every irreducible representation $\rho$ of $K$ and all admissible $N\ge N_0(K,\rho,\lambda)$,
\[
d(V_N,\rho)\le D(G)<\infty .
\]
The known values and bounds are collected in Table~\ref{tab:D}.
\end{corollary}
\begin{proof}
Theorems~\ref{thm:general}, \ref{thm:isotypesgeneral} and \ref{thm:finitecap}.
\end{proof}

\subsection{Values of \texorpdfstring{$D$}{D}}\label{subsec:valuesummary}

Beyond $\fsu(2)$ and $\fsu(3)$ the cap can be computed where the finite subgroups are classified. In Appendix~\ref{subsec:values} we prove $D(\fsu(4))=4$ and $D(\fsu(5))=3$ (Theorems~\ref{thm:su4}, \ref{thm:su5}), using the classification of unitary $t$-groups \cite{BannaiNavarroRizoTiep2020} and exact Molien series, and the lower bounds $D(\mathfrak{so}(n))\ge4$ for $n\ge5$ and $D(\mathfrak g_2)\ge4$ (Proposition~\ref{prop:son}). The data are collected in Table~\ref{tab:D}. There we prove Conjecture~\ref{conj:design} for $n\le5$, for the unitary $3$-groups inside the qubit Clifford groups and for the unitary $2$-groups inside the Clifford groups of odd prime-power dimension (Proposition~\ref{prop:clifford}). The cases that remain open are listed at the end of the appendix.

\section{Codes inside a sector}\label{sec:beyond}

The caps of Section~\ref{sec:caps} concern the sector as a whole. A proper subspace of a sector can have larger distance, and how much larger is again decided by the invariants of $K$. For a subspace $C\subset V_N$ of dimension $\ge2$ with projector $P_C$ we write $d(C)$ for its distance, the smallest $t$ for which some $X\in\mathcal E_t(N)$ has $P_CXP_C\notin\C P_C$.

\begin{proposition}[reduction]\label{prop:reduction}
Let $K\subset G$ be closed, $\chi$ a character and $C\subset M_\chi(N)$ a subspace of dimension $\ge2$. Then $P_CXP_C=P_CX^KP_C$ for every $X\in\End(V_N)$, and $d(C)>t$ if and only if
\[
P_C\,\pi_N(\sym f)\,P_C\in\C P_C\quad\text{for all }f\in(S^{\le t})^K .
\]
\end{proposition}
\begin{proof}
$P_C=P_CP_\chi=P_\chi P_C$, so $P_CXP_C=P_C(P_\chi XP_\chi)P_C=P_C(P_\chi X^KP_\chi)P_C$ by Lemma~\ref{lem:compression}, and $\mathcal E_t(N)^K=\pi_N\big(\sym(S^{\le t})^K\big)$.
\end{proof}

\begin{corollary}[distance spectrum]\label{cor:spectrum}
\textup{(i)} For $G=\SU(2)$ and $C\subset M_\chi(j)$, $d(C)$ is the smallest $\ell\ge1$ for which $P_C\,\pi_j(\sym h)P_C\notin\C P_C$ for some $h\in H_\ell^{\bar K}$. The distance of every code inside a sector of $K$ is therefore the degree of a $\bar K$-invariant spherical harmonic:
\[
\begin{aligned}T:&\quad3,\,4,\,6,\,7,\,8,\,9,\dots\\ O:&\quad4,\,6,\,8,\,9,\,10,\,12,\dots\\ I:&\quad6,\,10,\,12,\,15,\,16,\,18,\dots\end{aligned}
\]
In particular a code on which the icosahedral group acts by a character never has distance $7$, $8$ or $9$, at any spin and in any dimension.

\textup{(ii)} For $\Sym^N(\C^n)$ the same holds with the spaces $H_k^K$, $k\le N$, of $K$-invariant harmonics of bidegree $(k,k)$ on $\CP^{n-1}$. For the Valentiner group $H_k^K\ne0$ for all $4\le k\le12$, and therefore for all $k\ge4$. Indeed, the spaces $H_k$ form the graded ring of the polynomials of bidegree $(k,k)$ in $\psi,\bar\psi$ modulo $\sum_i\psi_i\bar\psi_i$, an integral domain, so the product of non-zero elements of $H_a^K$ and $H_b^K$ is a non-zero element of $H_{a+b}^K$, and every $k\ge12$ is of the form $4a+5b$. So there is no gap above the cap.
\end{corollary}
\begin{proof}
(i) $\mathcal E_t(j)=\bigoplus_{\ell\le t}T^\ell$ with $T^\ell\cong H_\ell$, so $\mathcal E_t(j)^K$ is spanned by the scalars and the operators $\pi_j(\sym h)$, $h\in H_\ell^{\bar K}$, $1\le\ell\le t$. Apply Proposition~\ref{prop:reduction}. The degrees are read off the Molien series of invariant harmonics, $(1+t^6)/((1-t^3)(1-t^4))$, $(1+t^9)/((1-t^4)(1-t^6))$ and $(1+t^{15})/((1-t^6)(1-t^{10}))$. (ii) is the same argument with $\mathcal E_t(N)=T_N(\Pol_{\le t})$ (Proposition~\ref{prop:symbol}) and the numbers $\dim H_k^K$ of Theorem~\ref{thm:su3cap}.
\end{proof}

By Proposition~\ref{prop:reduction}, a code of distance $>t$ inside $M=M_\chi(N)$, $m=\dim M$, is a subspace on which finitely many Hermitian $m\times m$ matrices are simultaneously scalar, namely the compressions $A_1,\dots,A_n$ to $M$ of a basis of the non-scalar invariants of degree $\le t$. Whether such a subspace exists is the question whether a joint higher-rank numerical range is non-empty \cite{ChoiKribsZyczkowski2006,LiPoon2011}.

\begin{proposition}[existence]\label{prop:existence}
Let $n$ be the dimension, modulo scalars, of the space of compressions to $M$ of the $K$-invariant errors of degree $<d'$, and let $A_1,\dots,A_n$ be Hermitian representatives of a basis. The sector $M$ contains a code of dimension $k$ and distance $\ge d'$ if one of the following conditions holds.
\begin{enumerate}[label=\textup{(\alph*)},leftmargin=*]
\item $n\le1$ and $m\ge2k-1$ \cite{ChoiKribsZyczkowski2006}. For a qubit, if $a_1\le a_2\le a_3$ are eigenvalues of $A_1$ with orthonormal eigenvectors $v_1,v_2,v_3$, the code is $\operatorname{span}\{v_2,\ c\,v_1+s\,v_3\}$ with $c^2a_1+s^2a_3=a_2$ and $c^2+s^2=1$.
\item $n\le2$ and $m\ge3k-2$ \cite{LiPoonSze2009}, applied to $A_1+iA_2$.
\item $m\ge(k-1)(n+1)^2$ \cite[Prop.~2.4]{LiPoon2011}.
\end{enumerate}
\end{proposition}

\begin{corollary}[no cap inside a sector]\label{cor:nocap}
Let $K\subset G$ be finite and $\chi$ a character. For every $t$ and $k$ there is $N_1$ such that for all admissible $N\ge N_1$ the sector $M_\chi(N)$ contains a code of dimension $k$ and distance $>t$.
\end{corollary}
\begin{proof}
$n\le\dim(S^{\le t})^K$ does not depend on $N$, while $\dim M_\chi(N)=\frac{\abs{Z_K}}{\abs K}\dim V_N\,(1+o(1))\to\infty$ by Proposition~\ref{prop:tracegeneral} with $u=1$. Apply Proposition~\ref{prop:existence}(c).
\end{proof}

For the polyhedral groups the first one or two invariants are isolated, and parts (a) and (b) give explicit thresholds.

\begin{corollary}\label{cor:thresholds}
A sector of dimension $m\ge3$ contains a qubit code of distance $\ge4$, $6$, $10$ for $\bar K=T$, $O$, $I$, and of distance $\ge5$ for the Valentiner group in $\Sym^N(\C^3)$. A sector of dimension $m\ge4$ contains a qubit code of distance $\ge6$, $8$, $12$ for $T$, $O$, $I$, and of distance $\ge6$ for the Valentiner group.
\end{corollary}
\begin{proof}
Below degree $4$, $6$, $10$ the groups $T$, $O$, $I$ have one invariant harmonic, of degree $3$, $4$, $6$, and below degree $6$, $8$, $12$ they have two, of degrees $(3,4)$, $(4,6)$, $(6,10)$. The Valentiner group has one invariant on $\CP^2$ of degree $4$ and one of degree $5$. Apply Proposition~\ref{prop:existence}(a) and (b) with $k=2$.
\end{proof}

\begin{table*}[ht]
\centering\small\setlength{\tabcolsep}{6pt}
\begin{tabular}{@{}llclcl@{}}
\toprule
group & system & $m$ & invariants made scalar & $d$ & status\\
\midrule
$T$ & spin $18$ & 4 & $3,4$ & 6 & Corollary~\ref{cor:thresholds}\\
$O$ & spin $24$ & 3 & $4$ & 6 & Corollary~\ref{cor:thresholds}\\
$T$ & spin $24$ & 5 & $3,4,6,6$ & 7 & numerical\\
$O$ & spin $36$ & 4 & $4,6$ & 8 & Corollary~\ref{cor:thresholds}\\
$T$ & spin $36$ & 7 & $3,4,6,6,7,8$ & 9 & numerical\\
$I$ & spin $60$ & 3 & $6$ & 10 & Corollary~\ref{cor:thresholds}\\
$I$ & spin $90$ & 4 & $6,10$ & 12 & Corollary~\ref{cor:thresholds}\\
$I$ & spin $120$ & 5 & $6,10,12$ & 15 & numerical\\
Valentiner & $\Sym^{24}(\C^3)$ & 3 & $4$ & 5 & Corollary~\ref{cor:thresholds}\\
Valentiner & $\Sym^{30}(\C^3)$ & 4 & $4,5$ & 6 & Corollary~\ref{cor:thresholds}\\
Valentiner & $\Sym^{42}(\C^3)$ & 6 & $4,5,6,6$ & 7 & numerical\\
\bottomrule
\end{tabular}
\caption{Qubit codes inside sectors of the trivial character. For each group and for the distances listed the table gives the smallest system in which we found one. Here $m$ is the dimension of the sector, and the fourth column lists the degrees of the invariants that are scalar on the code. ``Corollary'' means that $d\ge$ the value is proved and that $d$ is not larger is numerical. ``Numerical'' means a solution of the Knill--Laflamme equations with residual $<10^{-13}$ at a regular zero (Jacobian of full rank). We verified every code with two independent sets of errors.}\label{tab:subsector}
\end{table*}

Table~\ref{tab:subsector} lists the smallest codes we found. The smallest code above the cap of a single spin that we found has tetrahedral symmetry and distance $7$ in spin $24$. The smallest one whose existence is proved has octahedral symmetry and distance $8$ in spin $36$. For the icosahedral group a single scalar condition raises the distance from $6$ to $10$.

\section{Computations}\label{sec:numerics}

Unless stated otherwise, the codes below are sectors of one-dimensional characters. We compute the distance by compressing every word of degree $t=1,2,\dots$ in the generators to the sector and testing whether the compression is a scalar (relative deviation $>10^{-9}$ of the traceless part). A sector counts as a code if its dimension is at least two.

\paragraph{A single spin.} Table~\ref{tab:spin} covers integer spins and all characters of $\bar K\in\{D_3,D_4,T,O,I\}$. In every one of the $411$ codes $d=\dcl$, and the first code of each family already has $d=\dcl$, as Theorem~\ref{thm:su2cap} asserts for every spin. The icosahedral family contains a qubit in spin $30$ (the two $I$-invariant harmonics of degree $30$) with $d=6$. It corrects all errors $J_a$ and $J_aJ_b$.

\begin{table*}[ht]
\centering\small
\begin{tabular}{@{}lrrrrrr@{}}
\toprule
$\bar K$ & $\abs{\bar K}$ & $\dcl$ & spins $j$ & codes & with $d=\dcl$ & largest code dimension\\
\midrule
$D_3$ & 6 & 2 & $1$--$40$ & 73 & 73 & 14\\
$D_4$ & 8 & 2 & $1$--$40$ & 140 & 140 & 11\\
$T$ & 12 & 3 & $1$--$40$ & 96 & 96 & 7\\
$O$ & 24 & 4 & $1$--$60$ & 86 & 86 & 6\\
$I$ & 60 & 6 & $1$--$60$ & 16 & 16 & 3\\
\bottomrule
\end{tabular}
\caption{Spin codes with finite point-group symmetry. The table covers all sectors of all characters of $\bar K$ with dimension $\ge2$ and integer $j$. Error basis $(n\cdot J)^k$ for a fixed set of directions $n$, which spans the same space as the words in $J_x,J_y,J_z$ and is numerically stable. An independent computation with the tensor operators $T^\ell_q$ as error basis gives the same distances.}\label{tab:spin}
\end{table*}

\begin{figure*}[ht]
\centering
\includegraphics[width=0.78\textwidth]{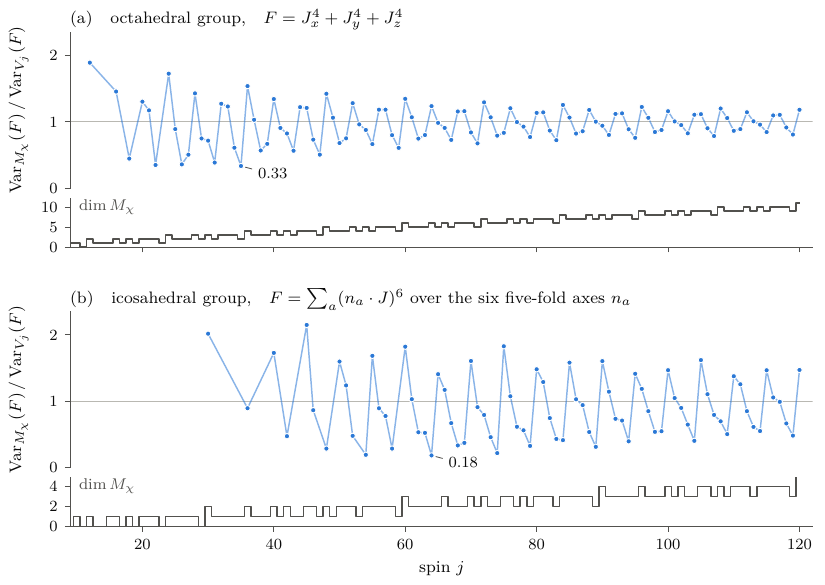}
\caption{The mechanism of Theorem~\ref{thm:su2}. Shown is the ratio of the spectral variance of the lowest-degree invariant on the trivial sector to its variance on all of $V_j$, for (a) $K=O$ (degree $4$) and (b) $K=I$ (degree $6$), at all spins $j\le120$ at which the sector is a code. The strip below each panel shows the dimension of the sector. The ratio tends to $1$ with fluctuations of relative size $O(\abs K/j)$. The sawtooth follows the jumps of the sector dimension. The sign is what matters for the distance, and it never changes. The smallest values, $0.33$ and $0.18$, are marked.}\label{fig:variance}
\end{figure*}

\paragraph{All isotypes, integer and half-integer spin.} Table~\ref{tab:isotypes} extends the test to all irreducible representations $\rho$ of the binary groups $2D_3,2D_4,2T,2O,2I\subset\SU(2)$ and all $j\le40$, integer and half-integer. We obtain the isotypes from the eigenspaces of a random $K$-invariant Hermitian operator, grouped by character. The subsystem condition $P_\rho XP_\rho\in\operatorname{span}\{\pi_j(k)P_\rho\}$ is tested for $X=(n\cdot J)^t$ on $45$ random directions. In $1176$ of $1179$ subsystem codes $d=\dcl(K,\rho)$. The three exceptions are the codes of Corollary~\ref{cor:exceptional}, where $d$ is larger and is established by exact computation. An independent computation reproduces the table, with the isotypic projectors obtained from the character table of $K$ and the tensor operators as errors.

\begin{table*}[ht]
\centering\small
\begin{tabular}{@{}lrrrl@{}}
\toprule
$K$ & isotypes with $m\ge2$ & of these $d_\rho=1$ & $d=\dcl(K,\rho)$ & exception\\
\midrule
$2D_3$ & 222 & 145 & 222 & --\\
$2D_4$ & 253 & 140 & 253 & --\\
$2T$ & 242 & 96 & 241 & $j=\tfrac{11}2$, $d_\rho=2$, $d=2$\\
$2O$ & 247 & 46 & 246 & $j=\tfrac{23}2$, $d_\rho=2$, $d=3$\\
$2I$ & 215 & 3 & 214 & $j=\tfrac{59}2$, $d_\rho=2$, $d=5$\\
\bottomrule
\end{tabular}
\caption{Isotypes of all irreducible representations of the binary dihedral and polyhedral groups in $V_j$, $j\le40$ (integer and half-integer), with multiplicity $m\ge2$, and their subsystem distance compared with $\dcl(K,\rho)$ of Definition~\ref{def:dclrho}.}\label{tab:isotypes}
\end{table*}

\paragraph{\boldmath$\SU(3)$.} Table~\ref{tab:su3codes} lists, for the six primitive groups, all sectors of all characters in $\Sym^N(\C^3)$, $N\le30$, of dimension $\ge2$. The groups are generated from the same explicit matrices as in Table~\ref{tab:molien} (so $\Sigma(36\times3)$, $\Sigma(72\times3)$, $\Sigma(216\times3)$ and $\Sigma(360\times3)$ contain the center and only $3\mid N$ admits a trivial central character), the sectors are the joint eigenspaces of the generators, and the errors of degree $\le t$, $t\le3$, are spanned by the powers $\pi_N(X)^s$, $s\le t$, of $170$ random Hermitian $X\in\mathfrak{gl}(3)$ (the symmetric cube of $\mathfrak{gl}(3)$ has dimension $165$). In every code $d=\dcl(K)$, including the first code of each family. The Valentiner group gives a qubit in $\Sym^{12}(\C^3)$ with $d=4$, the maximal value for a finite subgroup of $\SU(3)$ (Theorem~\ref{thm:su3cap}). The same computation for the irreducible monomial groups $\Delta(3m^2)=T[m]\rtimes A_3$ and $\Delta(6m^2)=T[m]\rtimes S_3$ of Proposition~\ref{prop:monomial}, $2\le m\le12$, for which $\dcl(K)=\dcl(K,\CP^2)=2$, gives $661$ codes in $\Sym^N(\C^3)$, $N\le30$, all of distance $2$. No sector of an irreducible subgroup of $\SU(3)$ that we computed in a symmetric power exceeds the classical distance, in contrast to the reducible groups of Proposition~\ref{prop:accident}(iii).

\begin{table*}[ht]
\centering\footnotesize\setlength{\tabcolsep}{4pt}
\begin{tabular}{@{}lrrrlrrll@{}}
\toprule
$K$ & $\dcl$ & codes & $d=\dcl$ & $N$ & chars & first ($N$, dim) & non-scalar at $d$ & below $d$\\
\midrule
$\Sigma(36\times3)$ & 2 & 30 & 30 & 6--30 & 4 & $(6,\,2)$ & $0.11$--$0.83$ & $<10^{-14}$\\
$\Sigma(60)$ & 2 & 18 & 18 & 6--30 & 1 & $(6,\,2)$ & $0.25$--$0.90$ & $<10^{-14}$\\
$\Sigma(72\times3)$ & 3 & 24 & 24 & 12--30 & 4 & $(12,\,3)$ & $0.18$--$0.99$ & $<10^{-14}$\\
$\Sigma(168)$ & 3 & 10 & 10 & 12--30 & 1 & $(12,\,2)$ & $0.13$--$0.54$ & $<10^{-14}$\\
$\Sigma(216\times3)$ & 3 & 8 & 8 & 12--30 & 3 & $(12,\,2)$ & $0.21$--$0.99$ & $<10^{-14}$\\
$\Sigma(360\times3)$ & 4 & 4 & 4 & 12--30 & 1 & $(12,\,2)$ & $0.25$--$0.44$ & $<10^{-14}$\\
\bottomrule
\end{tabular}
\caption{Sectors of one-dimensional characters of the primitive finite subgroups of $\SU(3)$ in $\Sym^N(\C^3)$, $N\le30$, with dimension $\ge2$. The columns give the number of codes, the number with $d=\dcl(K)$, the values of $N$ at which codes occur, the number of distinct characters involved, the first code, the range over the codes of the largest non-scalar part of the compressions of $\pi_N(X)^d$ (operator norm of the traceless part, over $170$ random Hermitian $X\in\mathfrak{gl}(3)$, with $\pi_N(X)$ normalized to unit root-mean-square eigenvalue), and the largest such value for the powers below $d$. In total there are 94 codes, all with $d=\dcl$.}\label{tab:su3codes}
\end{table*}

\paragraph{A regular orbit.} To test Theorem~\ref{thm:general} away from the minimal orbit we computed the sectors of the same six groups in $V_N=V(N\omega_1+N\omega_2)$ of $\SU(3)$, $2\le N\le6$ (dimension $(N+1)^3\le343$), realized as the top Casimir eigenspace of $\Sym^N(\C^3)\otimes\Sym^N(\C^3)^*$, with the same error basis. All $35$ sectors of dimension $\ge2$ have $d=\dcl(K)$ ($17$, $3$, $12$, $1$, $1$, $1$ sectors for $\Sigma(36\times3)$, $\Sigma(60)$, $\Sigma(72\times3)$, $\Sigma(168)$, $\Sigma(216\times3)$, $\Sigma(360\times3)$), among them a Valentiner qubit in $V(6\omega_1+6\omega_2)$ with $d=4$. This does not extend to all representations. For $\Sigma(60)$ in $V(5\omega_1+3\omega_2)$ the trivial sector has $d\ge3>\dcl$ (Proposition~\ref{prop:accident}).

\paragraph{Large monomial groups.} The sector dimensions in the two examples after Proposition~\ref{prop:monomial} are character sums over the groups of order $1014$ and $48\,020$, with the Schur polynomials evaluated by the Jacobi--Trudi determinant. For $\Delta(6\cdot13^2)$ in $V(6\omega_1+6\omega_2)$ the sector of the trivial character was also built from explicit matrices. The compressions of the errors of degree $\le3$ are scalars to $10^{-9}$, and those of degree $4$ are not, so $d=4$. We computed the distances in Proposition~\ref{prop:accident} from explicit matrices in the same way. They give $d=2$ and $d=3$ in (i) and (ii), and in (iii) a sector of dimension two with $d=3$ for the tetrahedral group with $N=12$, $m=37$ (a group of order $888$) and one with $d=6$ for the icosahedral group with $N=60$, $m=181$. In the example for $\SU(2)\times\SU(2)$ after the proposition the compressions of products of up to five generators are scalars to $10^{-15}$, and those of six are not.

The data behind Theorems~\ref{thm:su3cap} and \ref{thm:symcap} and the tests of Conjecture~\ref{conj:design} are given in Appendix~\ref{app:numerics}. Further checks, among them an exact verification of Theorem~\ref{thm:su2cap} up to the thresholds of Theorem~\ref{thm:effective}, and the methods for the codes of Table~\ref{tab:subsector} are documented with the code accompanying this article.

\section{Discussion}\label{sec:discussion}

Choosing a finite symmetry group and taking a symmetry sector is a common way to construct codes for spins, qudits and bosonic modes with collective noise. Our results show what this construction can deliver. For a fixed group the distance of large systems is determined by the group alone, and enlarging the system does not increase it. For a single spin this holds at every spin. The best sector code then has distance $6$ and icosahedral symmetry, and a code with more distance in the same error model cannot be a symmetry sector. For larger groups $G$ the same holds in the limit, with the bounds of Table~\ref{tab:caps}. The classical distance depends on the ambient group, and the icosahedral group, for example, has $\dcl=6$ in $\SO(3)$ but $2$ in $\SU(3)$.

Three routes to larger distance remain in the same error model. The first is a proper subspace of a sector, whose distance is again the degree of an invariant but is unbounded for large systems (Section~\ref{sec:beyond}). The second is a small system. For one-dimensional characters of finite subgroups of $\SU(2)$ this route is closed (Theorem~\ref{thm:su2cap}), while for $\SU(n)$, $n\ge3$, we found gains of two and up to five below the threshold (Propositions~\ref{prop:accident} and \ref{prop:monomial}). The isotypes of higher-dimensional representations do not help for large systems (Theorems~\ref{thm:isotypes} and \ref{thm:isotypesgeneral}), although three exceptional subsystem codes exceed their classical value below the threshold (Corollary~\ref{cor:exceptional}). The third route is a continuous stabilizer group, where the relevant notion is the intrinsic depth of \cite{KubischtaTeixeira2025}, and which is the subject of work in preparation. A disconnected group can already do better, since the normalizer of a maximal torus gives distance $4$ (Proposition~\ref{prop:monomial}).

The large single-particle spins used in current experiments and proposals are $j=5/2$ \cite{DeBryEtAl2026}, $7/2$ \cite{YuEtAl2025}, $9/2$ \cite{OmanakuttanEtAl2024} and $8$ \cite{ChalopinEtAl2018}. They are mostly too small for the sector codes studied here. For half-integer $j$ only cyclic and dihedral sectors exist, with $d\le2$, and the first tetrahedral, octahedral and icosahedral sector codes occur at $j=6$, $12$ and $30$. Our results apply directly to permutation-symmetric ensembles, where a spin code of distance $d$ becomes a permutation-invariant code of the same distance on $2j$ qubits \cite{KubischtaTeixeira2023,KubischtaTeixeira2025PI}, so that the icosahedral sector at $j=30$ is a $((60,2,6))$ code. They also apply to a fixed number of bosons in $n$ modes \cite{AydinAlbertBarg2026}. There a symmetry sector of a fixed finite group corrects, for large $N$, the loss of at most five bosons, and of at most three unless $n$ is $2$, $6$ or $12$ (Remark~\ref{rem:loss}). A single oscillator mode and codes without a fixed number of bosons, such as GKP, cat and rotation-symmetric codes, are not covered.

The sector of the trivial character can be regarded as a quantization of the orbifold $\Orb/K$, and the upper bound of Theorem~\ref{thm:general} as the statement that a Toeplitz operator with non-constant symbol on this quotient is not a scalar for large $N$. For smooth K\"ahler manifolds this follows from \cite{BordemannMeinrenkenSchlichenmaier1994}, and the orbifold case is treated in \cite{MaMarinescu2008}. We have not used these results, because the elementary estimates of Section~\ref{sec:asymptotic} are explicit and give the threshold of Theorem~\ref{thm:effective}.

Several questions remain open. The design conjecture (Conjecture~\ref{conj:design}) is open for the cases listed at the end of Appendix~\ref{subsec:values}, and the caps $D(\fg)$ are unknown beyond $\fsu(n)$, $n\le5$, in particular whether they exceed $4$ for $\mathfrak{so}(n)$ and $\mathfrak g_2$. We do not have an effective threshold in Theorems~\ref{thm:symmetric} and \ref{thm:general}, nor a description of the small systems that exceed the classical distance. In particular, we do not know whether such sectors exist in $\Sym^N(\C^n)$ for groups that act irreducibly on the modes. On singular orbits other than the minimal one the distance lies between $\dcl(K)$ and $\dcl(K,\Orb)$, and we have not determined it. Finally, the largest distance of a code inside a sector of given dimension is settled only for one and two invariants (Proposition~\ref{prop:existence}), and four entries of Table~\ref{tab:subsector} rest on numerics.

\section*{Code and data availability}

No experimental data were generated. The code that produces the tables and the numerical and exact-arithmetic checks reported in this article is openly available at \url{https://github.com/JanJakob1/symmetry-sector-codes} (Python~3.13, NumPy~2.5, SciPy~1.18). The invariant-theoretic data are computed in exact integer arithmetic and the exceptional codes in exact rational arithmetic. The check of Theorem~\ref{thm:su2cap} up to the threshold uses integer arithmetic modulo a prime, and the character computations for Theorem~\ref{thm:symcap} use GAP \cite{GAP4}. The variances of the invariants on the sectors, the codes of Table~\ref{tab:subsector} and all code distances were computed with NumPy/SciPy in double precision. Group closures, Molien series, frame potentials, sector projectors and compressions of all words up to the relevant degree are independent of any symbolic input except the generator matrices (those of \cite{GrimusLudl2010}, and Klein's \cite{Klein1884} for $\Sigma(168)$ and the binary polyhedral groups).

\section*{Author contributions and use of AI tools}

This is a single-author article. In preparing it the author made substantive use of an AI system, Claude (Anthropic), in the versions Opus~5.5 and Fable~5.2. The system was used for drafting and editing the text, for writing and running the numerical and exact-arithmetic computations, for literature search, and for proposing and checking steps of proofs. The explicit threshold of Theorem~\ref{thm:effective}, the proof of Theorem~\ref{thm:su2cap} for the polyhedral groups, Propositions~\ref{prop:accident} and \ref{prop:monomial}, Theorem~\ref{thm:symcap} and the material of Section~\ref{sec:beyond} were developed with Fable~5.2. The author is fully responsible for the content of the article.

\section*{Acknowledgments}

I thank Stefano Marti for introducing me to bosonic information processing and for encouraging me to pursue ideas freely.

\bibliographystyle{quantum}
\bibliography{refs}

@article{AydinAlbertBarg2026,
  author  = {Aydin, A. and Albert, V. V. and Barg, A.},
  title   = {Quantum error correction beyond {$\mathrm{SU}(2)$}: spin, bosonic, and permutation-invariant codes from convex geometry},
  journal = {PRX Quantum},
  volume  = {7},
  pages   = {010341},
  year    = {2026},
  doi     = {10.1103/kx3b-4nrp},
  eprint  = {2509.20545},
  archivePrefix = {arXiv}
}

@article{BannaiNavarroRizoTiep2020,
  author  = {Bannai, E. and Navarro, G. and Rizo, N. and Tiep, P. H.},
  title   = {Unitary {$t$}-groups},
  journal = {J. Math. Soc. Japan},
  volume  = {72},
  pages   = {909--921},
  year    = {2020},
  doi     = {10.2969/jmsj/82228222},
  eprint  = {1810.02507},
  archivePrefix = {arXiv}
}

@article{BannaiNakaharaZhaoZhu2019,
  author  = {Bannai, E. and Nakahara, M. and Zhao, D. and Zhu, Y.},
  title   = {On the explicit constructions of certain unitary {$t$}-designs},
  journal = {J. Phys. A},
  volume  = {52},
  pages   = {495301},
  year    = {2019},
  eprint  = {1906.04583},
  archivePrefix = {arXiv}
}

@article{BorelSerre1953,
  author  = {Borel, A. and Serre, J.-P.},
  title   = {Sur certains sous-groupes des groupes de {L}ie compacts},
  journal = {Comment. Math. Helv.},
  volume  = {27},
  pages   = {128--139},
  year    = {1953},
  doi     = {10.1007/BF02564557}
}

@misc{BradshawLaBordeMontero2025,
  author  = {Bradshaw, Z. P. and LaBorde, M. L. and Montero, D.},
  title   = {Symmetry-based quantum codes beyond the {P}auli group},
  year    = {2025},
  doi     = {10.1103/47pv-zzxb},
  eprint  = {2512.07908},
  archivePrefix = {arXiv}
}

@article{Chevalley1955,
  author  = {Chevalley, C.},
  title   = {Invariants of finite groups generated by reflections},
  journal = {Amer. J. Math.},
  volume  = {77},
  pages   = {778--782},
  year    = {1955},
  doi     = {10.2307/2372597}
}

@incollection{Feit1971,
  author  = {Feit, W.},
  title     = {The current situation in the theory of finite simple groups},
  booktitle = {Actes du Congr\`es International des Math\'ematiciens (Nice, 1970), Tome 1, pp. 55--93},
  publisher = {Gauthier-Villars},
  address   = {Paris},
  year      = {1971},
  nolink    = {true}
}

@article{GrimusLudl2010,
  author  = {Grimus, W. and Ludl, P. O.},
  title   = {Principal series of finite subgroups of {$\mathrm{SU}(3)$}},
  journal = {J. Phys. A},
  volume  = {43},
  pages   = {445209},
  year    = {2010},
  doi     = {10.1088/1751-8113/43/44/445209},
  eprint  = {1006.0098},
  archivePrefix = {arXiv}
}

@article{GrimusLudl2012,
  author  = {Grimus, W. and Ludl, P. O.},
  title   = {Finite flavour groups of fermions},
  journal = {J. Phys. A},
  volume  = {45},
  pages   = {233001},
  year    = {2012},
  doi     = {10.1088/1751-8113/45/23/233001},
  eprint  = {1110.6376},
  archivePrefix = {arXiv}
}

@misc{ECZoo,
  author  = {Albert, V. V. and Faist, P.},
  title  = {The {E}rror {C}orrection {Z}oo},
  howpublished = {\url{https://errorcorrectionzoo.org}, entries ``Clifford-group spin code'', ``Icosahedral spin code'' and ``Group-representation code'', accessed November 2026},
  nolink = {true},
  year   = {2026}
}

@article{Gross2021,
  author  = {Gross, J. A.},
  title   = {Designing codes around interactions: the case of a spin},
  journal = {Phys. Rev. Lett.},
  volume  = {127},
  pages   = {010504},
  year    = {2021},
  doi     = {10.1103/PhysRevLett.127.010504},
  eprint  = {2005.10910},
  archivePrefix = {arXiv}
}

@misc{HerbertGrossNewman2023,
  author  = {Herbert, X. and Gross, J. and Newman, M.},
  title   = {Qutrit codes within representations of {$\mathrm{SU}(3)$}},
  year    = {2023},
  eprint  = {2312.00162},
  archivePrefix = {arXiv}
}

@article{Jordan1878,
  author  = {Jordan, C.},
  title   = {M\'emoire sur les \'equations diff\'erentielles lin\'eaires \`a int\'egrale alg\'ebrique},
  journal = {J. Reine Angew. Math.},
  volume  = {84},
  pages   = {89--215},
  year    = {1878},
  url     = {https://eudml.org/doc/148348}
}

@book{Klein1884,
  author  = {Klein, F.},
  title     = {Vorlesungen \"uber das {I}kosaeder und die {A}ufl\"osung der {G}leichungen vom f\"unften {G}rade},
  publisher = {Teubner},
  address   = {Leipzig},
  year      = {1884},
  nolink    = {true}
}

@article{KnillLaflamme1997,
  author  = {Knill, E. and Laflamme, R.},
  title   = {Theory of quantum error-correcting codes},
  journal = {Phys. Rev. A},
  volume  = {55},
  pages   = {900--911},
  year    = {1997},
  doi     = {10.1103/PhysRevA.55.900}
}

@article{Kostant1963,
  author  = {Kostant, B.},
  title   = {Lie group representations on polynomial rings},
  journal = {Amer. J. Math.},
  volume  = {85},
  pages   = {327--404},
  year    = {1963},
  doi     = {10.2307/2373130}
}

@article{KubischtaTeixeira2023,
  author  = {Kubischta, E. and Teixeira, I.},
  title   = {Family of quantum codes with exotic transversal gates},
  journal = {Phys. Rev. Lett.},
  volume  = {131},
  pages   = {240601},
  year    = {2023},
  doi     = {10.1103/PhysRevLett.131.240601},
  eprint  = {2305.07023},
  archivePrefix = {arXiv}
}

@article{KubischtaTeixeira2024,
  author  = {Kubischta, E. and Teixeira, I.},
  title   = {Quantum codes from twisted unitary {$t$}-groups},
  journal = {Phys. Rev. Lett.},
  volume  = {133},
  pages   = {030602},
  year    = {2024},
  doi     = {10.1103/PhysRevLett.133.030602},
  eprint  = {2402.01638},
  archivePrefix = {arXiv}
}

@misc{KubischtaTeixeira2025,
  author  = {Kubischta, E. and Teixeira, I.},
  title   = {Intrinsic quantum codes},
  year    = {2025},
  eprint  = {2511.14840},
  archivePrefix = {arXiv}
}

@misc{KubischtaTeixeira2026,
  author  = {Kubischta, E. and Teixeira, I.},
  title   = {Mac{W}illiams identities for intrinsic quantum codes},
  year    = {2026},
  eprint  = {2604.16023},
  archivePrefix = {arXiv}
}

@book{MillerBlichfeldtDickson1916,
  author  = {Miller, G. A. and Blichfeldt, H. F. and Dickson, L. E.},
  title     = {{Theory and Applications of Finite Groups}},
  publisher = {Wiley},
  address   = {New York},
  year      = {1916},
  nolink    = {true}
}

@article{Molien1897,
  author  = {Molien, T.},
  title   = {{\"U}ber die {I}nvarianten der linearen {S}ubstitutionsgruppen},
  journal = {Sitzungsber. K\"onigl. Preuss. Akad. Wiss.},
  volume  = {1897},
  pages   = {1152--1156},
  year    = {1897},
  nolink  = {true}
}

@article{Noether1916,
  author  = {Noether, E.},
  title   = {Der {E}ndlichkeitssatz der {I}nvarianten endlicher {G}ruppen},
  journal = {Math. Ann.},
  volume  = {77},
  pages   = {89--92},
  year    = {1916},
  doi     = {10.1007/BF01456821}
}

@article{OmanakuttanGross2023,
  author  = {Omanakuttan, S. and Gross, J. A.},
  title   = {Multispin {C}lifford codes for angular momentum errors in spin systems},
  journal = {Phys. Rev. A},
  volume  = {108},
  pages   = {022424},
  year    = {2023},
  doi     = {10.1103/PhysRevA.108.022424}
}

@article{PereiraPaulPaddock2017,
  author  = {Pereira, R. and Paul-Paddock, C.},
  title   = {Anticoherent subspaces},
  journal = {J. Math. Phys.},
  volume  = {58},
  pages   = {062107},
  year    = {2017},
  doi     = {10.1063/1.4986413},
  eprint  = {1610.05841},
  archivePrefix = {arXiv}
}

@book{Perelomov1986,
  author  = {Perelomov, A.},
  title     = {{Generalized Coherent States and Their Applications}},
  publisher = {Springer},
  address   = {Berlin},
  year      = {1986},
  doi       = {10.1007/978-3-642-61629-7}
}

@misc{ReadSerranoMartin2026,
  author  = {Read, C. and Serrano-Ens\'astiga, E. and Martin, J.},
  title   = {Dynamical decoupling and quantum error correction with {$\mathrm{SU}(d)$} symmetries},
  year    = {2026},
  eprint  = {2604.05871},
  archivePrefix = {arXiv}
}

@article{ShephardTodd1954,
  author  = {Shephard, G. C. and Todd, J. A.},
  title   = {Finite unitary reflection groups},
  journal = {Canad. J. Math.},
  volume  = {6},
  pages   = {274--304},
  year    = {1954},
  doi     = {10.4153/CJM-1954-028-3}
}

@article{Weil1964,
  author  = {Weil, A.},
  title   = {Remarks on the cohomology of groups},
  journal = {Ann. of Math.},
  volume  = {80},
  pages   = {149--157},
  year    = {1964},
  doi     = {10.2307/1970495}
}

@article{AlbertCoveyPreskill2020,
  author  = {Albert, V. V. and Covey, J. P. and Preskill, J.},
  title   = {Robust encoding of a qubit in a molecule},
  journal = {Phys. Rev. X},
  volume  = {10},
  pages   = {031050},
  year    = {2020},
  doi     = {10.1103/PhysRevX.10.031050}
}

@article{EastinKnill2009,
  author  = {Eastin, B. and Knill, E.},
  title   = {Restrictions on transversal encoded quantum gate sets},
  journal = {Phys. Rev. Lett.},
  volume  = {102},
  pages   = {110502},
  year    = {2009},
  doi     = {10.1103/PhysRevLett.102.110502}
}

@article{FaistEtAl2020,
  author  = {Faist, P. and Nezami, S. and Albert, V. V. and Salton, G. and Pastawski, F. and Hayden, P. and Preskill, J.},
  title   = {Continuous symmetries and approximate quantum error correction},
  journal = {Phys. Rev. X},
  volume  = {10},
  pages   = {041018},
  year    = {2020},
  doi     = {10.1103/PhysRevX.10.041018}
}

@article{GKP2001,
  author  = {Gottesman, D. and Kitaev, A. and Preskill, J.},
  title   = {Encoding a qubit in an oscillator},
  journal = {Phys. Rev. A},
  volume  = {64},
  pages   = {012310},
  year    = {2001},
  doi     = {10.1103/PhysRevA.64.012310}
}

@article{GrimsmoCombesBaragiola2020,
  author  = {Grimsmo, A. L. and Combes, J. and Baragiola, B. Q.},
  title   = {Quantum computing with rotation-symmetric bosonic codes},
  journal = {Phys. Rev. X},
  volume  = {10},
  pages   = {011058},
  year    = {2020},
  doi     = {10.1103/PhysRevX.10.011058}
}

@article{HaydenEtAl2021,
  author  = {Hayden, P. and Nezami, S. and Popescu, S. and Salton, G.},
  title   = {Error correction of quantum reference frame information},
  journal = {PRX Quantum},
  volume  = {2},
  pages   = {010326},
  year    = {2021},
  doi     = {10.1103/PRXQuantum.2.010326}
}

@article{KongLiu2022,
  author  = {Kong, L. and Liu, Z.-W.},
  title   = {Near-optimal covariant quantum error-correcting codes from random unitaries with symmetries},
  journal = {PRX Quantum},
  volume  = {3},
  pages   = {020314},
  year    = {2022},
  doi     = {10.1103/PRXQuantum.3.020314}
}

@article{LidarChuangWhaley1998,
  author  = {Lidar, D. A. and Chuang, I. L. and Whaley, K. B.},
  title   = {Decoherence-free subspaces for quantum computation},
  journal = {Phys. Rev. Lett.},
  volume  = {81},
  pages   = {2594},
  year    = {1998},
  doi     = {10.1103/PhysRevLett.81.2594}
}

@article{MichaelEtAl2016,
  author  = {Michael, M. H. and Silveri, M. and Brierley, R. T. and Albert, V. V. and Salmilehto, J. and Jiang, L. and Girvin, S. M.},
  title   = {New class of quantum error-correcting codes for a bosonic mode},
  journal = {Phys. Rev. X},
  volume  = {6},
  pages   = {031006},
  year    = {2016},
  doi     = {10.1103/PhysRevX.6.031006}
}

@article{Ouyang2014,
  author  = {Ouyang, Y.},
  title   = {Permutation-invariant quantum codes},
  journal = {Phys. Rev. A},
  volume  = {90},
  pages   = {062317},
  year    = {2014},
  doi     = {10.1103/PhysRevA.90.062317}
}

@article{PollatsekRuskai2004,
  author  = {Pollatsek, H. and Ruskai, M. B.},
  title   = {Permutationally invariant codes for quantum error correction},
  journal = {Linear Algebra Appl.},
  volume  = {392},
  pages   = {255--288},
  year    = {2004},
  doi     = {10.1016/j.laa.2004.06.014}
}

@article{Ruskai2000,
  author  = {Ruskai, M. B.},
  title   = {Pauli exchange errors in quantum computation},
  journal = {Phys. Rev. Lett.},
  volume  = {85},
  pages   = {194},
  year    = {2000},
  doi     = {10.1103/PhysRevLett.85.194}
}

@article{YuEtAl2025,
  author  = {Yu, X. and others},
  title   = {Schr\"odinger cat states of a nuclear spin qudit in silicon},
  journal = {Nat. Phys.},
  volume  = {21},
  pages   = {362},
  year    = {2025},
  doi     = {10.1038/s41567-024-02745-0}
}

@article{ZanardiRasetti1997,
  author  = {Zanardi, P. and Rasetti, M.},
  title   = {Noiseless quantum codes},
  journal = {Phys. Rev. Lett.},
  volume  = {79},
  pages   = {3306},
  year    = {1997},
  doi     = {10.1103/PhysRevLett.79.3306}
}

@article{ChoiKribsZyczkowski2006,
  author  = {Choi, M.-D. and Kribs, D. W. and {\.Z}yczkowski, K.},
  title   = {Higher-rank numerical ranges and compression problems},
  journal = {Linear Algebra Appl.},
  volume  = {418},
  pages   = {828--839},
  year    = {2006},
  doi     = {10.1016/j.laa.2006.03.019}
}

@article{LiPoonSze2009,
  author  = {Li, C.-K. and Poon, Y.-T. and Sze, N.-S.},
  title   = {Condition for the higher rank numerical range to be non-empty},
  journal = {Linear Multilinear Algebra},
  volume  = {57},
  pages   = {365--368},
  year    = {2009},
  eprint  = {0706.1540},
  archivePrefix = {arXiv}
}

@article{LiPoon2011,
  author  = {Li, C.-K. and Poon, Y.-T.},
  title   = {Generalized numerical ranges and quantum error correction},
  journal = {J. Operator Theory},
  volume  = {66},
  pages   = {335--351},
  year    = {2011},
  eprint  = {0812.4772},
  archivePrefix = {arXiv}
}

@article{KubischtaTeixeira2025PI,
  author  = {Kubischta, E. and Teixeira, I.},
  title   = {Permutation-invariant quantum codes with transversal generalized phase gates},
  journal = {IEEE Trans. Inf. Theory},
  volume  = {71},
  pages   = {485--498},
  year    = {2025},
  doi     = {10.1109/TIT.2024.3487964},
  eprint  = {2310.17652},
  archivePrefix = {arXiv}
}

@article{AydinAlekseyevBarg2024,
  author  = {Aydin, A. and Alekseyev, M. A. and Barg, A.},
  title   = {A family of permutationally invariant quantum codes},
  journal = {Quantum},
  volume  = {8},
  pages   = {1321},
  year    = {2024},
  doi     = {10.22331/q-2024-04-30-1321},
  eprint  = {2310.05358},
  archivePrefix = {arXiv}
}

@article{DeBryEtAl2026,
  author  = {DeBry, K. and others},
  title   = {Error correction of a logical qubit encoded in a single atomic ion},
  journal = {Nat. Phys.},
  year    = {2026},
  doi     = {10.1038/s41567-026-03315-2},
  eprint  = {2503.13908},
  archivePrefix = {arXiv}
}

@article{OmanakuttanEtAl2024,
  author  = {Omanakuttan, S. and Buchemmavari, V. and Gross, J. A. and Deutsch, I. H. and Marvian, M.},
  title   = {Fault-tolerant quantum computation using large spin-cat codes},
  journal = {PRX Quantum},
  volume  = {5},
  pages   = {020355},
  year    = {2024},
  doi     = {10.1103/PRXQuantum.5.020355}
}

@article{ChalopinEtAl2018,
  author  = {Chalopin, T. and others},
  title   = {Quantum-enhanced sensing using non-classical spin states of a highly magnetic atom},
  journal = {Nat. Commun.},
  volume  = {9},
  pages   = {4955},
  year    = {2018},
  doi     = {10.1038/s41467-018-07433-1}
}

@article{BordemannMeinrenkenSchlichenmaier1994,
  author  = {Bordemann, M. and Meinrenken, E. and Schlichenmaier, M.},
  title   = {Toeplitz quantization of {K}{\"a}hler manifolds and {$\mathfrak{gl}(N)$}, {$N\to\infty$} limits},
  journal = {Commun. Math. Phys.},
  volume  = {165},
  pages   = {281--296},
  year    = {1994},
  doi     = {10.1007/BF02099772},
  eprint  = {hep-th/9309134},
  archivePrefix = {arXiv}
}

@article{MaMarinescu2008,
  author  = {Ma, X. and Marinescu, G.},
  title   = {Toeplitz operators on symplectic manifolds},
  journal = {J. Geom. Anal.},
  volume  = {18},
  pages   = {565--611},
  year    = {2008},
  doi     = {10.1007/s12220-008-9022-2},
  eprint  = {0806.2370},
  archivePrefix = {arXiv}
}

@article{GuralnickTiep2008,
  author  = {Guralnick, R. M. and Tiep, P. H.},
  title   = {Symmetric powers and a problem of {K}oll{\'a}r and {L}arsen},
  journal = {Invent. Math.},
  volume  = {174},
  pages   = {505--554},
  year    = {2008},
  doi     = {10.1007/s00222-008-0140-z},
  eprint  = {0810.0853},
  archivePrefix = {arXiv}
}

@book{ConwayEtAl1985,
  author    = {Conway, J. H. and Curtis, R. T. and Norton, S. P. and Parker, R. A. and Wilson, R. A.},
  title     = {Atlas of Finite Groups},
  publisher = {Clarendon Press},
  address   = {Oxford},
  year      = {1985},
  nolink    = {true}
}

@misc{GAP4,
  author       = {{The GAP Group}},
  title        = {{GAP} -- {G}roups, {A}lgorithms, and {P}rogramming, {V}ersion 4.12.1},
  year         = {2022},
  howpublished = {\url{https://www.gap-system.org}},
  note         = {With the character table library CTblLib, Version 1.3.7, by T. Breuer}
}

@misc{ManesSubramanianJiang2026,
  author  = {Giannisis Manes, A. and Subramanian, M. and Jiang, L.},
  title   = {Optimal two-mode bosonic loss codes from finite group symmetry},
  year    = {2026},
  eprint  = {2610.00561},
  archivePrefix = {arXiv}
}

@article{Webb2016,
  author  = {Webb, Z.},
  title   = {The {C}lifford group forms a unitary 3-design},
  journal = {Quantum Inf. Comput.},
  volume  = {16},
  pages   = {1379--1400},
  year    = {2016},
  eprint  = {1510.02769},
  archivePrefix = {arXiv}
}

@article{Zhu2017,
  author  = {Zhu, H.},
  title   = {Multiqubit {C}lifford groups are unitary 3-designs},
  journal = {Phys. Rev. A},
  volume  = {96},
  pages   = {062336},
  year    = {2017},
  doi     = {10.1103/PhysRevA.96.062336},
  eprint  = {1510.02619},
  archivePrefix = {arXiv}
}

@article{DenysLeverrier2024,
  author  = {Denys, A. and Leverrier, A.},
  title   = {Quantum error-correcting codes with a covariant encoding},
  journal = {Phys. Rev. Lett.},
  volume  = {133},
  pages   = {240603},
  year    = {2024},
  doi     = {10.1103/PhysRevLett.133.240603},
  eprint  = {2306.11621},
  archivePrefix = {arXiv}
}

\appendix
\section{An exact formula for the defining representation and three exceptional codes}\label{subsec:exceptional}

The threshold $j_0$ in Theorem~\ref{thm:isotypes}(ii) is not always trivial, and for the defining representation the reason can be made exact.

\begin{proposition}\label{prop:fundamental}
Let $K\subset\SU(2)$ be a binary tetrahedral, octahedral or icosahedral group, $\rho=\C^2$ its defining representation and $j$ a half-integer. Then the multiplicity space of $\rho$ in $V_j$ is $W_+\oplus W_-$ with $W_\pm=V_{j\pm1/2}^{\bar K}$, and
\[
\begin{gathered}P_\rho J_aP_\rho=\sigma_a\otimes B\qquad(a=x,y,z),\\ B=-\frac j3\,1_{W_+}\oplus\frac{j+1}3\,1_{W_-}.\end{gathered}
\]
Consequently $d(V_j,\rho)\ge2$ if and only if $W_+=0$ or $W_-=0$.
\end{proposition}
\begin{proof}
Since $\rho=V_{1/2}|_K$ is self-dual, $\Hom_K(\rho,V_j)\cong(V_{1/2}\otimes V_j)^K=V_{j+1/2}^K\oplus V_{j-1/2}^K$. Explicitly, let $C_\pm\colon V_{1/2}\otimes V_{j\pm1/2}\to V_j$ be the $\SU(2)$-equivariant projections. A vector $w\in W_\pm$ gives the $K$-map $\varphi_w(s)=C_\pm(s\otimes w)$, and the isotype is spanned by the $\varphi_w(s)$. Equivariance of $C_\pm$ gives $J_a\varphi_w(s)=\varphi_w(\tfrac12\sigma_as)+C_\pm(s\otimes J_aw)$. The vectors $J_bw$ span a $K$-module $U$ which is a quotient of $H_1$, and $P_\rho C_\pm=C_\pm P_\rho$. For the three groups, $V_{1/2}\otimes H_1=V_{1/2}\oplus V_{3/2}$ and $V_{3/2}|_K$ does not contain $\rho$, so the $\rho$-isotypic projection on $\rho\otimes U$ is induced by the $\SU(2)$-projection onto spin $\tfrac12$, $s\otimes e_a\mapsto\tfrac13\sum_b\sigma_b\sigma_as\otimes e_b$. Hence
\[
\begin{aligned}P_\rho C_\pm(s\otimes J_aw)&=\tfrac13\sum_bC_\pm(\sigma_b\sigma_as\otimes J_bw)\\&=\tfrac23\,C_\pm\big((S\cdot J)(\sigma_as\otimes w)\big),\end{aligned}
\]
and $S\cdot J$ acts on the spin-$j$ part of $V_{1/2}\otimes V_{j'}$ by $\tfrac12\big(j(j+1)-\tfrac34-j'(j'+1)\big)$, which is $-\tfrac12(j+\tfrac32)$ for $j'=j+\tfrac12$ and $\tfrac12(j-\tfrac12)$ for $j'=j-\tfrac12$. Adding the first term, $P_\rho J_a\varphi_w(s)=\beta_\pm\varphi_w(\sigma_as)$ with $\beta_+=\tfrac12-\tfrac13(j+\tfrac32)=-\tfrac j3$ and $\beta_-=\tfrac12+\tfrac13(j-\tfrac12)=\tfrac{j+1}3$.
\end{proof}

The same proof applies to $\rho\otimes\varepsilon$ for a one-dimensional character $\varepsilon$ of $\bar K$ (the sign character of $O$, the two cubic characters of $T$), with $W_\pm$ replaced by the $\varepsilon$-isotype of $V_{j\pm1/2}$. The proposition was confirmed numerically for all half-integer $j\le\tfrac{81}2$, and its twisted versions for $j\le\tfrac{51}2$, by comparing the spectrum of $P_\rho J_zP_\rho$ with the eigenvalues $\pm\tfrac j3$ and $\pm\tfrac{j+1}3$ and their multiplicities.

\begin{remark}[relation to covariant spin codes]\label{rem:gross}
In the constructions of Gross \cite{Gross2021,OmanakuttanGross2023} and Kubischta--Teixeira \cite{KubischtaTeixeira2023,KubischtaTeixeira2024} the roles of the two tensor factors are exchanged. The code is a single copy $\rho\otimes v$ of an irreducible representation, $K$ acts on it by logical gates, and the vector $v$ in the multiplicity space is chosen to satisfy the Knill--Laflamme conditions. Proposition~\ref{prop:fundamental} makes this choice explicit for the defining representation and its twists. The code $\rho\otimes v$ detects $J_x,J_y,J_z$ if and only if $\me vBv=0$, i.e.\ $v=v_++v_-$ with $v_\pm\in W_\pm$ and $j\norm{v_+}^2=(j+1)\norm{v_-}^2$ (norms in the multiplicity space). Such codes exist exactly when both $W_+$ and $W_-$ are non-zero, the opposite of the condition for our subsystem codes. The smallest spins are $j=\tfrac72$ for $2T$, $j=\tfrac{13}2$ for $2O$ (in $\rho\otimes\mathrm{sign}$, and $j=\tfrac{17}2$ in $\rho$) and $j=\tfrac{31}2$ for $2I$ in $\rho$. For $j=\tfrac{13}2$ the two values $-j/3=-\tfrac{13}6$ and $(j+1)/3=\tfrac52$ are exactly the eigenvalues of the projected $J_z$ computed by Gross \cite{Gross2021} for his first-order-correcting Clifford codes in spin $\tfrac{13}2$, and his criterion $\me{\bar0}{J_z}{\bar0}=0$ is the condition $\me vBv=0$. Proposition~\ref{prop:fundamental} is the general formula behind that instance. The second two-dimensional representation of $2I$ has $\dcl=3$, that is, errors of rank one and two vanish between its copies. For multiqubit codes this is the $d\ge3$ of \cite{KubischtaTeixeira2024}. For spin codes Kubischta and Teixeira \cite{KubischtaTeixeira2023} obtain rank one automatically and rank two for real codewords, starting with the spin-$\tfrac72$ code. Theorem~\ref{thm:isotypes} adds that the full isotype, read as a subsystem code, has distance exactly $3$ for large $j$. We did not find the reading of an isotype as a subsystem code with gauge factor $\rho$, nor the three codes of Corollary~\ref{cor:exceptional} below, in the main texts of these references, in \cite{KubischtaTeixeira2025,ReadSerranoMartin2026,BradshawLaBordeMontero2025}, or in the code tables of \cite{ECZoo}. The authors of \cite{BradshawLaBordeMontero2025} use the non-trivial isotypes as syndrome labels and note a conceptual connection to subsystem codes without constructing any, and those of \cite{ReadSerranoMartin2026} mention multiplicity-space encodings of prior work as logical encodings.
\end{remark}

From the Molien series of $T,O,I$ on harmonic polynomials one reads off when one of $W_\pm$ vanishes while the other has dimension $\ge2$. This happens exactly for $(K,j)=(2T,\tfrac{11}2),(2O,\tfrac{23}2),(2I,\tfrac{59}2)$, where $W_+=V_6^T,V_{12}^O,V_{30}^I$ is two-dimensional and $W_-=V_5^T,V_{11}^O,V_{29}^I=0$. In these three cases $2j+1=\abs{\bar K}$ and $V_j|_K$ is the spinorial half of the regular representation.

\begin{corollary}[three exceptional subsystem codes]\label{cor:exceptional}
For $(K,j)$ equal to $(2T,\tfrac{11}2)$, $(2O,\tfrac{23}2)$ or $(2I,\tfrac{59}2)$ the isotype $\rho\otimes\C^2\subset V_j$ of the defining representation is a subsystem code with one gauge qubit and one logical qubit and distance
\[
d=2,\ 3,\ 5
\]
respectively, although $\dcl(K,\rho)=1$. For every other half-integer $j$ with multiplicity $\ge2$ the distance is $1$.
\end{corollary}
\begin{proof} We begin with the lower bound. We have $d\ge2$ exactly in these cases by Proposition~\ref{prop:fundamental}. Operators of rank $\ell\ge2$ contribute only through copies of $H_1|_{\bar K}$ in $H_\ell|_{\bar K}$ (Theorem~\ref{thm:isotypes}(i), $\End\rho=1\oplus H_1$, and $H_\ell^{\bar K}=0$ for $\ell<\dcl(K)$). For $T$ we have $H_2=E\oplus T$. For $O$ we have $H_2=E\oplus T_2$ and $H_3=A_2\oplus T_1\oplus T_2$. For $I$ we have $H_2=H$, $H_3=T_2\oplus G$, $H_4=G\oplus H$ and $H_5=T_1\oplus T_2\oplus H$. So the first such copy occurs for $\ell_0=2,3,5$, exactly once, and $d\ge\ell_0$.

The upper bound is computer-assisted, in exact rational arithmetic. Realize $V_{m/2}$ as the binary forms of degree $m$ in $(x,y)$ with the invariant inner product $\langle x^ay^{m-a},x^ay^{m-a}\rangle=a!\,(m-a)!$, and $K$ as Klein's binary group \cite{Klein1884}, whose invariant forms have rational coefficients:
\begin{align*}
\Phi&=xy(x^4-y^4),\qquad t=x^8+14x^4y^4+y^8,\\
\chi&=x^{12}-33x^8y^4-33x^4y^8+y^{12},\\
f&=xy(x^{10}+11x^5y^5-y^{10}),\\
H&=-(x^{20}+y^{20})+228(x^{15}y^5-x^5y^{15})\\&\quad-494x^{10}y^{10}.
\end{align*}
That these forms are invariant under Klein's groups, and that the invariants of degree $12,24,60$ form a two-dimensional space, is classical \cite{Klein1884}. Let $L=j+\tfrac12=6,12,30$. Then $W_+=V_L^{\bar K}$ has the basis $(g_1,g_2)=(\Phi^2,\chi)$, $(t^3,\Phi^4)$, $(f^5,H^3)$ for $2T,2O,2I$. The map $C_+$ of Proposition~\ref{prop:fundamental} is the first transvectant with a linear form, so the isotype is spanned by the product basis $e_{s,i}=\partial_sg_i$, $s\in\{x,y\}$, $i\in\{1,2\}$, with $K$ acting on the index $s$ only. Every tensor operator of rank $\ell$ on $V_j$ is $g\mapsto(u,g)_\ell$, the $\ell$-th transvectant with a form $u$ of degree $2\ell$, and the copy of $H_1$ in $H_{\ell_0}|_{\bar K}$ is $\{(q,h)_2:\ q\text{ a quadratic form}\}$, where $h=\Phi,t,f$ is the invariant form of degree $2(\ell_0+1)$. For $u=(xy,h)_2$ we computed, in rational arithmetic, the matrix of $P_\rho(u,\cdot)_{\ell_0}P_\rho$ in the basis $e_{s,i}$ (orthogonal projection via the Gram matrix). Its block $(s',s)=(x,x)$, as a matrix in $i',i$, is
{\small\begin{gather*}
\begin{pmatrix}0&36960\\-200&0\end{pmatrix},\quad
\begin{pmatrix}9709056&4480\\-433520640&-7601664\end{pmatrix},\\
\begin{pmatrix}-12917874816000&-15168384\cdot10^{9}\\146361600&19132388352000\end{pmatrix}
\end{gather*}}%
for $2T,2O,2I$. None is a multiple of the identity, so the compression is not of the form $G\otimes1$ and $d\le\ell_0$.
\end{proof}

The code in spin $\tfrac{59}2$ detects all errors of degree $\le4$ and corrects all errors of degree $\le2$. In each case $d=\dcl(K)-1=t_K$, and the computation shows why. The logical operator produced by the rank-$\ell_0$ error is the invariant of degree $\dcl(K)$ acting on the first trivial sector.

\begin{proposition}[first codes of the trivial character]\label{prop:first}
Let $(\bar K,L)=(T,6),(O,12),(I,30)$ and $F_h\colon g\mapsto(h,g)_{\ell_0+1}$ the $K$-invariant tensor operator of rank $\dcl(K)=\ell_0+1$ on $V_L$. In the basis $(g_1,g_2)$ of $V_L^{\bar K}$,
{\small\begin{gather*}
F_h=\begin{pmatrix}0&221760\\-1200&0\end{pmatrix},\\
\begin{pmatrix}87381504&40320\\-3901685760&-68414976\end{pmatrix},\\
\begin{pmatrix}-19376812224\cdot10^{4}&-22752576\cdot10^{10}\\2195424000&28698582528\cdot10^{4}\end{pmatrix}
\end{gather*}}%
for $T$, $O$, $I$,
and the blocks in the proof of Corollary~\ref{cor:exceptional} are exactly $\tfrac1{3\ell_0}F_h$. In particular the first codes of the trivial character, the two-dimensional spaces $V_6^T$, $V_{12}^O$, $V_{30}^I$, have $d=\dcl(K)=3,4,6$ exactly.
\end{proposition}
\begin{proof}
Exact computation as above. The operator $F_h$ is not a scalar, so $d\le\dcl(K)$, and $d\ge\dcl(K)$ by Theorem~\ref{thm:exact}.
\end{proof}

\begin{remark}
The identity ``block $=\tfrac1{3\ell_0}F_h$'' is an instance of a recoupling formula. Writing the rank-$\ell_0$ operator on $V_j\subset V_{1/2}\otimes V_L$ in terms of operators on the two factors, only the term $[\sigma\otimes Y^{\ell_0+1}]^{\ell_0}$ survives between $K$-invariant vectors of $V_L$, because $H_b^{\bar K}=0$ for $1\le b\le\ell_0$. We have verified the constant only in the three cases. The code accompanying this article reproduces all matrices in under a second. As a floating-point sanity check it also confirms that the forms are invariant under unitary groups of orders $24$, $48$, $120$.
\end{remark}

\section{Values of \texorpdfstring{$D$}{D} and the design conjecture in low dimensions}\label{subsec:values}

We now determine $D$ for $\fsu(4)$ and $\fsu(5)$, give lower bounds for the orthogonal algebras and $\mathfrak g_2$, and record what is known about Conjecture~\ref{conj:design}. The Molien excesses computed for this purpose are listed in Table~\ref{tab:D}.

\begin{table*}[t]
\centering\small
\begin{tabular}{@{}lllll@{}}
\toprule
$\fg$ & group (image in the adjoint group) & order & excess $m_K(k)$, $k=1,2,\dots$ & $\dcl$\\
\midrule
$\fsu(4)=\mathfrak{so}(6)$ & $A_7$ \ ($2.A_7\subset\SU(4)$) & 2520 & $0,0,0,3,3,22$ & 4\\
 & $W(E_6)^+$ \ ($\Sp_4(3)\subset\SU(4)$) & 25920 & $0,0,0,1,1,6$ & 4\\
 & even signed permutations$/\pm1$ \ ($\Gamma_4$) & 11520 & $0,0,0,2,1,10$ & 4\\
 & $2^4{:}S_5$, $S_5=\mathrm{PGL}(2,5)$ & 1920 & $0,0,1,4,7,32$ & 3\\
 & $2^4{:}A_5$, $A_5=\PSL(2,5)$ & 960 & $0,0,1,5,10,53$ & 3\\
$\fsu(5)$ & $\mathrm{PSp}_4(3)$ (Weil representation) & 25920 & $0,0,1,4,10$ & 3\\
 & Clifford group of $5^{1+2}$ & 3000 & $0,0,2,8$ & 3\\
$\mathfrak{so}(5)=\mathfrak{sp}(2)$ & even signed permutations & 1920 & $0,0,0,2,0,8$ & 4\\
 & $A_6$ (standard representation) & 360 & $0,0,0,5,2,23$ & 4\\
$\mathfrak{so}(7)$ & even signed permutations & 322560 & $0,0,0,2,0,10$ & 4\\
 & $A_8$ (standard representation) & 20160 & $0,0,0,3,3,24$ & 4\\
$\mathfrak g_2$ & $2^3{\cdot}\mathrm{L}_3(2)$ & 1344 & $0,0,0,3,2,32$ & 4\\
$\mathfrak{sp}(3)$ & $Q_8\wr S_3$ & 1536 & $0,3,1,30,30,277$ & 2\\
\bottomrule
\end{tabular}
\caption{Exact Molien excesses on the adjoint representation (with the orders of the images in the adjoint group). The resulting values are $D(\fsu(2))=6$, $D(\fsu(3))=4$, $D(\fsu(4))=4$, $D(\fsu(5))=3$, $D(\mathfrak{so}(n))\ge4$ for $n\ge5$ and $D(\mathfrak g_2)\ge4$. For a sum of Lie algebras $D$ is the minimum over the summands, for example $D(\mathfrak{so}(4))=6$.}\label{tab:D}
\end{table*}

\begin{lemma}[even dimension]\label{lem:even}
Let $n$ be even and $K\subset\U(n)$ finite. If $\dcl(K)\ge3$, then $K$ is a unitary $2$-group. In particular Conjecture~\ref{conj:design} holds for all $K$ with $t_K\le1$ when $n$ is even.
\end{lemma}
\begin{proof}
If $t_K=0$, $\dcl(K)=1$. If $t_K=1$, $K$ is irreducible and $\fsu(n)_\C$ is $K$-reducible. If the real representation $\fsu(n)$ were irreducible, its complexification would be $U\oplus\bar U$ or $2U$, of even dimension. But $n^2-1$ is odd. So $\fsu(n)$ is reducible over $\R$ and $\dcl(K)=2$ by Proposition~\ref{prop:lowt}(ii).
\end{proof}

\begin{proposition}[Clifford groups]\label{prop:clifford}
Let $n=p^m$, $p$ prime, and let $\Gamma\subset\U(n)$ be the normalizer of the Heisenberg--Weyl group (the Clifford group).
\begin{enumerate}[label=\textup{(\roman*)},leftmargin=*]
\item Let $p=2$. Then $f_4(A)=\sum_{P\ne1}\tr(PA)^4$, the sum over the Pauli operators, is a $\Gamma$-invariant quartic that is not $\U(n)$-invariant. Hence $\dcl(\Gamma)=4=t_\Gamma+1$, and $\dcl(K)=4$ for every unitary $3$-group $K\subset\Gamma$.
\item Let $p$ be odd. With $W_v=\tau^{v_1\cdot v_2}X^{v_1}Z^{v_2}$, $v=(v_1,v_2)\in\mathbb F_p^{2m}$, $\tau=\omega^{(p+1)/2}$ (so that $\tau^2=\omega$ and $\tau^p=1$), and $a_v=\tr(W_v^\dagger A)$, the cubic $f_3(A)=\sum_{v\ne0}a_v^2\,a_{-2v}$ is real, $\Gamma$-invariant and not $\U(n)$-invariant. Hence $\dcl(K)=3=t_K+1$ for every unitary $2$-group $K\subset\Gamma$.
\item For odd $n=p^m$ and $K\subset\Gamma$ containing the Heisenberg--Weyl group $E$, the real representation $\fsu(n)$ of $K$ is never irreducible of complex or quaternionic type. So $t_K=1$ implies $\dcl(K)=2$.
\end{enumerate}
\end{proposition}
\begin{proof}
(i) Here the Heisenberg--Weyl group is $C_4\circ2^{1+2m}$, generated by the Pauli operators and $i$. Conjugation by $\Gamma$ permutes the Pauli operators up to signs, and the exponent is even. For $A=Z_1$ only $P=Z_1$ contributes and $f_4=n^4$. For the unitarily equivalent $A'=(Z_1+X_1)/\sqrt2$ the two terms $P=Z_1,X_1$ give $f_4=n^4/2$. So $f_4$ is not $\U(n)$-invariant and $\dcl(\Gamma)\le4$. The group $\Gamma$ is a unitary $3$-group \cite{Webb2016,Zhu2017,BannaiNavarroRizoTiep2020}, so $\dcl\ge4$, and a subgroup has more invariants.

(ii) For $g\in\Gamma$, $gW_vg^{-1}=\omega^{[c,v]}W_{Sv}$ with $S$ symplectic and $c$ depending on $g$. The phases of the triple $(v,v,-2v)$ cancel, so $f_3$ is invariant, and it is real because $a_{-v}=\overline{a_v}$ for Hermitian $A$. We show non-invariance under $\U(n)$ first for $m=1$ (adding a multiple of the identity to $A$ does not change $a_v$, $v\ne0$). For $A=\ket0\bra0$ one has $a_{(x,z)}=\delta_{x,0}$ and $f_3=p-1$. For the unitarily equivalent $A'=\ket\psi\bra\psi$, $\psi=(\ket0+\ket1)/\sqrt2$, one finds $\me\psi{W_{(0,z)}}\psi=\tfrac12(1+\omega^z)$, $\me\psi{W_{(\pm1,z)}}\psi=\tfrac12\tau^z$, and zero otherwise. Hence for $p\ge5$
\[
\begin{aligned}f_3(A')&=\tfrac18\sum_{z\ne0}(1+\omega^z)^2(1+\omega^{-2z})\\&=\tfrac18\big(2(p-1)-6\big)=\tfrac{p-4}4\ne p-1,\end{aligned}
\]
and for $p=3$ the terms with $x=\pm1$ add $2\cdot3\cdot\tfrac18$, giving $f_3(A')=\tfrac12\ne2$. For $m>1$, $f_3(A_1\otimes1)=p^{3(m-1)}f_3^{(1)}(A_1)$ reduces to $m=1$. Unitary $2$-groups have $\dcl\ge3$.

(iii) $K$ contains $E$ as a normal subgroup, on which $\fsu(n)_\C$ splits into the $p^{2m}-1$ non-trivial characters $v$, each once. The group $K$ acts on them through a subgroup $H\subset\Sp(2m,p)$. Complex or quaternionic type would require exactly two $H$-orbits $\mathcal O$ and $-\mathcal O$ of size $(p^{2m}-1)/2$, which is even. Then $\abs H$ is even and $H$ contains an involution $s$. Either $s=-1$, or $s$ has an eigenvector $v$ with $sv=-v$. In both cases an orbit contains $v$ and $-v$, so $\mathcal O=-\mathcal O$.
\end{proof}

\begin{theorem}[dimension $4$]\label{thm:su4}
Conjecture~\ref{conj:design} holds for every finite $K\subset\U(4)$, and $D(\fsu(4))=D(\mathfrak{so}(6))=4$.
\end{theorem}
\begin{proof}
By Lemma~\ref{lem:even} it remains to treat the unitary $2$-groups, which are classified in \cite[Thm.~7]{BannaiNavarroRizoTiep2020}. Up to scalars $K$ is $2.A_7$, $\Sp_4(3)$, a group between $L=E_4.A_6$ and the Clifford group $\Gamma_4$ (these are the $3$-groups), or a group between $E_4.A_5$ and $E_4.S_5$ inside $\Gamma_4$ (these are $2$-groups only). Under $\fsu(4)\cong\mathfrak{so}(6)$ the adjoint images are $A_7$ in its standard representation, the rotation subgroup $W(E_6)^+$, and subgroups of the even signed permutations of six coordinates modulo $-1$, with permutation part $A_6$ or $S_6$, respectively the transitive $A_5=\PSL(2,5)$ or $S_5=\mathrm{PGL}(2,5)$ (transitive, because a $2$-group acts irreducibly on $\Lambda^2\R^6$, which a point stabilizer does not). The exact Molien excesses on $\Lambda^2\R^6$ (Table~\ref{tab:D}) are $0,0,0,3$ for $A_7$, $0,0,0,1$ for $W(E_6)^+$, $0,0,0,2$ for the group of all signed permutations of determinant one, and $0,0,1$ for the two groups with permutation part $S_5$ and $A_5$. Since $\dcl$ is monotone under inclusion and bounded below by $t_K+1$, every $3$-group has $\dcl=4$ and every $2$-group that is not a $3$-group has $\dcl=3$. The maximum is $4$.
\end{proof}

\begin{theorem}[dimension $5$]\label{thm:su5}
Conjecture~\ref{conj:design} holds for every finite $K\subset\U(5)$, and $D(\fsu(5))=3$.
\end{theorem}
\begin{proof}
Reducible groups have $\dcl=1$ and irreducible monomial groups $\dcl=2$ (Proposition~\ref{prop:lowt}). By the classification of primitive groups of degree $5$ (Brauer, see \cite[\S8.5]{Feit1971}) a primitive $K$ has $K/Z\in\{A_5,S_5,A_6,S_6,\PSL(2,11),\mathrm{PSp}_4(3)\}$ or contains the extraspecial group $5^{1+2}$ of exponent $5$ as a normal subgroup (and then lies in its Clifford group). The proper covering groups of $A_5,S_5,A_6,S_6$ have no faithful irreducible character of degree $5$, so $K=Z\cdot K_0$ with $K_0\in\{A_5,S_5,A_6,S_6\}$ in a five-dimensional irreducible representation. These are real, so $\fsu(5)\supset\mathfrak{so}(5)$ is reducible and $\dcl=2$. For $\PSL(2,11)$ we have $\langle\abs\chi^2,\abs\chi^2\rangle=3$ and $\chi\bar\chi-1=12+12'$ with the two real characters of degree $12$ (the irreducible degrees are $1,5,5,10,10,11,12,12$), so $\fsu(5)$ is reducible over $\R$ and $\dcl=2$. The remaining groups are covered by \cite[Thm.~3]{BannaiNavarroRizoTiep2020}. The group $\Sp_4(3)$ in its Weil representation is a $2$-group with Molien excess $0,0,1$ (exact computation), and subgroups of the Clifford group of $5^{1+2}$ have $\dcl=3$ if they are $2$-groups and $\dcl=2$ otherwise by Proposition~\ref{prop:clifford}(ii),(iii). There is no unitary $3$-group in dimension $5$.
\end{proof}

\begin{proposition}[orthogonal algebras and $\mathfrak g_2$]\label{prop:son}
$D(\mathfrak{so}(n))\ge4$ for every $n\ge5$, and $D(\mathfrak g_2)\ge4$.
\end{proposition}
\begin{proof}
Let $K_n\subset\SO(n)$ be the group of signed permutation matrices of determinant one, acting on $\mathfrak{so}(n)=\Lambda^2\R^n$ with coordinates $x_{ij}$, $i<j$. A monomial is invariant under the sign changes in $K_n$ iff all vertices of the multigraph of its indices have degrees of the same parity. In degree $1$ there is none. In degree $2$ (for $n\ge5$) these are the $x_{ij}^2$, one orbit, which gives only the Casimir. In degree $3$ the even case gives triangles $x_{ij}x_{jk}x_{ki}$, which change sign under a transposition of two of their vertices composed with a sign change at a fourth vertex (an element of $K_n$) and cancel in the average. The odd case requires all $n$ vertices to have odd degree with total $6$, hence $n=6$, and gives the perfect matchings, whose only invariant combination is the Pfaffian, a Casimir. In degree $4$ the even case gives four independent invariants, the orbit sums of $x_{ij}^4$, $x_{ij}^2x_{ik}^2$, $x_{ij}^2x_{kl}^2$ and of the $4$-cycles $x_{ij}x_{jk}x_{kl}x_{li}$, while $\mathfrak{so}(n)$ has at most three quartic Casimirs (three only for $n=8$, where the Pfaffian is a fifth invariant of $K_8$). So $\dcl(K_n)=4$. For $\mathfrak g_2\subset\mathfrak{so}(7)$, the signed permutations preserving the octonion $3$-form constitute a group $2^3{\cdot}\mathrm{L}_3(2)$ of order $1344$ in $G_2$, whose exact Molien excess on $\mathfrak g_2$ is $0,0,0,3$.
\end{proof}

\paragraph{Status of Conjecture~\ref{conj:design}.} It is now proved in three cases. The first is $n\le5$. The second consists of all $K$ with $t_K\le1$ when $n$ is even, or when $n=p^m$ is odd and $K$ is a subgroup of the Clifford group that contains the Heisenberg--Weyl group (Proposition~\ref{prop:clifford}(iii)). The third consists of all unitary $2$-groups inside Clifford groups of odd dimension $p^m$ and all unitary $3$-groups inside the qubit Clifford groups. By \cite[Thms.~3, 4]{BannaiNavarroRizoTiep2020} three cases remain for $n\ge6$. The first consists of the Weil representations of $\Sp_{2k}(3)$, $k\ge3$, and of $\mathrm{SU}_k(2)$, $k\ge5$, including the extensions of index $3$ of the latter. The second consists of the $2$-groups inside qubit Clifford groups that are not $3$-groups, for $n\ge8$. The third is the question, for odd $n$, whether an irreducible $K$ with $t_K=1$ can have an adjoint representation of complex or quaternionic type. For the groups of the fourteen rows of \cite[Table~I]{BannaiNavarroRizoTiep2020} (in dimensions $6,8,10,12,14,18,26,28,45,342$), including the subgroups of index two that occur in rows $2$--$6$, the conjecture holds by a computation with their character tables, and so it does for the Weil representations of $\Sp_6(3)$ (degrees $13$, $14$), $\Sp_8(3)$ (degree $41$, the one of degree $40$ was not tested), $\mathrm{SU}_5(2)$ (degree $11$), $3.\mathrm{U}_6(2)$ and its extension $3.\mathrm{U}_6(2).3$ (degree $21$) and $\mathrm{SU}_7(2)$ (degree $43$) (Appendix~\ref{app:numerics}). Since $D(\fsu(2^m))\ge4$ for $m\ge2$ by Proposition~\ref{prop:clifford}(i), the conjecture would give $D(\fsu(2^m))=4$ for $m\ge2$ and $D(\fsu(n))\le4$ for all $n\ge3$.
\section{Computational data}\label{app:numerics}

This appendix gives the computations that enter the proofs of Theorems~\ref{thm:su3cap} and \ref{thm:symcap} and the tests of Conjecture~\ref{conj:design}. Further checks, among them an exact verification of Theorem~\ref{thm:su2cap} up to the thresholds of Theorem~\ref{thm:effective} and the computation of the codes of Table~\ref{tab:subsector}, are documented with the code accompanying this article (see Code and data availability).

\subsection{Symmetric powers in higher dimensions}
 The numbers used in Theorem~\ref{thm:symcap} and Section~\ref{subsec:symcap} are scalar products of characters, computed with GAP~4.12.1 \cite{GAP4} and its character table library from the tables of $2.J_2$, $2.G_2(4)$, $2.G_2(4).2$ and $6.\mathrm{Suz}$ \cite{ConwayEtAl1985}. For a faithful irreducible character $\chi$ of degree $6$, $12$, $12$, $12$ the norms $\langle\Sym^k\chi,\Sym^k\chi\rangle$, $k=1,2,\dots$, are $1,1,1,1,1,3$ for $2.J_2$, $1,1,1,1,2$ for $2.G_2(4)$, $1,1,1,1,1,5$ for $2.G_2(4).2$, and $1,1,1,1,1,2$ for $6.\mathrm{Suz}$. The Molien series of $2.J_2$ on $\C^6$ has the coefficients $1,1,2$ in the degrees $12,20,24$ and no other non-zero coefficient up to degree $24$. The tables of $2.J_2.2$ and $6.\mathrm{Suz}.2$ have no faithful irreducible characters of degree below $12$ and $24$ (and $2.A_5.2$ none below $4$). The irreducible characters of $2.J_2$ and $2.G_2(4)$ that are non-trivial on the center have degree at least $6$ and $12$, and those of $6.\mathrm{Suz}$ with central character of order $2$, $3$, $6$ have degree at least $220$, $66$, $12$.

\subsection{Exceptional unitary $2$-groups}
 We tested Conjecture~\ref{conj:design} on the groups of \cite[Table~I]{BannaiNavarroRizoTiep2020} with the same library. For a unitary $2$-group with character $\chi$ the Molien excesses $m_K(3)$ and $m_K(4)$ are scalar products of the symmetric powers of $\abs\chi^2-1$ with the trivial character. For $6.L_3(4).2_1$, $6_1.U_4(3)$, $6_1.U_4(3).2_2$, $6.\mathrm{Suz}$ and $3.J_3$ we find $t_K=3$, $m_K(3)=0$ and $m_K(4)=5,1,1,1,17$. For $6.A_7$, $6.L_3(4)$, $4_1.L_3(4)$, $4_1.L_3(4).2_3$, $2.M_{12}$, $2.M_{12}.2$, $2.M_{22}$, $2.M_{22}.2$, $\mathrm{Sz}(8).3$, ${}^2F_4(2)'$, $2.\mathrm{Ru}$, $M_{23}$, $M_{24}$ and $3.\mathrm{O'N}$ we find $t_K=2$ and $m_K(3)=3,2,3,2,3,1,1,1,18,7,1,142,12,604$. The Weil representations of $\Sp_6(3)$ (degrees $13$ and $14$), $\Sp_8(3)$ (degree $41$), $\mathrm{SU}_5(2)$, $3.\mathrm{U}_6(2)$, its extension $3.\mathrm{U}_6(2).3$ and $\mathrm{SU}_7(2)$ (degrees $11$, $21$, $21$, $43$) have $t_K=2$ and $m_K(3)=1,1,1,2,2,2,2$. The Weil representation of degree $40$ of $\Sp_8(3)$ was not tested. In all these cases $\dcl(K)=t_K+1$. The facts about $\PSL(2,11)$ used in the proof of Theorem~\ref{thm:su5} are checked with the same library.

\subsection{Exact arithmetic for the Molien data}
 All invariant-theoretic numbers used in Section~\ref{sec:caps} (the Molien excesses and frame potentials of Table~\ref{tab:molien}, the dimensions $\dim H_k^K$ in the proof of Theorem~\ref{thm:su3cap}, including those of the Valentiner group up to $k=12$, and the data for the two-qubit Clifford group and for the even signed permutations in $\SO(5)$) are computed exactly. Each group is generated by closing the generators under multiplication modulo scalars. We compute the group elements and their eigenvalues in floating point and identify the eigenvalues with roots of unity (residual $<10^{-8}$). The sums over the group are then carried out in the group ring $\Z[\Z/m]$ with integer coefficients, and divisibility by $\abs K$ is checked. The results agree with all entries of Table~\ref{tab:molien}. For the Valentiner group they were cross-checked against the character table of $3.A_6$, which also reproduces the Hilbert series of the Valentiner invariants on $\C^3$.

\end{document}